\documentclass{article}
\usepackage{graphicx} 
\usepackage{comment}
\usepackage{soul}

\usepackage{jheppub}
\makeatletter
\gdef\@fpheader{}
\makeatother

\usepackage{esvect}
\usepackage{youngtab}
\usepackage{bbold}
\usepackage{float}
\usepackage{tabularx}
\usepackage{mathtools, mathrsfs, hyperref,  amssymb, fancyhdr}
\usepackage{amsmath, graphics, setspace}
\usepackage{mathtools}
\usepackage{array}
\usepackage[table, dvipsnames]{xcolor}

\allowdisplaybreaks

\usepackage{tikz}
\usetikzlibrary{snakes}
\usetikzlibrary{positioning}
\usetikzlibrary{arrows}

\tikzstyle{spring}=[line width=0.8,blue!7!black!80,snake=coil,segment amplitude=5,segment length=5,line cap=round]
\usepackage{tikz-cd}
\usetikzlibrary{shapes,arrows,cd,chains,decorations.markings,decorations.pathmorphing,calc,positioning,patterns}

\tikzset{
	->-/.style args={#1rotate#2}{decoration={markings, mark=at position #1 with {\arrow[scale=1.5,rotate = #2 ]{stealth}}}, postaction={decorate}}
}
\tikzset{
	-r-/.style args={#1rotate#2}{decoration={markings, mark=at position #1 with {\arrow[scale=1,rotate = #2 ]{>}}}, postaction={decorate}}
}

\usepackage{jheppub}

\author[a,b]{Md. Abhishek}

\affiliation[a]{Dipartimento di Fisica ``Ettore Pancini'', Universit\`a degli Studi di Napoli Federico II, \\Monte S. Angelo, Via Cintia, 80126 Napoli, Italy}

\affiliation[b]{INFN, Sezione di Napoli, Monte S. Angelo, Via Cintia, 80126 Napoli, Italy}

\emailAdd{mdabhishek2012@gmail.com}
\date{November 2026}

\title{\centering Momentum-space Witten diagrams of gauge theory in Euclidean AdS}

\abstract{We present momentum-space expressions for bulk-to-bulk and bulk-to-boundary propagators, together with the corresponding vertex Feynman rules in scalar quantum electrodynamics and pure Yang-Mills theory involving massive scalars and massless gauge bosons in Euclidean Anti-de Sitter spacetime. Using these results, together with the corresponding bulk Witten diagrams, we explicitly compute the full three- and four-point boundary correlation functions in $(3+1)$ spacetime dimensions and verify that they satisfy the corresponding Ward–Takahashi identities. Our results for gauge theories in Euclidean Anti-de Sitter space provide a systematic framework for computing cosmological correlators in de Sitter spacetime via the analytic continuation proposed in recent work \cite{Abhishek:2025oki} and offer a natural starting point for extending the analysis to gravitational interactions.}

\dedicated{Dedicated to the memory of my beloved ``{Chhotka}'' Md. Yusuf.}

\begin{document}

\maketitle

\section{Introduction}\label{introduction}

A prominent realisation of the holographic principle is the Anti-de Sitter/conformal field theory (AdS/CFT) correspondence, originally conjectured by Maldacena in 1997 \cite{Maldacena:1997re}. It establishes a duality between a gravitational theory in a $(d+1)$-dimensional AdS (AdS$_{d+1}$) bulk spacetime and a $d$-dimensional conformal field theory (CFT$_d$) defined on its boundary \cite{Gubser:1998bc,Witten:1998qj,Heemskerk:2009pn,El-Showk:2011yvt}. In particular, the correspondence provides an equivalence between a theory of quantum gravity in the bulk and a non-gravitational quantum field theory on the boundary. This duality has provided a powerful theoretical framework for investigating strongly coupled quantum field theories, quantum aspects of gravity, and the emergence of spacetime geometry. More than two decades after its proposal, the AdS/CFT correspondence continues to serve as a central framework for exploring fundamental aspects of quantum gravity and holography.

In flat (Minkowski) spacetime, the fundamental interactions of nature are described in terms of the scattering matrix (S-matrix), which is defined between asymptotic free in- and out-states. However, such a construction is not straightforward in AdS spacetime, where the presence of a gravitational background prevents the definition of asymptotically free states with a finite number of particles. Consequently, the conventional notion of an S-matrix is not directly applicable in AdS spacetime. Nevertheless, flat-space scattering amplitudes and boundary correlators in AdS/CFT share several important structural features. In particular, through the state-operator correspondence in the AdS/CFT framework, bulk states in AdS are associated with operators in the dual boundary CFT. Furthermore, correlation functions of these boundary operators can be computed perturbatively, order by order, in terms of bulk AdS Witten diagrams  \cite{DHoker:2002nbb}, in close analogy with the computation of scattering amplitudes using Feynman diagrams in flat spacetime. Although the diagrammatic computation of boundary correlation functions appears conceptually straightforward, the systematic evaluation of correlators involving multiple external legs and loop corrections in gauge theories and gravity has remained an active area of research for nearly three decades since the advent of the AdS/CFT correspondence.

Motivated by the remarkable success of computational techniques developed for flat-space scattering amplitudes,\footnote{See \cite{Henn:2014yza,elvang_huang_2015,Ye2015,Arkani2016,Md:2023iux} and the references therein.} several analogous approaches have been developed to study momentum-space correlation functions in AdS/CFT. In particular, on-shell recursion relations in AdS have been formulated in \cite{Raju:2010by,Raju:2011mp}. Subsequent developments have extended these techniques to the computation of higher-point correlation functions in gauge theories and gravity \cite{Albayrak:2018tam,Albayrak:2019asr,Albayrak:2019yve,Gomez:2026yno}, Witten diagrams with loops and higher-spinning fields \cite{Sleight:2017fpc,Giombi:2017hpr,Sleight:2017cax,Bertan:2018khc,Chowdhury:2023khl}, the study of soft theorems \cite{Hijano:2020szl,Banerjee:2022oll,Chowdhury:2024wwe,Chowdhury:2024snc,Albayrak:2024ddg}, and the implementation of the colour-kinematic duality and the double-copy construction \cite{Farrow:2018yni,Lipstein:2019mpu,Albayrak:2020fyp,Armstrong:2020woi,Zhou:2021gnu,Ansari:2025fvi} in AdS.

Despite the remarkable success of the AdS/CFT correspondence, extending the holographic framework to de Sitter (dS) spacetime remains a challenging open problem. A deeper understanding of the holographic description of dS spacetime is particularly important in view of its potential relevance to both the inflationary epoch and the late-time accelerated expansion of our Universe. These considerations have motivated extensive investigations into possible holographic dualities for dS spacetime, commonly referred to as the dS/CFT correspondence \cite{Witten:2001kn,Strominger:2001pn,Klemm:2001ea,Balasubramanian:2001nb,Maldacena:2002vr}. To gain a deeper understanding of the evolution of our early Universe, particularly during the inflationary epoch, significant progress has been made recently in the study of cosmological correlators \cite{Arkani-Hamed:2017fdk,Arkani-Hamed:2018kmz,Sleight:2019mgd,Sleight:2019hfp,Baumann:2019oyu,Baumann:2020dch,Baumann:2022jpr,Jain:2022uja,Chowdhury:2023arc,Ansari:2024pgq,Chopping:2024oiu,Arkani-Hamed:2024jbp,Chowdhury:2025ohm,Jain:2025maa,Sleight:2025dmt,Mazloumi:2025pmx,Chowdhury:2025nnk,Das:2025qsh,Chowdhury:2026upp,Das:2026vfv,Arundine:2026fbr,Paranjape:2026htn,Capuano:2026pgq,Baumann:2026atn,Chowdhury:2026dwm,Bala:2026trw,Bala:2026lvw,Glazer:2026whh,Bala:2026sfh,Bala:2026jsj,Arkani-Hamed:2026fev}. A promising avenue for exploring this dS/CFT correspondence is provided by the analytic continuation between Euclidean Anti-de Sitter (EAdS) and dS spacetimes \cite{Sleight:2020obc,Sleight:2021plv}. Exploiting this connection and the Mellin-Barnes representation \cite{Sleight:2019mgd,Sleight:2019hfp}, recent developments in \cite{Abhishek:2025oki} have established a Mellin-space framework for computing cosmological correlation functions in gauge theories and gravity by analytically continuing the corresponding EAdS Witten diagrams to dS spacetime.\footnote{Recently, one-loop two-point functions in scalar QED in general spacetime dimensions of dS space were computed analytically using the EAdS-to-dS framework \cite{Bianchi:2026ecv}.} 

Building upon these developments, the present work aims to derive complete boundary correlation functions in momentum-space from bulk Witten diagrams in EAdS, employing Mellin-Barnes integral representations. We formulate our approach at the level of the Mellin-Barnes integrand for arbitrary spacetime dimensions, thereby providing a general framework for the computation of momentum-space boundary correlators. To obtain explicit integrated expressions, we consider specific examples involving conformally coupled scalars and spin-1  conserved currents, in EAdS$_{3+1}$. A central result of this work is the derivation of the complete momentum-space correlation functions, retaining both the transverse and longitudinal contributions of the spin-1 currents. Keeping both contributions allows us to present the full tensorial structure of the correlators without imposing a transverse projection at the outset. The complete momentum-space expressions derived in this work provide a useful starting point for investigating the conformal Ward identities and for obtaining explicit analytic expressions for cosmological correlators in dS spacetime through the EAdS-to-dS analytic continuation prescription in future studies. We also note that boundary correlation functions involving conserved spin-1 currents in AdS$_{3+1}$ and dS$_{3+1}$ have been studied previously using several complementary approaches, including the conformal Ward identity framework \cite{Bzowski:2013sza,Armstrong:2020woi,Baumann:2020dch}. The present work complements these approaches by providing explicit momentum-space expressions derived directly from bulk Witten diagrams using Mellin-Barnes integral representations. 

\paragraph{Outline:} The paper is organised as follows. In Section \ref{Notations and conventions}, we introduce the notations and conventions used throughout the paper.  In Section \ref{Theory of scalar}, starting from the equations of motion for a free massive scalar field in EAdS, we derive the momentum-space expressions for the bulk-to-bulk and bulk-to-boundary propagators for a general massive scalar field. In Section \ref{Scalar QED interaction}, we present the Feynman rules for scalar quantum electrodynamics (QED) describing the interactions between conformally coupled scalars and massless photons. Extending the analysis to massless spin-1 fields, in Section \ref{Yang-Mills action} we derive the momentum-space expressions for the bulk-to-bulk and bulk-to-boundary propagators of gauge fields, together with the gluon self-interaction vertex rules in pure Yang-Mills (YM) theory, employing the axial gauge condition. In Section \ref{Three-point contact diagrams}, we compute the three-point correlation functions in $(3+1)$-dimensional EAdS space involving two conformally coupled scalars and one massless photon in scalar QED, as well as three gluons in pure YM theory, using bulk Witten diagrams and Mellin-Barnes integral representations. We further verify the consistency of these results by checking the corresponding Ward-Takahashi identities. In Section \ref{Four-point diagrams}, we extend our analysis to four-point correlation functions and compute the complete contributions from both contact and exchange Witten diagrams in $(3+1)$-dimensional EAdS background  using Mellin-Barnes contour integrals. We also examine the validity of the Ward-Takahashi identities for the Compton scattering in scalar QED and the gluon scattering process in pure YM theory. Finally, in Section \ref{Discussions}, we summarise our results and discuss possible future directions.

In Appendix \ref{detail computations}, we provide the computational details and develop a general framework for systematically evaluating $n$-point correlation functions in pure YM theory and scalar QED, accounting for different tensor structures.


\subsection{Notations and conventions}\label{Notations and conventions}
We first define the $(d+1)$-dimensional Euclidean Anti-de Sitter (EAdS$_{d+1}$) space from the $(d+2)$-dimensional ambient Minkowski space $\mathbb{R}^{1,d+1}$ in terms of the embedding Cartesian coordinates $X^A$ by considering the following space-like hyperbolic slicing:\footnote{In \cite{Sleight:2019hfp, Sleight:2023ojm}, the authors discussed on hyperbolic foliation of Minkowski space with more details.}
 \begin{align}
     X^2=\eta_{AB}X^A X^B=-L^2; \quad A\in\{0,1,2,\cdots,d+1\},
 \end{align}
where the Minkowski metric $\eta_{AB}$ is mostly positive, and $L$ is the EAdS radius.\footnote{We will consider the EAdS radius $L$ equal to 1 in later sections. } The above hyperbolic condition says that the isometry group of the EAdS$_{d+1}$ space is $SO(1,d+1)$. The EAdS$_{d+1}$ metric in flat slicing or in Poincare coordinate $x^\mu=(z,x^i)$ is given by,
 \begin{align}\label{EAdS metric}
     \mathrm{d}s^2=g_{\mu\nu}\mathrm{d}x^\mu \mathrm{d}x^\nu=\frac{L^2}{z^2}(\mathrm{d}z^2+\delta_{ij}\mathrm{d}x^i\mathrm{d}x^j); \quad i=1,2,\cdots,d,
 \end{align}
 with the following coordinate transformation,
 \begin{align}
     X^A=\frac{L}{z}\left(\frac{L^2+z^2+x^ix^i}{2L},x^i,\frac{L^2-z^2-x^ix^i}{2L}\right);\qquad z\in (0,\infty).
 \end{align}
The coordinate $z$ is called the radial direction of the EAdS bulk, and the inverse metric of Eq.\eqref{EAdS metric} is as follows,
\begin{align}
    g^{\mu\nu}=\frac{z^2}{L^2}\text{diag}(1,\delta^{ij}), 
\end{align}
with $\sqrt{g}=\left(\frac{L}{z}\right)^{d+1}$, where the determinant of the EAdS$_{d+1}$ metric is $g:=\mathrm{det\,}g_{\mu\nu}$. The AdS/CFT correspondence states that, at the boundary of the EAdS$_{d+1}$ space, in the limit $z\to0$, a  CFT$_{d}$ lives. Also, the AdS/CFT correspondence relates the transition amplitudes, expressed in terms of bulk Witten diagrams, to the CFT correlators at the boundary \cite{DHoker:2002nbb}. The boundary operators dual to the bulk fields are the following:
\begin{align}\label{state operator}
    \text{Conformally coupled scalar field: \;}& \phi(z,{\bf k})\to \Phi^{(\nu)}({\bf k}),\nonumber\\
    \text{Massless gauge field: \ }& A_{\mu}(z,{\bf k})\to J_{\mu}^{(\nu)}({\bf k}).
\end{align}
The boundary scalar operator $\Phi^{(\nu)}({\bf k})$  and the spin-1 current $J_{\mu}^{(\nu)}({\bf k})$ correspond to the respective bulk fields with the boundary shadow scaling dimension $\Delta^{\pm}=\frac{d}{2}\pm i\nu$ in terms of the spectral index $\nu$.\footnote{The boundary correlators in EAdS can be analytically continued to dS space to yield the corresponding cosmological correlators, following the prescription introduced in \cite{Sleight:2020obc,Sleight:2021plv}. Throughout this work, we adopt the notation for the unitary irreducible representations of the dS isometry group \cite{Schwarz1971,Dobrev1977Harmonic} in terms of the boundary shadow scaling dimensions, namely, $\Delta^\pm=\frac{d}{2}\pm i\nu$ rather than the conventional notation $\Delta^\pm=\frac{d}{2}\pm \nu'$ commonly used in the AdS/CFT literature \cite{Klebanov:1999tb} with $\nu':=\sqrt{\frac{d^2}{4}+m^2}$.} Any spin-$l$ primary operator $\mathcal{O}_{\Delta^{\pm}}^{(l)}$ with conformal dimension $\Delta^{\pm}$ in the boundary CFT can be written as in the following index-free way (see \cite{Costa:2011mg}):
\begin{align}
  \mathcal{O}_{\Delta^{\pm}}^{(l)}:= {\epsilon}^{i_1}{\epsilon}^{i_2}\cdots{\epsilon}^{i_{l}}\; \mathcal{O}^{(\nu)}_{{i_1}{i_2}\dots{i_{l}}};\quad i_\mathtt{a}=1\cdots d, \quad \mathtt{a}=1\cdots l, 
\end{align}
where $\mathcal{O}^{(\nu)}_{{i_1}{i_2}\dots{i_{l}}}$ is  symmetric under ${i_1}{i_2}\dots{i_{l}}$ indices and the auxiliary vectors $\epsilon^{i}$ are null ${\boldsymbol \epsilon}\cdot {\boldsymbol \epsilon}=0$. In this index-free notation, the spin-1 current associated with the $a$-th massless gauge field in Eq.\eqref{state operator} is the following:
\begin{align}\label{index free current}
  J^{(\nu)}({\bf k}_a):=\epsilon^i_a\;J^{(\nu)}_{i}({\bf k}_a).
\end{align}

The energy $k:=|{\bf k}|$ is represented by the norm of the $d$-dimensional spatial momentum ${\bf k}$ or $k^i$ and the total energy sum for the $n$-particle interaction is defined as:
\begin{align}\label{Energy sum}
k_{12\cdots n}:=\sum_{a=1}^n k_{a},  
\end{align}
where $\{a\}$ is the particle index.

{The definitions of the Fourier transformation and inverse Fourier transform are, respectively, as follows:
\begin{align}
   F({\bf k}):= &\int_{-\infty}^{+\infty}\mathrm{d}^d{\bf x}\;f({\bf x}) e^{-i{\bf k\cdot {\bf x}}},\nonumber\\
   f({\bf x}):= &\int_{-\infty}^{+\infty}\frac{\mathrm{d}^d{\bf k}}{(2\pi)^d}\;F({\bf k}) e^{i{\bf k\cdot {\bf x}}}.
\end{align}
}
{Similarly, the definitions of Mellin transformation and inverse Mellin transform in terms of the Mellin variable $s$ and radial coordinate $z$ are respectively following:
\begin{align}
   F(s):= &\int^\infty_0\frac{\mathrm{d}z}{z}f(z)z^{2s-\frac{d}{2}},\nonumber\\
   f(z):=&\int_{-i\infty}^{+\infty}\frac{\mathrm{d}s}{2\pi i}2F(s)z^{-2s+\frac{d}{2}}.
\end{align}
}The Mellin representations of the Bessel functions are given below:
\begin{align}\label{Bessels}
    &J_{i\nu}(kz):=\int_{-i\infty}^{
    +i\infty}\frac{\mathrm{d}s}{2\pi i}\left(\frac{zk}{2}\right)^{-2s}\frac{\Gamma(s\pm\frac{i\nu}{2})}{\pi}\sin{(\pi(s-\frac{i\nu}{2}))},\nonumber\\
    &Y_{i\nu}(kz):=\int_{-i\infty}^{
    +i\infty}\frac{\mathrm{d}s}{2\pi i}\left(\frac{zk}{2}\right)^{-2s}\frac{-\Gamma(s\pm\frac{i\nu}{2})}{\pi}\cos{(\pi(s-\frac{i\nu}{2}))},\nonumber\\
    &I_{i\nu}(kz):=\int_{-i\infty}^{
    +i\infty}\frac{\mathrm{d}s}{2\pi i}e^{-i{\pi}(s+\frac{i\nu}{2})}\left(\frac{zk}{2}\right)^{-2s}\frac{\Gamma(s\pm\frac{i\nu}{2})}{\pi}\sin{(\pi(s-\frac{i\nu}{2}))},\nonumber\\
    &K_{i\nu}(kz):=\int_{-i\infty}^{
    +i\infty}\frac{\mathrm{d}s}{2\pi i}\left(\frac{zk}{2}\right)^{-2s}\frac{\Gamma(s\pm\frac{i\nu}{2})}{2},
\end{align}
where we have used the shorthand notations for the pair of Gamma functions,
\begin{equation}
    \Gamma(u\pm v):=\Gamma(u+ v)\Gamma(u- v).
\end{equation}
We will use these representations in following  sections. 

\section{Theory with general scalar}\label{Theory of scalar}

In this section, we first define the ingredients for a theory with a general massive real scalar field $\phi(z,{\bf x})$ of mass $m$ in EAdS$_{d+1}$ background by the following action: 
 \begin{align}\label{Free scalar action}
     S_\phi &=\frac{1}{2}\int \mathrm{d}z\;\mathrm{d}^d{\bf x}\;\sqrt{g}\;(g^{\mu\nu}\partial_\mu\phi\;\partial_{\nu}\phi+m^2\phi^2).
 \end{align}
Under the boundary limit $z\to 0$ the free scalar field $\phi(z,{\bf x})$ behaves as following:
\begin{equation}
    \phi(z,{\bf x})\Big{|}_{z\to 0}\sim z^{\Delta^+} \mathcal{O}_{\Delta^+}({\bf x})+z^{\Delta^-} \mathcal{O}_{\Delta^-}({\bf x}).
\end{equation}
Physically, $\Delta^+(\Delta^-)$ corresponds to the boundary shadow scaling dimension of the field $\phi(z,{\bf x})$ and will be identified with the conformal dimension of the dual conformal primary operator $\mathcal{O}_{\Delta^\pm}$, depending upon the Dirichlet(Neumann) boundary conditions at the EAdS-boundary. 
In terms of the spectral index $\nu$, the boundary dimensions are expressed as,
\begin{equation}
    \Delta^\pm=\frac{d}{2}\pm i\nu,
\end{equation}
and the mass satisfies the following relation:\footnote{For the massive spin-$J$ fields, the condition is following \cite{Sleight:2019hfp}:
\begin{align}
    m^2=-(\Delta^-\Delta^++J).
\end{align}
}
\begin{align}
    m^2=-\Delta^-\Delta^+,\qquad \Delta^++\Delta^-=d,\qquad \Delta^+\geq\Delta^-.
\end{align}
The spectral index, $\nu=i\mu$ with $\mu=|\frac{d}{2}|$ defines the massless scalar states in EAdS$_{d+1}$.
\subsection{Bulk-to-bulk propagator}\label{scalar bubu}

The equation of motion of the scalar mode $\phi(z,{\bf x})$ from the above free scalar action in Eq.\eqref{Free scalar action} is,
 \begin{align}\label{Massive scalar EOM}
   \left[z^2 \partial^2_z+(1-d)z\partial_z+z^2\partial^{i}\partial_{i}-m^2\right]\phi(z,{\bf x})=0.
 \end{align}
We can take the solution as a linear combination of the Fourier modes $\phi(z,{\bf k})=\int \mathrm{d}^d{\bf x}\;\phi(z,{\bf x})e^{-i{\bf k\cdot x}}$ with the $d$-dimensional momenta ${\bf k}$ due to Poincar\'e invariance, and the equation of motion reads:
\begin{align}\label{Massive scalar EOM Fourier}
   &\left[z^2 \partial^2_z+(1-d)z\partial_z-(z^2k^2+m^2)\right]\phi(z,{\bf k})=0.
 \end{align}
We have to solve the equation of motion using the unit delta source term in the Fourier space to get the expression for bulk-to-bulk propagator $G_
{\Delta^\pm}(z,\bar{z};{\bf  k}):=\int \mathrm{d}^d{\bf x}\; G_{\Delta^\pm}(z,{\bf x};\bar{z},\bar{\bf {x}})e^{-i{\bf k\cdot (x-\bar{x})}}$ between two EAdS bulk points $x=(z,{\bf x})$ and $\bar{x}=(\bar{z},\bar{\bf x})$:
\begin{align}\label{scalar bubu eom eads}
    \left[z^2 \partial^2_z+(1-d)z\partial_z-(z^2k^2+m^2)\right]G_{\Delta^\pm}(z,\bar{z};{\bf  k})=-\frac{\delta(z-\bar{z})}{\sqrt{g}}\,.
\end{align}
The solution $G_{
\Delta^+}(z,\bar{z};{\bf  k})$ corresponds to Dirichlet(normalisable) boundary condition and $G_{
\Delta^-}(z,\bar{z};{\bf  k})$ corresponds to Neumann(non-normalisable) boundary condition respectively. We can use the following identity of Bessel functions in terms of the auxiliary variable $p$:
 \begin{align}
\int_{0}^{\infty}p\mathrm{d}p\;J_{i\nu}(pz)J_{i\nu}(p\bar{z})=z^{-1}\delta(z-\bar{z}),
 \end{align}
and the bulk-to-bulk propagator $G_{
\Delta^+}(z,\bar{z};{\bf  k})$ has the following form\footnote{
The expression $G_{\frac{d}{2}+i\nu}(z,{\bar z};{\bf k})$ of the bulk-to-bulk propagator with Dirichlet boundary condition is analytic in terms of the parameter $\nu$ and we can get the expression for the Neumann one $G_{\frac{d}{2}-i\nu}(z,{\bar z};{\bf k})$ just by sending $\nu\to -\nu$.
} \cite{Raju:2010by,Raju:2011mp}: 
\begin{align}
   G_{\frac{d}{2}+i\nu}(z,{\bar z};{\bf k})&=\int_0^\infty \frac{{\rm d}p^2}{2}\frac{z^{\frac{d}{2}}J_{i\nu}(pz)J_{i\nu}(p{\bar z}){\bar z}^{\frac{d}{2}}}{{\bf k}^2+p^2}.
\end{align}
We can also get the Mellin-Barnes integral representation of  the scalar bulk-to-bulk propagator $G_{\frac{d}{2}+i\nu}(u,{\bar u};{\bf k})$ by using the Mellin representations  of the Bessel functions given in Eq.\eqref{Bessels}:
\begin{subequations}
  \begin{align}
  G_{\frac{d}{2}+i\nu}(u,\bar{u};{\bf  k})&= \int^\infty_0 \frac{{\rm d}z}{z} \frac{{\rm d}{\bar z}}{{\bar z}}\, G_{\frac{d}{2}+i\nu}(z,\bar{z};{\bf  k}) \;z^{2u-\frac{d}{2}} {\bar z}^{2{\bar u}-\frac{d}{2}}\\&=\frac{1}{8}\int_0^\infty \frac{{\rm d}p^2}{p^2+{\bf k}^2}\frac{\Gamma(u+\frac{i\nu}{2})\Gamma(\bar{u}+\frac{i\nu}{2})}{\Gamma(1-u+\frac{i\nu}{2})\Gamma(1-\bar{u}+\frac{i\nu}{2})}\left(\frac{p}{2}\right)^{-2(u+\bar{u})},
\end{align}  
\end{subequations}
where $u,\bar{u}$ are the internal Mellin variables correspond to the radial coordinates $z,\bar{z}$ respectively. If we evaluate  the $p^2$ integral by using the following standard integration result:
\begin{align}\label{p2intcsc}
    \int_0^\infty {\rm d}p^2\frac{p^{-2(u+\bar{u}+n)}}{p^2+{\bf k}^2}=&\pi \csc(\pi(u+\bar{u}+n))k^{-2(u+\bar{u}+n)};\quad\text{if }\quad 0<\mathrm{Re}[u+\bar{u}]+n<1,
\end{align}
we get the following expression for the bulk-to-bulk propagator in terms of the internal Mellin variables $u$ and $\bar{u}$ \cite{Sleight:2020obc,Sleight:2021plv,Abhishek:2025oki}:
\begin{align}\label{scalar bulk  to bulk mellin}
   G_{\frac{d}{2}+i\nu}(u,\bar{u};{\bf  k}) &= \frac1{16\pi} \csc(\pi(u+\bar{u}))\; \omega_{\nu}(u,\bar{u})\Gamma(u\pm \tfrac{i\nu}{2})\Gamma(\bar{u}\pm \tfrac{i\nu}{2})\left(\frac{k}{2}\right)^{-2 u-2 \bar{u}}.
\end{align}
The function $\omega_{\nu}(u,\bar{u})$ that appeared in the above general scalar bulk-to-bulk propagator  expression in Eq.\eqref{scalar bulk  to bulk mellin} has the following form,\footnote{Here, we have used the following identity for the Cosecant in terms of the Gamma functions:
\begin{align}\label{bi local mellin}
    \pi \csc(\pi(v))=\Gamma(v)\Gamma(1-v).
\end{align}
}
\begin{align}\label{projector bc}
    \omega_{\nu}(u,\bar{u})=2\sin \left(\pi  \left(u-\tfrac{i \nu }{2}\right)\right) \sin \left(\pi  \left(\bar{u}-\tfrac{i \nu }{2}\right)\right)\,,
\end{align}
and $\omega_{\pm\nu}(u,\bar{u})$ projects  the boundary behaviour  of the  field with the boundary scaling dimensions $\Delta^\pm = \frac{d}{2}\pm i\nu$, by  canceling the pole contributions coming from the Gamma functions $\Gamma\left(u\mp\tfrac{i\nu}{2}\right)$ and $\Gamma\left(\bar{u}\mp\tfrac{i\nu}{2}\right)$. This can be viewed when we take the boundary limit by sending $z\to 0$, and the leading contribution $z^{\frac{d}{2}\pm i\nu}$ comes  from the poles\footnote{The Gamma functions $\Gamma(u\pm \tfrac{i\nu}{2})$ have the following series of poles:
\begin{equation}
    u = \mp \tfrac{i\nu}{2}-n; \quad\text{where, } n\in \mathbb{N}_0.
\end{equation}
} of  the Gamma functions $\Gamma(u\pm \tfrac{i\nu}{2})$ at  $u = \mp \tfrac{i\nu}{2}$. Likewise for the $\bar{z}\to 0$ limit the leading contribution ${\bar z}^{\frac{d}{2}\pm i\nu}$  comes from  the poles ${\bar u} = \mp \tfrac{i\nu}{2}$ in $\Gamma({\bar u}\pm \tfrac{i\nu}{2})$. We will see this behaviour in detail while defining the bulk-to-boundary propagators. After taking the sum over all the residues from the $n$-th pole at $u=-n-\frac{i\nu}{2}$, and then doing the remaining $\bar{u}$ integral, we get the following form of the scalar bulk-to-bulk propagator with the path-ordering $\bar{z} > z$,
\begin{align}
   G_{\frac{d}{2}+i\nu}(z,\bar{z};{\bf  k})&= z^{\frac{d}{2}}{\bar z}^{\frac{d}{2}}\;I_{i\nu}(kz)K_{i\nu}(k\bar{z});\qquad \bar{z} > z,
\end{align}
where $I_{i\nu}(kz)$ and $K_{i\nu}(k\bar{z})$ are the modified Bessel functions of the first and second kind, respectively. The ordering $\bar{z} > z$ comes from the ordering of the integration contours for the $u$ and $\bar{u}$ Mellin variables, respectively. In terms of step functions, we can express the general scalar bulk-to-bulk propagator as,
\begin{equation}\label{standard bubu sc eads}
   G_{\frac{d}{2}+i\nu}(z,\bar{z};{\bf  k}) = z^{\frac{d}{2}}{\bar z}^{\frac{d}{2}}\left[\theta\left(z-{\bar z}\right)K_{i\nu}\left(k z\right)I_{i\nu}\left(k {\bar z}\right)+\theta\left({\bar z}-z\right)I_{i\nu}\left(k z\right)K_{i\nu}\left(k {\bar z}\right)\right],
\end{equation}
which is another well-known expression for the  bulk-to-bulk propagator in EAdS$_{d+1}$ \cite{Liu:1998ty}. Since, the expression of $G_{\frac{d}{2}+i\nu}(u,\bar{u};{\bf  k})$ in Eq.\eqref{scalar bulk  to bulk mellin} is symmetric under the pair of internal Mellin variables $u$ and $\bar{u}$,  the choice of integration contour  ordering between $u$, and $\bar{u}$ variables originates the step functions. 
\subsection{Bulk-to-boundary propagator}\label{scalar bubo}

We now  define the bulk-to-boundary scalar propagator from the Mellin representation of bulk-to-bulk propagator $G_{\frac{d}{2}+i\nu}(u,\bar{u};{\bf  k})$ in Eq.(\ref{scalar bulk  to bulk mellin}) by asymptotically expanding it in the boundary limit $\bar{z}\to 0$ where $\bar{z}\ll z$. To evaluate the expression for the general scalar bulk-to-boundary propagator, we start with the following inverse Mellin integral:
\begin{equation}
    G_{\frac{d}{2}+i\nu}(z,\bar{z};{\bf  k})  =\int^{+i\infty}_{-i\infty} \frac{{\rm d}u}{(2\pi i)}\frac{{\rm d}\bar{u}}{(2\pi i)}\;4G_{\frac{d}{2}+i\nu}(u,\bar{u};{\bf  k})\;z^{\frac{d}{2}-2u} \;\bar{z}^{\frac{d}{2}-2 \bar{u}}.
\end{equation}
First we shift the variable $u \to u - {\bar u}$:
\begin{align}
    G_{\frac{d}{2}+i\nu}(z,\bar{z};{\bf  k})  &=\int^{+i\infty}_{-i\infty} \frac{{\rm d}u\;{\rm d}\bar{u}}{(2\pi i)^2}\frac{\Gamma(u)\Gamma(1-u)\Gamma(u-\bar{u}+\frac{i\nu}{2})\Gamma(\bar{u}+\frac{i\nu}{2})}{2\Gamma(1-u+\bar{u}+\frac{i\nu}{2})\Gamma(1-\bar{u}+\frac{i\nu}{2})}\left(\frac{k}{2}\right)^{-2u}z^{\frac{d}{2}-2( u-\bar{u})} \bar{z}^{\frac{d}{2}-2 \bar{u}},
\end{align}
and then evaluate the  $\bar{u}$ integral by closing the contour from the left by considering the pole at $\bar{u}=-\frac{i\nu}{2}-n,\quad n\in \mathbb{N}_0$. In the limit $\bar{z}\ll z$ the $n=0$ pole dominates, and we get the following expression with the Mellin variable shift $u\to u-\frac{i\nu}{2}$,
\begin{align}
  \hspace*{-0.3cm} G_{\frac{d}{2}+i\nu}(z,\bar{z};{\bf  k})  &= \bar{z}^{\frac{d}{2}+i\nu} \left[ \left(\frac{k}{2}\right)^{i
    \nu} \frac{z^{\frac{d}{2}}}{2\Gamma\left(1+i\nu\right)}  \int^{+i\infty}_{-i\infty} \frac{{\rm d}u}{2\pi i}\,\Gamma\left(u\pm\tfrac{i\nu}{2}\right)
    \left(\frac{kz}{2}\right)^{-2 u} +O({\bar z})\, \right].
\end{align}
In terms of the Mellin integral representation of the modified Bessel function of the second kind in Eq.\eqref{Bessels}, one can define the scalar bulk-to-boundary propagator as \cite{Abhishek:2025oki}:
\begin{subequations}\label{EAdS bubo scalar}
   \begin{align}
   K_{\frac{d}{2}+i\nu}\left(z;{\bf k}\right)&=  \lim_{{\bar z}\to 0} \left[{\bar z}^{-\left(\frac{d}{2}+i\nu\right)} G_{\frac{d}{2}+i\nu}(z,\bar{z};{\bf  k})\right]\\
    &= \left(\frac{k}{2}\right)^{i\nu}\frac{z^{\frac{d}{2}}}{\Gamma(i\nu+1)}K_{i\nu}(kz),
\end{align}  
\end{subequations}
which is the well-known expression in the literature \cite{Gubser:1998bc}. The above bulk-to-boundary propagator is the solution of the homogeneous equation of motion in Eq.(\ref{Massive scalar EOM}) for the general massive scalar fields in EAdS$_{d+1}$ with the following boundary condition,
\begin{equation}
    \lim_{z\to 0}\left[z^{-\left(\frac{d}{2}-i\nu\right)}K_{\frac{d}{2}+i\nu}\left(z;{\bf k}\right)\right]=\frac{1}{2i\nu}.
\end{equation}
In general, we keep the spectral index arbitrary here, but for theories with conformally coupled scalars we will consider $\nu=-\frac{i}{2}$ in EAdS$_{d+1}$. {In later sections we will work with the normalisable modes only and will use the notations $G_{i\nu}(z,\bar{z};{\bf  k})$ and $K_{i\nu}\left(z;{\bf k}\right)$  instead of $G_{\frac{d}{2}+i\nu}(z,\bar{z};{\bf  k})$ and $K_{\frac{d}{2}+i\nu}\left(z;{\bf k}\right)$ for bulk-to-bulk and bulk-to-boundary propagators respectively.}

\subsection{Scalar QED interaction}\label{Scalar QED interaction}

Let us now introduce some interaction theory involving the general massive scalar fields in EAdS$_{d+1}$, and the simplest one is the theory of scalar QED. The scalar QED action for a massive complex scalar field $\varphi(z,{\bf x})$ of mass $m$, minimally coupled to the massless spin-1 photons $A_\mu(z,{\bf x})$ with the QED coupling constant $e$ is following,
\begin{align}\label{Scalar QED action}
    S_{QED}=&\int \mathrm{d}z\;\mathrm{d}^d{\bf x}\;\sqrt{g}\left[\frac{1}{4}g^{\mu\rho}g^{\nu\sigma}F_{\mu\nu}F_{\rho\sigma}+g^{\mu\nu}\left(D_\mu\varphi\right)^*\left(D_\nu\varphi\right)+m^2\varphi^*\varphi\right],
\end{align}
where the covariant derivative is defined as $D_\mu:=\nabla_\mu+ieA_\mu$, and we have:
\begin{align}
    &F_{\mu\nu}=\nabla_\mu A_\nu-\nabla_\nu A_\mu=\left(\partial_\mu A_\nu-\Gamma^\lambda_{\mu\nu}A_\lambda\right)-\left(\partial_\nu A_\mu-\Gamma^\lambda_{\mu\nu}A_\lambda\right)=\partial_\mu A_\nu-\partial_\nu A_\mu,\nonumber\\
&D_\mu\varphi=\left(\nabla_\mu+ieA_\mu\right)\varphi=\partial_\mu\varphi+ieA_\mu\varphi.
\end{align}
The three- and four-point interaction Lagrangian terms from the above scalar QED action in Eq.\eqref{Scalar QED action} are given by,
\begin{align}
    {\mathcal{L}}_{A\varphi^*\varphi}(z,{\bf x})=-ie\;g^{\mu\nu}A_\mu\left(\varphi^*(\partial_\nu\varphi)-(\partial_\nu\varphi^*)\varphi\right),\qquad
    {\mathcal{L}}_{AA\varphi^*\varphi}(z,{\bf x})=e^2\;g^{\mu\nu}A_\mu A_\nu\varphi^*\varphi.
\end{align}
Here we are taking the theory with complex scalars charged under the $U(1)$ gauge group, but we can always decompose them in terms of a pair of two real scalar fields $(\phi_1,\phi_2)$ as,
\begin{equation}
    \varphi:=\frac{\phi_1+i\phi_2}{\sqrt{2}}.
\end{equation}
In terms of these real scalar field pair $\phi_a=(\phi_1,\phi_2)$ and with the axial guage condition $A_z(z,{\bf x})=0$ we have the following three- and four-point bulk interaction vertices\footnote{We have to multiply with an extra $-ve$ sign to the vertices because in the Euclidean version of path integral we have $e^{-S_{E}}$, with the Euclidean action $S_E$.} in the momentum space:
\begin{align}
    {V}_{A\phi_1\phi_2}=&-ie(2\pi)^d\delta^{(d)}({\bf{k}}_1+{\bf{k}}_2+{\bf{k}}_3)\int_{z_0}^{\infty}\frac{\mathrm{d}z}{z^{d-1}}\delta^{ij}\left(k_{1}-k_{2}\right)_j\phi_1(z,{\bf{k}}_1)\phi_2(z,{\bf{k}}_2)A_i(z,{ \bf {k}}_3),\label{two scalar one photon vertex}\\
    {V}_{AA\phi_a\phi_a}=&-2{e^2}(2\pi)^d\delta^{(d)}({\bf{k}}_1+{\bf{k}}_2+{\bf{k}}_3+{\bf{k}}_4)\int_{z_0}^{\infty}\frac{\mathrm{d}z}{z^{d-1}}\delta^{ij}\phi_a(z,{\bf{k}}_1)\phi_a(z,{\bf{k}}_2)A_i(z,{ \bf {k}}_3)A_j(z,{ \bf {k}}_4)\label{two scalar  two photon vertex}.
\end{align}
In the four-point vertex there is no interaction between the scalar fields $\phi_1$ and $\phi_2$, like in the three-point one. The boundary limit is achieved by sending $z_0\to 0$. To make our life simple we define the following shorthand notation for the tensorial part involved in the above vertices,
\begin{align}\label{scalar QED vertex factors}
    \mathcal{V}_{3;\text{QED}}^i({\bf{k}}_1,{\bf{k}}_2,{\bf{k}}_3)=&\delta^{ij}\left(k_{1}-k_{2}\right)_j,\qquad
    \mathcal{V}_{4;\text{QED}}^{ij}({\bf{k}}_1,{\bf{k}}_2,{\bf{k}}_3,{\bf{k}}_4)=\delta^{ij}.
\end{align}
We will use these vertex factors to compute three- and four-point correlators for the conformally coupled scalars interacting with massless spin-1 fields in the later sections. The mass term $m^2\varphi^*\varphi$ in the above action dictates that both the real scalar fields $\phi_1$ and $\phi_2$ have same mass and hence their spectral indices should be related as $\nu_1=\pm\nu_2$.
\section{Pure Yang-Mills theory}\label{Yang-Mills action}

 After establishing the ingredients for spin-0 scalars, it is now time to introduce the theories for massless spin-1 particles like gluons and photons in the EAdS$_{d+1}$ background.\footnote{In \cite{Marotta:2024sce}, the authors studied the propagators for a massive spin-1 field in EAdS$_{d+1}$ space.} Let us start by defining  the action for the pure YM theory for massless gluons with the coupling constant $\mathrm{g}$ and $SU(N)$ as the gauge group,
\begin{align}\label{YM action}
     S_{YM}=&\int \mathrm{d}z\;\mathrm{d}^d{\bf x}\;\sqrt{g}\left[\frac{1}{2}g^{\mu\rho}g^{\nu\sigma}tr(F_{\mu\nu}F_{\rho\sigma})\right].
\end{align}
The covariant derivative in terms of the spin-1 bulk field $A_\mu$ is, $D_\mu:=\nabla_\mu-i\mathrm{g}A_\mu$, and the Yang-Mills fields strength is $F_{\mu\nu}=t^{\mathrm{a}}F^\mathrm{a}_{\mu\nu}:=\partial_\mu A_\nu-\partial_\nu A_\mu -i\mathrm{g}[A_\mu,A_\nu]$, with the generators $t^\mathrm{a}\in SU(N)$.\footnote{We are following the convention of the QFT book by Srednicki \cite{Srednicki:2007qs} as following: 
\begin{equation}\label{Color group conventions}
tr(t^\mathrm{a}t^\mathrm{b})=\frac{\delta^{\mathrm{{ab}}}}{2},\quad \text{and }\quad [t^\mathrm{a},t^\mathrm{b}]=if^{\mathrm{{abc}}}t^\mathrm{c}.
\end{equation} } 
%
\subsection{Bulk-to-bulk propagator}\label{vector bubu}

In this section, we define the bulk-to-bulk propagator for the massless gluons following the same steps we did for the massive general scalar in the previous section \ref{Theory of scalar}. To define the bulk-to-bulk propagator, let us focus on the kinetic part of the Yang-Mills action. If we consider the axial guage condition for the radial component of the gauge field $A^\mathrm{a}_z(z,{\bf x})=0$, the equation of motion for $A^\mathrm{a}_i(z,{\bf x})$ modes becomes,\footnote{We are keeping  ${\bf k\cdot A}\neq0$ to keep track of the longitudinal modes of the gluons because we are interested  to check the Ward identities with the full correlator expression.}
\begin{align}
    &\delta^{ij}\Big\{(\partial_zz^{3-d}\partial_zA^\mathrm{a}_j)+z^{3-d}\delta^{kl}(\partial_k\partial_lA^\mathrm{a}_j)\Big\}-\Big\{z^{3-d}\delta^{ik}\delta^{jl}(\partial_k\partial_lA^\mathrm{a}_j)\Big\}=0.
\end{align}
In the Fourier space with the solution $A^\mathrm{a}_i(z,{\bf k})$ in terms of the $d$-dimensional spatial momentum ${\bf k}$, we have the following homogeneous equation of motion,
\begin{align}\label{EOM YM}
    &\left[\delta^{ij}\left\{z^{3-d}\partial^2_z+({3-d})z^{2-d}\partial_z\right\}-z^{3-d}k^2\Big\{\delta^{ij}-\frac{k^ik^j}{k^2}\Big\}\right]A^\mathrm{a}_j(z,{\bf k})=0.
\end{align}
The bulk-to-boundary propagator $K^\mathrm{ab}_{ij,i\nu}(z;{\bf k})$ is the solution of the above homogeneous equation of motion, and the bulk-to-bulk propagator in momentum space $G^\mathrm{ab}_{ij,i\nu}(z,\bar{z};{\bf k})$, between the two bulk points $(z,{\bf x})$ and $(\bar{z},\bar{\bf x})$ is the solution of the above equation with the  Dirac delta unit source term  defined by,
 \begin{align}
     \left[\delta^{k}_{i}\left\{z^{2}\partial^2_z+({3-d})z\partial_z\right\}-z^{2}k^2\pi^{k}_{i}\right]G^\mathrm{ab}_{kj,i\nu}(z,\bar{z};{\bf k})=-z^{d-1}{\delta_{ij}\delta^\mathrm{ab}}\delta(z-\bar{z}),
 \end{align}
where the orthogonal projector is $\pi_{ij}:=\delta_{ij}-\frac{k_ik_j}{k^2}$. For the massless spin-1 particles in EAdS$_{d+1}$, the spectral parameter is $\nu=\pm i\left(\frac{d}{2}-1\right)$. The conformal dimension $\Delta^{+}=d-1$ with $\nu=- i\left(\frac{d}{2}-1\right)$ corresponds to the boundary conserved current with the Dirichlet boundary condition. On the other hand, $\Delta^{-}=1$ with $\nu=+ i\left(\frac{d}{2}-1\right)$ corresponds to the outgoing radiation at the boundary  with the Neumann boundary condition. Like the scalars, we can check that the solution for the massless spin-1 bulk-to-bulk propagator is,\footnote{In \cite{Raju:2011mp,Raju:2010by}, the author computed the bulk-to-bulk propagator expression  in the $(d+1)$-dimensional Lorenzian $AdS$ background.}
 \begin{align}
     G^\mathrm{ab}_{ij,i\nu}(z,\bar{z};{\bf k})=\delta^\mathrm{ab}\int_{0}^{\infty}{\frac{\mathrm{d}p^2}{2}}\frac{z^{\frac{d}{2}-1}J_{i\nu}(pz)J_{i\nu}(p\bar{z})\bar{z}^{\frac{d}{2}-1}}{{\bf k}^2+p^2}\mathcal{T}_{ij}.
 \end{align}
The projector, $\mathcal{T}_{ij}=\delta_{ij}+\frac{k_jk_j}{p^2}$ just projects the modes orthogonal to the $d$-dimensional momentum ${\bf k}$ when hits the pole at $p^2=-{\bf k}^2$ and reduces to the orthogonal projector $\pi_{ij}=\delta_{ij}-\frac{k_jk_j}{k^2}$.   With the use of the Mellin-Barnes representation of the Bessel functions given in Eq.\eqref{Bessels}, we have,
\begin{align}
    G^\mathrm{ab}_{ij,i\nu}(z,\bar{z};{\bf k})&=\int_{-i\infty}^{+i\infty}\frac{\mathrm{d}u}{2\pi i}\frac{\mathrm{d}\bar{u}}{2\pi i}\;4G^\mathrm{ab}_{ij,i\nu}(u,\bar{u};{\bf k})z^{-2u+\frac{d}{2}-1}\bar{z}^{-2\bar{u}+\frac{d}{2}-1},
\end{align}
where the bulk-to-bulk propagator in the Mellin space has the following expression \cite{Abhishek:2025oki}:
\begin{align}
   G^\mathrm{ab}_{ij,i\nu}(u,\bar{u};{\bf k})
    &=\frac{\delta^\mathrm{ab}}{8}\int_0^\infty \frac{\mathrm{d}p^2}{{\bf k}^2+p^2}\frac{\Gamma(u+\frac{i\nu}{2})\Gamma(\bar{u}+\frac{i\nu}{2})}{\Gamma(1-u+\frac{i\nu}{2})\Gamma(1-\bar{u}+\frac{i\nu}{2})}\left(\frac{p}{2}\right)^{-2(u+\bar{u})}\left(\delta_{ij}+\frac{k_jk_j}{p^2}\right).
\end{align}
Now using the standard integral given in Eq.\eqref{p2intcsc}, we can integrate out the $p$-variable and express $G^\mathrm{ab}_{ij,i\nu}(u,\bar{u};{\bf k})$ in terms of two different contour prescriptions for the two terms in $\mathcal{T}_{ij}$:
\begin{align}\label{Spin 1 bubu Mellin}
    G^\mathrm{ab}_{ij,i\nu}(u,\bar{u};{\bf k})=&\frac1{16\pi}\left[\delta_{ij}\csc(\pi(u+\bar{u}))+\frac{k_i k_j}{k^2}\,\csc(\pi(u+\bar{u}+1))\right]\nonumber\\
    &\times\omega_{\nu}(u,\bar{u})\Gamma(u\pm \tfrac{i\nu}{2})\Gamma(\bar{u}\pm \tfrac{i\nu}{2})\left(\frac{k}{2}\right)^{-2 (u+ \bar{u})},
\end{align}
where, we have used the same boundary projector function $\omega_{\nu}(u,\bar{u})$ as defined in Eq.\eqref{projector bc} for the general scalars. If we represent Cosecants in terms of Gamma functions by Eq.\eqref{bi local mellin}, the two integrals coming from the two terms of $\mathcal{T}_{ij}$ have different pole structures from the Gamma functions. The term proportional to $\delta_{ij}$ has poles at,
\begin{align}
    u=-\bar{u}-n, \text{ and } u=-\bar{u}+1+n, \quad \forall n\in \mathbb{N}_0.
\end{align}
Similarly the term proportional to $k_i k_j$ has poles at,
\begin{align}
    u=-\bar{u}+m, \text{ and } u=-\bar{u}-1-m, \quad \forall m\in\mathbb{N}_0.
\end{align}
To combine both the terms of $\mathcal{T}_{ij}$, we have to shift the contour from $-1-\mathrm{Re}[\bar{u}]<\mathrm{Re}[u]<-\mathrm{Re}[\bar{u}]$ to $-\mathrm{Re}[\bar{u}]<\mathrm{Re}[u]<1-\mathrm{Re}[\bar{u}]$ for the second integral proportional to $k_i k_j$ and add the residue for the pole at $u=-\bar{u}$:
\begin{align}\label{BuBu vector cosec}
    G^\mathrm{ab}_{ij,i\nu}(u,\bar{u};{\bf k})=&\frac1{16\pi}\pi_{ij}\left[\csc(\pi(u+\bar{u}))\;\omega_{\nu}(u,\bar{u})\Gamma(u\pm \tfrac{i\nu}{2})\Gamma(\bar{u}\pm \tfrac{i\nu}{2})\left(\frac{k}{2}\right)^{-2 (u+ \bar{u})}\right]\nonumber\\
    &-\frac1{16\pi}\frac{k_i k_j}{k^2}\left[\csc(\pi(u+\bar{u}+1))\;\omega_{\nu}(u,\bar{u})\Gamma(u\pm \tfrac{i\nu}{2})\Gamma(\bar{u}\pm \tfrac{i\nu}{2})\left(\frac{k}{2}\right)^{-2 (u+ \bar{u})}\right]_{u=-\bar{u}}.
\end{align}
The contour around $u=-\bar{u}$ is clockwise, which yields an additional negative sign in the residue. Below we have shown the pole strructure of $\Gamma(u+\bar{u}+1)\Gamma(-u-\bar{u})$, from the term proportional to $\frac{k_jk_j}{k^2}\pi
\csc(\pi(u+\bar{u}+1))$.
 \begin{equation*}
	    \begin{tikzpicture}                             
		\draw[->,line width=0.03cm ] (-3, 0) -- (3,0);
		\draw[->,line width=0.03cm] (0, -2) -- (0,2);
        \draw[ForestGreen, thick, ->] (-0.7, -1.5) -- (-0.7,1);
		\draw[ForestGreen, thick] (-0.7, 1) -- (-0.7,1.5);
        \node at (0.3, 0.3) {$-\bar{u}$};
        \node[WildStrawberry] at (1, 0) {$\bullet$};
        \node[WildStrawberry] at (2,0) {$\bullet$};
        \node[WildStrawberry] at (0, 0) {$\bullet$};
        \node[MidnightBlue] at (-1, 0) {$\bullet$};
        \node[MidnightBlue] at (-2, 0) {$\bullet$};
        \node at (-2, -0.3) {$-2$};
        \node at (-1, -0.3) {$-1$};
        \node at (2, -0.3) {$2$};
        \node at (1, -0.3) {$1$};
        \node at (-3.3, 0) {$\cdots$};
        \node at (3.5, 0) {$\mathrm{Re}[u]$};
        \node at (4.2, 0) {${}$};
        \node at (0, 2.5) {$\mathrm{Im}[u]$};
	\end{tikzpicture}
 \begin{tikzpicture}                             
		\draw[->,line width=0.03cm ] (-3, 0) -- (3,0);
		\draw[->,line width=0.03cm] (0, -2) -- (0,2);
        \draw[ForestGreen, thick, ->] (0.8, -1.5) -- (0.8,1);
		\draw[ForestGreen, thick] (0.8, 1) -- (0.8,1.5);
  \draw[ForestGreen, thick, 
        decoration={markings, mark=at position 0.625 with {\arrow{<}}},
        postaction={decorate}
        ]
        (0,0) circle (0.7);
        \node at (0.3, 0.3) {$-\bar{u}$};
        \node[WildStrawberry] at (1, 0) {$\bullet$};
        \node[WildStrawberry] at (2,0) {$\bullet$};
        \node[WildStrawberry] at (0, 0) {$\bullet$};
        \node[MidnightBlue] at (-1, 0) {$\bullet$};
        \node[MidnightBlue] at (-2, 0) {$\bullet$};
        \node at (-2, -0.3) {$-2$};
        \node at (-1, -0.3) {$-1$};
        \node at (2, -0.3) {$2$};
        \node at (1, -0.3) {$1$};
        \node at (-3.3, 0) {$\cdots$};
        \node at (3.5, 0) {$\mathrm{Re}[u]$};
        \node at (0, 2.5) {$\mathrm{Im}[u]$};
	\end{tikzpicture}
 \end{equation*}
The combined contour integral proportional to the orthogonal projector $\pi_{ij}$ is similar to the general scalar case, and the integral can be done following the steps in Section \ref{scalar bubu}. After doing the contour integrals with respect to the Mellin variables $u$ and $\bar{u}$, the transverse part of the gluon bulk-to-bulk propagator proportional to $\pi_{ij}$ reads,
\begin{align}\label{transverse EAdS bubu vector}
    G^{\mathrm{ab},\perp}_{ij,i\nu}(z,\bar{z};{\bf k})=&\delta^\mathrm{ab}\Bigg[\pi_{ij}{z^{\frac{d}{2}-1}\bar{z}^{\frac{d}{2}-1}}\Big(\theta(z-\bar{z})K_{i\nu}(kz)I_{i\nu}(k\bar{z})+\theta(\bar{z}-z)I_{i\nu}(kz)K_{i\nu}(k\bar{z})\Big)\Bigg],
\end{align}
and the longitudinal part proportional to $\frac{k_i k_j}{k^2}$ has the following expression:
\begin{align}\label{longitudinal EAdS bubu vector}
    G^{\mathrm{ab},\parallel}_{ij,i\nu}(z,\bar{z};{\bf k})=&\frac{\delta^\mathrm{ab}}{4\pi}\frac{k_i k_j}{k^2}\int_{-i\infty}^{+i\infty}\frac{\mathrm{d}u}{2\pi i}\frac{\mathrm{d}\bar{u}}{2\pi i}z^{-2u+\frac{d}{2}-1}\bar{z}^{-2\bar{u}+\frac{d}{2}-1}\nonumber\\
    &\times\csc(\pi(u+\bar{u}+1))\;\omega_{\nu}(u,\bar{u})\Gamma(u\pm \tfrac{i\nu}{2})\Gamma(\bar{u}\pm \tfrac{i\nu}{2})\left(\frac{k}{2}\right)^{-2 (u+ \bar{u})}\Bigg{|}_{u=-\bar{u}},
\end{align}
where, the spectral index for the massless gluon $\nu=\pm i\left(\frac{d}{2}-1\right)$ corresponds to Neumann and Dirichlet boundary conditions respectively. If we consider the Dirichlet boundary condition with the scaling dimension $\Delta^+=d-1$ for $\nu=-i\left(\frac{d}{2}-1\right)$ and do the contour integrals for the longitudinal mode along with the transverse one, we get in total:
\begin{align}\label{Dirichlet EAdS bubu vector}
    G^{\mathrm{ab}}_{ij,i\nu}(z,\bar{z};{\bf k})=\delta^\mathrm{ab}&\Bigg[\theta(z-\bar{z})\Big(\pi_{ij}{(z\bar{z})^{\frac{d}{2}-1}}K_{\frac{d}{2}-1}(kz)\;I_{\frac{d}{2}-1}(k\bar{z})+\frac{k_ik_j}{k^2}\frac{\bar{z}^{d-2}}{d-2}\Big)\nonumber\\
    &+\theta(\bar{z}-z)\Big(\pi_{ij}{(z\bar{z})^{\frac{d}{2}-1}}I_{\frac{d}{2}-1}(kz)\;K_{\frac{d}{2}-1}(k\bar{z})+\frac{k_ik_j}{k^2}\frac{{z}^{d-2}}{d-2}\Big)\Bigg].
\end{align}
This is the well-known expression in the literature \cite{Marotta:2024sce,Moga:2025gdy} for the massless spin-1 bulk-to-bulk propagator in EAdS$_{d+1}$ with Dirichlet boundary condition.

\subsection{Bulk-to-boundary propagator}\label{vector bubo}

Similar to the general scalar case, we can extract the expression for the spin-1 bulk-to-boundary propagator $K^\mathrm{ab}_{ij,i\nu}(z;{\bf k})$ from the bulk-to-bulk propagator $G^\mathrm{ab}_{ij,i\nu}(z,\bar{z};{\bf k})$, if we expand it in the limit $\bar{z}\ll z$ when $\bar{z}\to 0$ and we have the following massless spin-1 bulk-to-boundary propagator in EAdS$_{d+1}$ \cite{Abhishek:2025oki},
%
   \begin{align}\label{EAdS bubo vector}
   K^\mathrm{ab}_{ij,i\nu}\left(z;{\bf k}\right)&=  \lim_{{\bar z}\to 0} \left[{\bar z}^{-\left(\frac{d}{2}-1+i\nu\right)} G^\mathrm{ab}_{ij,i\nu}(z,\bar{z};{\bf k})\right]\nonumber\\
    &= \delta^\mathrm{ab}\left[\pi_{ij}\left(\frac{k}{2}\right)^{i\nu}\frac{z^{\frac{d}{2}-1}}{\Gamma(i\nu+1)}K_{i\nu}(kz)+\frac{k_ik_j}{k^2}\frac{z^{\frac{d}{2}-1-i\nu}}{2i\nu}\right],
\end{align}  
%
where $K_{i\nu}(kz)$ is the modified Bessel function of second kind. We can check that this solution for the bulk-to-boundary propagator satisfies the homogeneous equation of motion in Eq.\eqref{EOM YM} with the following normalisable boundary conditions,\footnote{For the normalisable boundary condition, the spectral parameter has the value: $\nu=-i(\frac{d}{2}-1)$, and the bulk-to-boundary propagator has the following expression \cite{Marotta:2024sce}:
   \begin{align}\label{Dirichlet EAdS bubo vector}
   K^\mathrm{ab}_{ij,i\nu}\left(z;{\bf k}\right)
    &= \delta^\mathrm{ab}\left[\pi_{ij}\left(\frac{k}{2}\right)^{\frac{d}{2}-1}\frac{z^{\frac{d}{2}-1}}{\Gamma(\frac{d}{2})}K_{\frac{d}{2}-1}(kz)+\frac{k_ik_j}{k^2}\frac{1}{d-2}\right].
\end{align}  
}
\begin{equation}
    \lim_{z\to 0}\left[z^{-\left(\frac{d}{2}-1-i\nu\right)}K^\mathrm{ab}_{ij,i\nu}\left(z;{\bf k}\right)\right]=\frac{\delta^\mathrm{ab}}{2i\nu}\delta_{ij}.
\end{equation}
{We can define the colour-stripped bulk-to-bulk and bulk-to-boundary propagators by stripping out the gauge group colour factors in the following way:
\begin{equation}
    G^\mathrm{ab}_{ij,i\nu}(z,\bar{z};{\bf k}) :=\delta^\mathrm{ab}G_{ij,i\nu}(z,\bar{z};{\bf k}),\qquad K^\mathrm{ab}_{ij,i\nu}\left(z;{\bf k}\right):=\delta^\mathrm{ab}K_{ij,i\nu}\left(z;{\bf k}\right).
\end{equation}
The expressions for the colour-stripped bulk-to-bulk and bulk-to-boundary propagators $G_{ij,i\nu}(z,\bar{z};{\bf k}) $, and $K_{ij,i\nu}\left(z;{\bf k}\right)$ respectively can also be considered as the propagators for the theory with Abelian $U(1)$ gauge group or say for massless photons in EAdS$_{d+1}$ background.}

\subsection{Three- and four-point gluon vertices}

 Now, the three- and four-gluon self-interaction vertices from the pure YM action given in Eq.\eqref{YM action},    with the momentum space solution $A^\mathrm{a}_i(z,{\bf k})$ and the axial gauge condition $A^\mathrm{a}_z=0$, are the following:
\begin{align}\label{YM gluon vertices}
    {V}_{AAA}=&i\mathrm{g}(2\pi)^d\delta^{(d)}( {\bf{k}}_1+{\bf{k}}_2+{\bf{k}}_3)\int_{z_0}^{\infty} \frac{\mathrm{d}z}{z^{d-3}}A^{\mathrm{a}}_i(z,{\bf k}_1)A^{\mathrm{b}}_j(z,{\bf k}_2)A^{\mathrm{c}}_k(z,{\bf k}_3)\nonumber\\
    &\times f^{\mathrm{abc}}\left[(k_1-k_2)^k\delta^{ij}+(k_2-k_3)^i\delta^{jk}+(k_3-k_1)^j\delta^{ik}\right],\nonumber\\
    {V}_{AAAA}=& -{\mathrm{g}^2}(2\pi)^d\delta^{(d)}( {\bf{k}}_1+{\bf{k}}_2+{\bf{k}}_3+{\bf{k}}_4)\int_{z_0}^{\infty} \frac{\mathrm{d}z}{z^{d-3}}A^{\mathrm{a}}_i(z,{\bf k}_1)A^{\mathrm{b}}_j(z,{\bf k}_2)A^{\mathrm{c}}_k(z,{\bf k}_3)A^{\mathrm{d}}_l(z,{\bf k}_4)\nonumber\\
    &\times[f^{\mathrm{abe}}f^{\mathrm{ecd}}(\delta^{ik}\delta^{jl}-\delta^{il}\delta^{jk})+f^{\mathrm{ace}}f^{\mathrm{edb}}(\delta^{il}\delta^{kj}-\delta^{ij}\delta^{kl})+f^{\mathrm{ade}}f^{\mathrm{ebc}}(\delta^{ij}\delta^{lk}-\delta^{ik}\delta^{jl})].
\end{align}
If we use the following group theoretic identities in terms of traces for $SU(N)$:
\begin{align}\label{colour trace}
if^{\mathrm{abc}}&=2\left[tr(t^{\mathrm{a}}t^{\mathrm{b}}t^{\mathrm{c}})-tr(t^{\mathrm{b}}t^{\mathrm{a}}t^{\mathrm{c}})\right],\nonumber\\
f^{\mathrm{abe}}f^{\mathrm{ecd}}&=-2\left[tr(t^{\mathrm{a}}t^{\mathrm{b}}t^{\mathrm{c}}t^{\mathrm{d}})-tr(t^{\mathrm{a}}t^{\mathrm{b}}t^{\mathrm{d}}t^{\mathrm{c}})-tr(t^{\mathrm{a}}t^{\mathrm{c}}t^{\mathrm{d}}t^{\mathrm{b}})+tr(t^{\mathrm{a}}t^{\mathrm{d}}t^{\mathrm{c}}t^{\mathrm{b}})\right],
\end{align}
the colour ordered three- and four-point vertices become,\footnote{The colour ordering $[\mathrm{a}_1\mathrm{a}_2\cdots\mathrm{a}_n]$ is defined by the terms that is proportional to the following trace $tr(t^{\mathrm{a}_1}t^{\mathrm{a}_2}\cdots t^{\mathrm{a}_n})$.
}
\begin{align}
    {V}^{[\mathrm{abc}]}_{AAA}=& 2\mathrm{g}(2\pi)^d\delta^{(d)}\left(\sum_{a=1}^3 {\bf{k}}_a\right)\;\mathcal{V}^{ijk}_{3;\text{YM}}( {\bf{k}}_1,{\bf{k}}_2,{\bf{k}}_3)\int_{z_0}^{\infty} \frac{\mathrm{d}z}{z^{d-3}} A_i(z,{\bf k}_1)A_j(z,{\bf k}_2)A_k(z,{\bf k}_3),\label{3 gluon vertex}\\
   {V}^{[\mathrm{abcd}]}_{AAAA}=& 4{\mathrm{g}^2}(2\pi)^d\delta^{(d)}\left(\sum_{a=1}^4 {\bf{k}}_a\right)\;\mathcal{V}^{ijkl}_{4;\text{YM}}( {\bf{k}}_1,{\bf{k}}_2,{\bf{k}}_3,{\bf{k}}_4) \int_{z_0}^{\infty} \frac{\mathrm{d}z}{z^{d-3}}A_i(z,{\bf k}_1)A_j(z,{\bf k}_2)A_k(z,{\bf k}_3)A_l(z,{\bf k}_4).\label{4 gluon vertex}
\end{align}
Similar to scalar QED, we  defined the following shorthand notation for the vertex factors with spacetime indices,
\begin{align}
    &\mathcal{V}^{ijk}_{3;\text{YM}}( {\bf{k}}_1,{\bf{k}}_2,{\bf{k}}_3)=\left[(k_1-k_2)^k\delta^{ij}+(k_2-k_3)^i\delta^{jk}+(k_3-k_1)^j\delta^{ik}\right],\nonumber\\
   &\mathcal{V}^{ijkl}_{4;\text{YM}}( {\bf{k}}_1,{\bf{k}}_2,{\bf{k}}_3,{\bf{k}}_4)=[\delta^{ik}\delta^{jl}-\frac{1}{2}(\delta^{il}\delta^{jk}+\delta^{ij}\delta^{kl})].\label{pure YM vertex factors}
\end{align}
We compute the colour ordered gluon amplitudes using these vertices in the following sections.
\section{Three-point contact diagrams}\label{Three-point contact diagrams}

In this section, with the ingredients defined in previous sections, we compute simple three-point contact Witten diagrams involving conformally coupled scalars and massless photons, as well as diagrams with gluons in the EAdS$_{d+1}$ background. Before getting involved in the computation, we will first take a look at the values of the spectral parameter ($\nu$) for the conformally coupled scalars and massless spin-1 gauge fields (photons and gluons) depending on the Dirichlet(normalisable) and Neumann(non-normalisable) boundary conditions:
\begin{align}\label{BC for spin 0 1}
   \text{Normalisable conformally coupled scalar:}\qquad &\nu=- \frac{i}{2};\quad \Delta^+=\frac{d+1}{2}\nonumber\\
   \text{Non-normalisable conformally coupled scalar:}\qquad &\nu=+ \frac{i}{2};\quad \Delta^-=\frac{d-1}{2}\nonumber\\
   \text{Normalisable spin-1/boundary conserved current:}\qquad &\nu=- i(\frac{d}{2}-1);\quad \Delta^+=d-1\nonumber\\
   \text{Non-normalisable spin-1/outgoing radiation:}\qquad &\nu=+ i(\frac{d}{2}-1);\quad \Delta^-=1.
\end{align}
To have an analytic expression for the correlators and make our Mellin-Barnes integrations simple, in our computation presented here, we take the spectral indices for both the conformally coupled scalars and massless spin-1 gauge fields to be $-\frac{i}{2}$ with a Dirichlet boundary condition. Although we keep the general spacetime dimension to be $d+1$ for the contour integrations, and at the final step of our computation, we take the $d=3$ dimensional limit to have the boundary correlator expressions in the EAdS$_{3+1}$ background. In our convention, we will take all the fields to have outgoing $d$-dimensional spatial momentum with respect to the vertices of bulk Witten diagrams.

\subsection{Two conformally coupled scalars with a massless photon }\label{Two conformally coupled scalars with a massless photon}

In scalar QED, the simplest interaction process is the three-point contact diagram of two general massive scalars coupled to a photon in EAdS$_{d+1}$ with a common bulk point $(z,{\bf x})$ as depicted below:\footnote{The arrow in the scalar lines shows the charge flow with respect to the vertex.}
 \begin{equation*}
 \begin{tikzpicture}                             \filldraw[color=blue!30, fill=red!5, very thick](0,0) circle (2);
 \begin{scope}[decoration={
    markings,
    mark=at position 0.5 with {\arrow{>}}}
    ] 
    \draw[WildStrawberry, thick, postaction={decorate}] (0,0) -- (1.4,1.4);
    \draw[MidnightBlue, thick, postaction={decorate}] (1.4,-1.4) -- (0,0);
\end{scope}
  \draw[thick, snake=snake] (-2,0) -- (0,0);
  \node at (-2.8, 0) {$J({\bf k}_3)$};
  \node at (0.8, 0) {$(z,{\bf x})$};
  \node at (2.3, 1.5) {$\Phi_{+e}({\bf k}_1)$};
  \node at (2.3, -1.5) {$\Phi_{-e}({\bf k}_2)$};
  \node at (0, 0) {$\bullet$};
  \node at (-2, 0) {$\bullet$};
  \node at (1.4, 1.4) {$\bullet$};
  \node at (1.4, -1.4) {$\bullet$};
	\end{tikzpicture}
 \end{equation*}
As discussed in Section \ref{Scalar QED interaction}, the two conformally coupled real scalar fields $\phi_1(z,{\bf k}_1)$ and $\phi_2(z,{\bf k}_2)$ have equal masses and, consequently, identical spectral indices, $\nu_1=\nu_2=-\frac{i}{2}$. The scalar fields $\phi_1$ and $\phi_2$ form an oppositely charged pair, with charges $+e$ and $-e$, respectively,\footnote{The scalar boundary operators $\Phi^{(\nu)}$ for the bulk fields $\phi_1$ and $\phi_2$ are the same, and the only difference is that they are oppositely charged due to electromagnetic charge conservation from the bulk point of view. To distinguish the boundary scalar operators, we will call them $\Phi^{(\nu)}_{+e}$ and $\Phi^{(\nu)}_{-e}$, respectively, depending on their charge.} and are coupled to the massless photon field $A_\mu(z,{\bf k}_3)$, whose spectral parameter is $\nu_3=-i(\frac{d}{2}-1)$. We adopt the convention that, at the interaction vertex, $\phi_1$ carries outgoing momentum ${\bf k}_1$ and charge $+e$, while $\phi_2$ carries outgoing momentum ${\bf k}_2$ and charge $-e$. With these conventions, we proceed to compute the following three-point correlator:
\begin{align}\label{two scalar one photon correlator}
\langle \Phi_{+e}^{(\nu_1)}({\bf k}_1)&\Phi_{-e}^{(\nu_2)}({\bf k}_2)J^{(\nu_3)}({\bf k}_3)\rangle=(2\pi)^{d}\delta^{(d)}({\bf k}_1+{\bf k}_2+{\bf k}_3)\;\mathcal{A}_{\phi_1\phi_2A}({\bf k}_1,{\bf k}_2,{\bf k}_3|{\boldsymbol \epsilon}_3),
\end{align}
 where the three-point amplitude in terms of the scalar QED vertex factor:
 \begin{align}
     \mathcal{V}_{3;\text{QED}}^i({\bf k}_1,{\bf k}_2,{\bf k}_3)=(k_1-k_2)^i,
 \end{align}
 defined in Eq.\eqref{scalar QED vertex factors} and the $d$-dimensional null auxiliary vector ${\boldsymbol{ \epsilon}}_3$ for the spin-1 conserved current is following:
\begin{align}
\mathcal{A}_{\phi_1\phi_2A}({\bf k}_1,{\bf k}_2,{\bf k}_3|{\boldsymbol \epsilon}_3)=-ie\;\mathcal{V}_{3;\text{QED}}^i\;\epsilon_{3}^j\;\mathcal{I}_{ij}({\bf k}_1,{\bf k}_2,{\bf k}_3),
\end{align}
 and the contact three-point integral in terms of bulk-to-boundary propagators in Eqs\eqref{EAdS bubo scalar} and \eqref{EAdS bubo vector} is as follows,
\begin{align}
\mathcal{I}_{ij}({\bf k}_1,{\bf k}_2,{\bf k}_3)=\int_{z_0}^{\infty} \frac{\mathrm{d}z}{z^{d-1}}K_{i\nu_1}(z;{\bf k}_1)K_{i\nu_2}(z;{\bf k}_2)K_{{ij};i\nu_3}(z;{\bf k}_3).
\end{align}
 To simplify our calculations, let us define the following shorthand notation for the orthogonal projector of massless photon field:
\begin{align}
    \pi_3^{ij}:=\delta^{ij}-\kappa^{ij}_3; \qquad \kappa^{ij}_3:=\frac{k_3^ik_3^j}{k_3^2}.
\end{align}
 The resulting correlator $\langle \Phi_{+e}^{(\nu_1)}({\bf k}_1)\Phi_{-e}^{(\nu_2)}({\bf k}_2)J^{(\nu_3)}({\bf k}_3)\rangle$ can be decomposed into two contributions, proportional to $\pi_3$ and $\kappa_3$, respectively. We begin with the simpler contribution $\mathcal{I}^\kappa_{ij}({\bf k}_1,{\bf k}_2,{\bf k}_3)$ of the above integral which is proportional to $\kappa_3$. This contribution involves only two scalar bulk-to-boundary propagators and the longitudinal component of the spin-1 bulk-to-boundary propagator, as defined in Eqs.\eqref{EAdS bubo scalar} and \eqref{EAdS bubo vector}. Thus, we have,
\begin{align}
\mathcal{I}^\kappa_{ij}({\bf k}_1,{\bf k}_2,{\bf k}_3)
&=\frac{\kappa_{3;ij}}{2^3i\nu_3}\prod_{a=1,2}\int_{-i\infty}^{
    +i\infty}\frac{\mathrm{d}s_a}{2\pi i}\; \frac{{\Gamma(s_a\pm\frac{i\nu_a}{2})}}{\Gamma(i\nu_a+1)}\left(\frac{k_a}{2}\right)^{-2s_a+i\nu_a}\left(\int^{\infty}_{z_0}\frac{\mathrm{d}z}{z^{d-1}}z^{d-2(s_1+s_2)}\right).
\end{align}
The following $z$-integral converges when $\text{Re}[s_1+s_2]>1$,
\begin{align}
    \int^{\infty}_{z_0}\frac{\mathrm{d}z}{z^{d-1}}z^{d-2(s_1+s_2)}=-\frac{z_0^{2-2(s_1+s_2)}}{2-2(s_1+s_2)},
\end{align}
and in the boundary limit when $z_0\to 0$, the leading contribution comes from the pole $2-2(s_1+s_2)\sim 0$, which is captured by the following delta function:\footnote{See \cite{Sleight:2019hfp}, for the delta function identity:
\begin{align}
    \int_0^\infty \frac{\mathrm{d}z}{z}z^s=2\pi\;\delta(is)=2\pi i\;\delta(s).
\end{align}
Since the contour integration over the Mellin variable $s$ is along the imaginary axis from $-i\infty$ to $+i\infty$, we can take $is\in\mathbb{R}$ within this range, and we have the following functional integral:
\begin{align}
    \int_{-i\infty}^{+i\infty}\frac{\mathrm{d}s}{2\pi i}2\pi\;\delta(is)f(s)=f(0).
\end{align}
}
\begin{align}
    \lim_{z_0\to 0}\left[\int^{\infty}_{z_0}\frac{\mathrm{d}z}{z^{d-1}}z^{d-2(s_1+s_2)}\right]=\lim_{z_0\to 0}\left[-\frac{z_0^{2-2(s_1+s_2)}}{2-2(s_1+s_2)}\right]=2\pi i\; \delta(2-2(s_1+s_2)).
\end{align}
We can do the integral over the $s_1$ variable first on the support of the above delta function. If we take the spectral parameters for the conformally coupled scalars with same the masses and for the photon to be $\nu_1=\nu_2=\nu_3=-\frac{i}{2}$, the above expression simplifies by using the Gamma function duplication identity:
\begin{align}\label{gamma duplication}
    \Gamma(s\pm\frac{1}{4})=2^{-2s+\frac{3}{2}}\sqrt{\pi}\Gamma(2s-\frac{1}{2}),
\end{align}
and after doing the $s_2$ integral\footnote{The integral over $s_2$ has the following form (see appendix A.1 of \cite{Sleight:2019mgd}):
\begin{align}\label{Stadard Int 1}
    \int_{-i\infty}^{+i\infty}\frac{\mathrm{d}s_a}{2\pi i}{{\Gamma\left(2s_a-\frac{1}{2}\right)\Gamma\left(t-2s_a\right)}}\;y^{2s_a} =\frac{\sqrt{y+1}}{2}{\Gamma\left(t-\frac{1}{2}\right)\left(\frac{1}{y}+1\right)^{-t}},
\end{align}
with following  $t=\frac{3}{2}$, and $y=\frac{k_1}{k_2}$ respectively.} we finally have:
\begin{align}
\mathcal{I}^\kappa_{ij}({\bf k}_1,{\bf k}_2,{\bf k}_3)
&={\kappa_{3;ij}}\left[2{k_2^\frac{1}{2}k_1^{-\frac{3}{2}}}\int_{-i\infty}^{
    +i\infty}\frac{\mathrm{d}s_2}{2\pi i}{\Gamma(2s_2-\frac{1}{2})\Gamma(-2s_2+\frac{3}{2})}\left({\frac{k_2}{k_1}}\right)^{-2s_2}\right]\nonumber\\
    &=\frac{\kappa_{3;ij}}{(k_1+k_2)}.
\end{align}

The computation of the contribution proportional to $\pi_3$ in the stripped correlator involves the scalar and the transverse part of the photon bulk-to-boundary propagators by Eq.\eqref{EAdS bubo scalar} and \eqref{EAdS bubo vector} respectively:
\begin{align}
\mathcal{I}^\pi_{ij}({\bf k}_1,{\bf k}_2,{\bf k}_3)=&\frac{\pi_{3;ij}}{2^3}\prod_{a=1}^3\int_{-i\infty}^{
    +i\infty}\frac{\mathrm{d}s_a}{2\pi i}\; \frac{{\Gamma(s_a\pm\frac{i\nu_a}{2})}}{\Gamma(i\nu_a+1)}\left(\frac{k_a}{2}\right)^{-2s_a+i\nu_a}\left(\int^{\infty}_{z_0}{\mathrm{d}z}\, z^{\frac{d}{2}-2(s_1+s_2+s_3)}\right).
\end{align}
Now, with the spectral parameter $\nu_3=-\frac{i}{2}$ for the boundary conserved current corresponding to the massless photon, the calculation again gets simplified by the Gamma function duplication formula in Eq.\eqref{gamma duplication}. The $z$-integral converges when $\text{Re}[s_1+s_2+s_3]>\frac{1}{2}+\frac{d}{4}$, and in the limit ${z_0\to 0}$ the leading contribution comes from $\frac{d}{2}-2(s_1+s_2+s_3)+1\sim 0$,
\begin{align}
    \lim_{z_0\to 0}\int^{\infty}_{z_0}{\mathrm{d}z}\, z^{\frac{d}{2}-2(s_1+s_2+s_3)}=2\pi i\;\delta(\frac{d}{2}-2(s_1+s_2+s_3)+1).
\end{align}
We can do the $s_3$ integration by replacing $s_3=-s_1-s_2+\frac{d}{4}+\frac{1}{2}$ with the  support of the delta function and we get:
\begin{align}
&{\pi_3}\frac{2^2\sqrt{k_1k_2}}{k_3^{\frac{d+1}{2}}}\int_{-i\infty}^{
    +i\infty}\frac{\mathrm{d}s_1}{2\pi i}\frac{\mathrm{d}s_2}{2\pi i}{\Gamma(2s_1-\frac{1}{2})\Gamma(2s_2-\frac{1}{2})\Gamma(-2s_1-2s_2+\frac{d+1}{2})}{\left(\frac{k_3}{k_1}\right)}^{2s_1}{\left(\frac{k_3}{k_2}\right)}^{-2s_2},
\end{align}
and if we do the the $s_2$ and $s_1$ integrals respectively using the standard integral given in Eq.\eqref{Stadard Int 1} we finally have:
\begin{align}
\mathcal{I}^\pi_{ij}({\bf k}_1,{\bf k}_2,{\bf k}_3)=&\pi_{3;ij}\left(\frac{\Gamma(\frac{d-1}{2})}{(k_1+k_2+k_3)^{\frac{d-1}{2}}}\right).
\end{align}
We can check that the above result is well-behaved in the limit when the spacetime dimension $d\to3$. 

Imposing the constraint enforced by the momentum-conserving delta function $\delta^{(3)}({\bf k}_1+{\bf k}_2+{\bf k}_3)$ in Eq.\eqref{two scalar one photon correlator}, we obtain the following expression for the correlator in EAdS$_{3+1}$ after contracting with the auxiliary vector ${\boldsymbol{\epsilon}_3}$ and the other tensorial structures of the vertex,
\begin{align}\label{photon and  two scalar amplitude}
    \langle \Phi_{+e}^{(-\frac{i}{2})}&({\bf k}_1)\Phi_{-e}^{(-\frac{i}{2})}({\bf k}_2)J^{(-\frac{i}{2})}({\bf k}_3)\rangle \nonumber\\
    &=(2ie)\left[\frac{1}{(k_1+k_2+k_3)}{{\bf k}_2\cdot{\boldsymbol{\epsilon}_3}}+\frac{(k_1-k_2+k_3)}{2k_3(k_1+k_2+k_3)}{{\bf k}_3\cdot{\boldsymbol{\epsilon}_3}}\right](2\pi)^{3}\delta^{(3)}({\bf k}_1+{\bf k}_2+{\bf k}_3).
\end{align}
The above expression agrees with the boundary correlator in momentum-space obtained in \cite{Baumann:2020dch,Sleight:2021iix}, which was computed using a slightly different approach.

\subsubsection{Ward-Takahashi identity}

To verify that our three-point correlator in Eq.\eqref{photon and  two scalar amplitude}, involving two electromagnetically oppositely charged conformally coupled scalars and a massless photon in an EAdS$_{3+1}$ background, is consistent with the Ward–Takahashi identity, we replace the auxiliary vector ${\boldsymbol{\epsilon}}_3$ by the spatial momentum, ${\bf k}_3$ of the external photon:
\begin{align}
    &\langle \Phi_{+e}^{(-\frac{i}{2})}({\bf k}_1)\Phi_{-e}^{(-\frac{i}{2})}({\bf k}_2)J^{(-\frac{i}{2})}({\bf k}_3)\rangle\Big{|}_{{\boldsymbol \epsilon}_3\to {\bf k}_3}=ie(k_1-k_2).
\end{align}
This result matches the expected Ward-Takahashi identity result  with one  spin-1 current (${J}$) and two general scalar operators ($\Phi$) given in \cite{Baumann:2020dch}:
\begin{align}
    k_3^i\langle \Phi_{e_1}({\bf k}_1) \Phi_{e_2}({\bf k}_2)J_{i}({\bf k}_3)\rangle
    &=-e_1\langle \Phi_{e_1}({\bf k}_1+{\bf k}_3) \Phi_{e_2}({\bf k}_2)\rangle-e_2\langle \Phi_{e_1}({\bf k}_1) \Phi_{e_2}({\bf k}_2+{\bf k}_3)\rangle, 
\end{align}
 with total electromagnetic charge conservation $e_1+e_2=0$ and the two-point scalar correlator \cite{Sleight:2021iix}: $\langle \Phi_{e}^{(-\frac{i}{2})}({\bf k}_1) \Phi_{-e}^{(-\frac{i}{2})}(-{\bf k}_1)\rangle\propto |{\bf k}_1|$. In our case the scalar QED coupling is $e_1=e$. The conformal symmetry also constrains that the two scalar boundary operators should have the same shadow scaling dimensions for a non-vanishing scalar two-point function. 

\subsection{Three-gluon interaction}\label{Three-gluon contact}

We now compute the three-point gluon contact diagram in pure YM theory in the EAdS$_{d+1}$ background. To simplify the evaluation of the Mellin-Barnes integrals, we initially fix the spectral index to $\nu=-\frac{i}{2}$ for each of the external gluon legs. The computation is carried out for this specific choice of spectral indices, and only at the final stage do we specialise to the physical case of three boundary dimensions, $d=3$.
In addition, we retain the longitudinal modes of the gluon bulk-to-boundary propagators throughout the computation. This allows us to explicitly examine the resulting three-point boundary correlator and verify its consistency with the Ward-Takahashi identity. Following the strategy adopted in the scalar QED computation, we first introduce the orthogonal projector:
\begin{align}
    \pi_a^{ij}:=\delta^{ij}-\kappa^{ij}_a; \qquad \kappa^{ij}_a:=\frac{k_a^ik_a^j}{k_a^2},
\end{align}
 for the $a$-th gluon with outgoing momentum ${\bf k}_a$.  The three-point gluon contact Witten diagram with the common bulk point $(z,{\bf x})$ is depicted as follows:
 \begin{equation*}
 \begin{tikzpicture}                             
 \filldraw[color=blue!30, fill=red!5, very thick] (0,0) circle (2);
  \draw[BrickRed, thick,
    decorate,
    decoration={
      coil,
      aspect=0.5,
      segment length=5pt,
      amplitude=5pt
    }
  ] (0,0) -- (1.4,1.4);
  \draw[Blue, thick,
    decorate,
    decoration={
      coil,
      aspect=0.5,
      segment length=5pt,
      amplitude=5pt
    }
  ] (0,0) -- (1.4,-1.4);
  \draw[PineGreen, thick,
    decorate,
    decoration={
      coil,
      aspect=0.5,
      segment length=5pt,
      amplitude=5pt
    }
  ] (-2,0) -- (0,0);
  \node at (-2.8, 0) {$J^\mathrm{c}({\bf k}_3)$};
  \node at (2.2, -1.5) {$J^\mathrm{b}({\bf k}_2)$};
  \node at (2.2, 1.5) {$J^\mathrm{a}({\bf k}_1)$};
  \node at (1.0, 0) {$(z,{\bf x})$};
  \node at (0, 0) {$\bullet$};
  \node at (-2, 0) {$\bullet$};
  \node at (1.4, 1.4) {$\bullet$};
  \node at (1.4, -1.4) {$\bullet$};
	\end{tikzpicture}
 \end{equation*}
Using the expression of three-point contact gluon vertex in Eq.\eqref{3 gluon vertex}, we now compute the following colour ordered three-point correlator:
\begin{align}\label{3 point gluon amplitude}
    \langle J^{(\nu_1)}({\bf k}_1)J^{(\nu_2)}({\bf k}_2)J^{(\nu_3)}({\bf k}_3)\rangle^{[\mathrm{abc}]} 
=&(2\pi)^d\delta^{(d)}( {\bf{k}}_1+{\bf{k}}_2+{\bf{k}}_3)\;\mathcal{A}^{[\mathrm{abc}]}_{AAA}({\bf k}_1,{\bf k}_2,{\bf k}_3|{\boldsymbol \epsilon}_1,{\boldsymbol \epsilon}_2,{\boldsymbol \epsilon}_3),
\end{align}
where in terms of the three-point gluon vertex factor defined in Eq.\eqref{pure YM vertex factors}, the colour ordered three-point gluon amplitude is,
\begin{align}
    \mathcal{A}^{[\mathrm{abc}]}_{AAA}({\bf k}_1,{\bf k}_2,{\bf k}_3|{\boldsymbol \epsilon}_1,{\boldsymbol \epsilon}_2,{\boldsymbol \epsilon}_3)=&2\mathrm{g}\;\mathcal{V}^{ijk}_{3;\text{YM}}\;\epsilon^{i'}_{1}\epsilon^{j'}_{2}\epsilon^{k'}_{3}\;\mathcal{I}_{ijk,i'j'k'}( {\bf{k}}_1,{\bf{k}}_2,{\bf{k}}_3).
\end{align}
Here, $\boldsymbol{\epsilon}_a$ denotes the auxiliary vector associated with the external gluon of momentum ${\bf k}_a$. We use $\mathrm{a},\mathrm{b},\mathrm{c}$ for the colour indices of $SU(N)$ and $a=1,2,3$ for the particle labels.\footnote{Throughout this paper, roman indices $\{\mathrm{a}\}$ denote colour indices of $SU(N)$, whereas the latin ones $\{a\}$ label the external particles.} We will focus on evaluating the three-point contact integral $\mathcal{I}_{ijk,i'j'k'}$ with the gluon bulk-to-boundary propagators defined in Eq.\eqref{EAdS bubo vector}:
\begin{align}
    \mathcal{I}_{ijk,i'j'k'}( {\bf{k}}_1,{\bf{k}}_2,{\bf{k}}_3)=&\int_{z_0}^{\infty} \frac{\mathrm{d}z}{z^{d-3}}K_{ii',i\nu_1}(z;{\bf k}_1)K_{jj',i\nu_2}(z;{\bf k}_2)K_{kk',i\nu_3}(z;{\bf k}_3),
\end{align}
and to do so, we collect different tensorial structures from each of the bulk-to-boundary propagators and calculate them separately.  By implementing the  general contact expression derived in Appendix \ref{n-point gluon contact diagram}, in total we have:
\begin{align}\label{3 point contact gluon integral result}
\mathcal{I}_{ijk,i'j'k'}&( {\bf{k}}_1,{\bf{k}}_2,{\bf{k}}_3)\nonumber\\
=&\Bigg[\frac{\pi_1\pi_2\pi_3}{k_{123}}+\left(\frac{\pi_1\pi_2\kappa_3}{k_{12}}+\frac{\pi_2\pi_3\kappa_1}{k_{23}}+\frac{\pi_3\pi_1\kappa_2}{k_{13}}\right)+\left(\frac{\pi_1\kappa_2\kappa_3}{k_1}+\frac{\pi_2\kappa_3\kappa_1}{k_2}+\frac{\pi_3\kappa_1\kappa_2}{k_3}\right)\Bigg]_{ijk,i'j'k'},
\end{align}
where the total energy sum $k_{12\cdots n}$ is defined in Eq.\eqref{Energy sum}. We first note that, upon contracting the tensorial part of the three-gluon vertex factor in Eq.\eqref{pure YM vertex factors} with the longitudinal structures of the bulk-to-boundary propagators, all terms proportional to $\kappa_1^{ii'}\kappa_2^{jj'}\kappa_3^{kk'}$ vanish identically:
\begin{align}\label{three kappa vanishing vertex}
&\kappa_1^{ii'}\kappa_2^{jj'}\kappa_3^{kk'}\;\left[(k_1-k_2)_k\delta_{ij}+(k_2-k_3)_i\delta_{jk}+(k_3-k_1)_j\delta_{ik}\right]\;\epsilon_{1,i'}\epsilon_{2,j'}\epsilon_{3,k'}=0,
\end{align}
and the final answer for colour ordered three-point gluon correletor in $(3+1)$-dimensional EAdS space is:\footnote{In \cite{Bzowski:2013sza,Armstrong:2020woi}, the full momentum-space three-point correlator of conserved currents in the three-dimensional boundary CFT dual to pure YM theory in AdS$_{3+1}$ was reconstructed using conformal symmetry and Ward identities.}
\begin{align}\label{3 gluon amp Final}
& \langle  J^{(-\frac{i}{2})}({\bf k}_1)J^{(-\frac{i}{2})}({\bf k}_2)J^{(-\frac{i}{2})}({\bf k}_3)\rangle^{[\mathrm{abc}]}\nonumber\\
=&2\mathrm{g}\;\Bigg[({\bold k}_1- {\bold k}_2)\cdot{\boldsymbol \epsilon}_3\Bigg\{\left(\frac{{\boldsymbol \epsilon}_1\cdot{\boldsymbol \epsilon}_{2}}{k_{123}}\right)+\frac{({\bold k}_1\cdot{\boldsymbol \epsilon}_1)({\bold k}_1\cdot{\boldsymbol \epsilon}_2)}{k_1^2}\left(\frac{1}{k_{23}}-\frac{1}{k_{123}}\right)\nonumber\\
&\hspace{0.2cm}+\frac{({\bold k}_2\cdot{\boldsymbol \epsilon}_1)({\bold k}_2\cdot{\boldsymbol \epsilon}_2)}{k_2^2}\left(\frac{1}{k_{31}}-\frac{1}{k_{123}}\right)+\frac{({\bold k}_1\cdot {\bold k}_2)({\bold k}_1\cdot{\boldsymbol \epsilon}_1)({\bold k}_2\cdot{\boldsymbol \epsilon}_2)}{k_1^2k_2^2}\left(\frac{1}{k_3}-\frac{1}{k_{23}}-\frac{1}{k_{31}}+\frac{1}{k_{123}}\right)\Bigg\}\nonumber\\
&\hspace{0.2cm}+\frac{(({\bold k}_1-{\bold k}_2)\cdot {\bold k}_3)({\bold k}_3\cdot{\boldsymbol \epsilon}_3)}{k_3^2}\Bigg\{{({\boldsymbol \epsilon}_1\cdot{\boldsymbol \epsilon}_{2})}\left(\frac{1}{k_{12}}-\frac{1}{k_{123}}\right)+\frac{({\bold k}_1\cdot{\boldsymbol \epsilon}_1)({\bold k}_1\cdot{\boldsymbol \epsilon}_2)}{k_1^2}\left(\frac{1}{k_2}-\frac{1}{k_{12}}-\frac{1}{k_{23}}+\frac{1}{k_{123}}\right)\nonumber\\
&\hspace{0.2cm}+\frac{({\bold k}_2\cdot{\boldsymbol \epsilon}_1)({\bold k}_2\cdot{\boldsymbol \epsilon}_2)}{k_2^2}\left(\frac{1}{k_1}-\frac{1}{k_{12}}-\frac{1}{k_{31}}+\frac{1}{k_{123}}\right)\Bigg\}+\text{Cyc $(1\;2\;3)$}\Bigg](2\pi)^3\delta^{(3)}\left( \sum_{a=1}^3{\bf{k}}_a\right).
\end{align}
As a consistency check, we may impose the transversality condition on the auxiliary vector:\footnote{In the literature \cite{Baumann:2020dch,Sleight:2021iix}, the transverse  auxiliary vector (${\boldsymbol\epsilon}$) is identified with the polarisation vector (${\boldsymbol\xi}$).}
\begin{align}
{\bf k}_a\cdot{\boldsymbol{\epsilon}}_a=0,
\qquad a=1,2,3,
\end{align}
for all three external gluons. Under this condition, our result agrees with the three-point correlator obtained in \cite{Raju:2012zs,Albayrak:2018tam} for the AdS$_{3+1}$ background. We next proceed to verify the Ward-Takahashi identity directly using the full result in Eq.\eqref{3 gluon amp Final}, without imposing the transversality condition on the external gluon auxiliary vectors. This provides a non-trivial check of our computation.
\subsubsection{Ward-Takahashi identity}

Replacing the auxiliary vector $\boldsymbol{\epsilon}_3$ with external gluon spatial momentum $\mathbf{k}_3$ in the final result of three-point gluon correlator in Eq.\eqref{3 gluon amp Final}, and using momentum conservation, $\mathbf{k}_1+\mathbf{k}_2+\mathbf{k}_3=0$, we obtain:
\begin{align}
&\langle J^{(-\frac{i}{2})}({\bf k}_1)J^{(-\frac{i}{2})}({\bf k}_2)J^{(-\frac{i}{2})}({\bf k}_3)\rangle^{[\mathrm{abc}]}\Big{|}_{\boldsymbol{\epsilon}_3\to {\bf k}_3}\nonumber\\
    =&2\mathrm{g}\;\Bigg[k_1\left\{({\boldsymbol\epsilon}_1\cdot{\boldsymbol\epsilon}_2)-\frac{({\bf k}_1\cdot{\boldsymbol\epsilon}_1)({\bf k}_1\cdot{\boldsymbol\epsilon}_2)}{k_1^2}\right\}-k_2\left\{({\boldsymbol\epsilon}_1\cdot{\boldsymbol\epsilon}_2)-\frac{({\bf k}_2\cdot{\boldsymbol\epsilon}_1)({\bf k}_2\cdot{\boldsymbol\epsilon}_2)}{k_2^2}\right\}\Bigg](2\pi)^3\delta^{(3)}\left( \sum_{a=1}^3{\bf{k}}_a\right), 
\end{align}
which agrees with the Ward-Takahashi identity. For the three-point boundary correlator with spin-1 non-abelian conserved currents (${ J}^\mathrm{a}$) in YM theory, the Ward-Takahashi identity dictates the following relation \cite{Maldacena:2011nz,Bzowski:2013sza,Armstrong:2020woi},
\begin{align}
    k_3^l\;\langle J_i^\mathrm{a}({\bf k}_1) J_j^\mathrm{b}({\bf k}_2)J_l^\mathrm{c}({\bf k}_3)\rangle
    &=f^\mathrm{adc}\langle J^\mathrm{d}_i({\bf k}_1+{\bf k}_3) J^\mathrm{b}_j({\bf k}_2)\rangle-f^\mathrm{dbc}\langle J^\mathrm{a}_i({\bf k}_1) J^\mathrm{d}_j({\bf k}_2+{\bf k}_3)\rangle, 
\end{align}
with the following expression for two-point spin-1 conserved current correlator \cite{Bzowski:2013sza,Armstrong:2020woi}:
\begin{align}
    \langle J_i^\mathrm{a}({\bf k}_1) J_j^\mathrm{b}(-{\bf k}_1)\rangle
    &\propto\delta^\mathrm{ab}\left(\delta_{ij}-\frac{k_{1,i}k_{1,j}}{k_1^2}\right)|{\bf k}_1|, 
\end{align}
upto local contact terms. The non-trivial consistency check of our EAdS boundary correlators via the Ward–Takahashi identity becomes particularly interesting for higher-point functions involving both exchange and contact interactions. We address these for the four-point cases in the next section.

\section{Four-point diagrams}\label{Four-point diagrams}

In the previous section \ref{Three-point contact diagrams}, we have computed the three-point contact boundary correlators in EAdS with scalars and massless spin-1 particles. Now in this section, we will compute the four-point contact and exchanged diagrams for the Compton type interaction between two charged conformally coupled scalars with two massless photons in scalar QED and four-gluon interaction in pure YM theory, respectively. Like in the previous section, we take the spectral parameters for the conformally coupled scalars and for the massless spin-1 vector fields (photons and gluons) to be $\nu=-\frac{i}{2}$ with Dirichlet(normalisable) boundary condition, see Eq.\eqref{BC for spin 0 1}. We keep the spacetime dimension $d$ arbitrary throughout the computation and take the limit $d\to3$ only at the final stage, thereby avoiding singularities associated with special values of the spacetime dimension.
\subsection{Compton interaction between conformally coupled scalars with photons}\label{Compton 4 pt}

In scalar QED, we consider the Compton process involving two charge-neutral massless photons $A_\mu$ and two conformally coupled real scalars $\phi_1$. The corresponding four-point Compton correlator receives contributions from both contact and exchanged Witten diagrams with a conformally coupled scalar $\phi_2(z,{\bf p})$ exchanged in the bulk.\footnote{Similarly, we can evaluate the $ \phi_1$-exchanged diagram with  $\phi_2$ scalar fields in the external legs.} We first compute the four-point contact diagram, followed by exchange diagrams. Combining these contributions gives the complete correlator, with the bulk interaction vertices determined by the rules in Eqs.\eqref{two scalar one photon vertex} and \eqref{two scalar two photon vertex}. We adopt the convention that all fields carry outgoing $d$-dimensional spatial momenta at each bulk vertex.

\subsubsection{Four-point contact}\label{Compton Four-point contact}

Let us first compute the four-point contact Witten diagram with a common bulk point $(z,{\bf x})$ described below:
 \begin{equation*}
 \begin{tikzpicture}                             
 \filldraw[color=blue!30, fill=red!5, very thick] (0,0) circle (2);
 \begin{scope}[decoration={
    markings,
    mark=at position 0.5 with {\arrow{>}}}
    ] 
    \draw[WildStrawberry, thick, postaction={decorate}] (1.4,1.4) -- (0,0);
    \draw[WildStrawberry, thick, postaction={decorate}] (0,0) -- (-1.4,-1.4);
\end{scope}
  \draw[thick, snake=snake] (0,0) -- (-1.4,1.4);
  \draw[thick, snake=snake] (0,0) -- (1.4,-1.4);
  \node at (2.2, -1.5) {$J({\bf k}_3)$};
  \node at (2.2, 1.5) {$\Phi_{-e}({\bf k}_4)$};
  \node at (-2.2, -1.5) {$\Phi_{+e}({\bf k}_2)$};
  \node at (-2.2, 1.5) {$J({\bf k}_1)$};
  \node at (0, 0) {$\bullet$};
  \node at (0, -0.6) {$(z,{\bf x})$};
  \node at (1.4, 1.4) {$\bullet$};
  \node at (1.4, -1.4) {$\bullet$};
  \node at (-1.4, 1.4) {$\bullet$};
  \node at (-1.4, -1.4) {$\bullet$};
	\end{tikzpicture}
 \end{equation*}
The bulk electromagnetic charge conservation dictates that one of the outgoing scalar fields, $\phi_1(z,{\bf k}_2)$, should have opposite charge with respect to the other $\phi_1(z,{\bf k}_4)$ field. In the above Witten diagram, we indicate the charge flow and mention the charge at the suffix of the boundary conformally coupled scalar operators $\Phi_{+e}({\bf k}_2)$ and $\Phi_{-e}({\bf k}_4)$, respectively. The expression for the contact Compton correlator with the boundary operators is the following:\footnote{The suffixes c, s, t and u in the correletor corresponds to the contact and s, t, u-channel diagrams respectively.}
\begin{align}
\langle J^{(\nu_1)}({\bf k}_1)\Phi_{+e}^{(\nu_2)}({\bf k}_2)J^{(\nu_3)}({\bf k}_3)\Phi_{-e}^{(\nu_4)}({\bf k}_4)\rangle_{\text{c}}&=(2\pi)^d\delta^{(d)}\left(\sum_{a=1}^4{\bf{k}}_a\right)\mathcal{A}_{A\phi_1A\phi_1}({\bf k}_1,{\bf k}_2,{\bf k}_3,{\bf k}_4|{\boldsymbol \epsilon}_1,{\boldsymbol \epsilon}_3).
\end{align}
Using the vertex factor given in Eq.\eqref{scalar QED vertex factors}, the four-point contact amplitude is following in terms of the photon auxiliary vectors ${\boldsymbol \epsilon}_1$ and ${\boldsymbol \epsilon}_3$,
\begin{align}
\mathcal{A}_{A\phi_1A\phi_1}({\bf k}_1,{\bf k}_2,{\bf k}_3,{\bf k}_4|{\boldsymbol \epsilon}_1,{\boldsymbol \epsilon}_3) & =-2{e^2}\;\mathcal{V}_{3;\text{QED}}^{ij}\;\epsilon_{1}^{i'}\epsilon_{3}^{j'}\;\mathcal{I}^{\text{Cont}}_{ij,i'j'}( {\bf{k}}_1,{\bf{k}}_2,{\bf{k}}_3,{\bf{k}}_4).
\end{align}
The contact integral $\mathcal{I}^{\text{Cont}}_{ij,i'j'}( {\bf{k}}_1,{\bf{k}}_2,{\bf{k}}_3,{\bf{k}}_4)$ is defined with the scalar and photon bulk-to-boundary propagators from Eqs.\eqref{EAdS bubo scalar} and \eqref{EAdS bubo vector} as follows,
\begin{align}
\mathcal{I}^{\text{Cont}}_{ij,i'j'}( {\bf{k}}_1,{\bf{k}}_2,{\bf{k}}_3,{\bf{k}}_4)=\int_{z_0}^{\infty} \frac{\mathrm{d}z}{z^{d-1}}K_{{ii'},i\nu_1}(z;{\bf k}_1)K_{i\nu_2}(z;{\bf k}_2)K_{{jj'},i\nu_3}(z;{\bf k}_3)K_{i\nu_4}(z;{\bf k}_4).
\end{align}
The resulting expression receives contributions from the various tensor structures appearing in the transverse projectors $\pi_a^{ii'}=\delta^{ii'}-\kappa^{ii'}_a;\;\forall a\in\{1,3\}$ associated with the bulk-to-boundary propagators of the two massless photons. Using the general result derived in appendix \ref{The n-point scalar QED contact diagram} for the contact diagram involving a pair of conformally coupled scalars and an arbitrary number of photons, we obtain the following expression for the four-point contact Compton correlator in EAdS$_{3+1}$:
\begin{align}\label{4 pt contact compton scalar QED}
\langle J^{(-\frac{i}{2})}&({\bf k}_1)\Phi_{+e}^{(-\frac{i}{2})}({\bf k}_2)J^{(-\frac{i}{2})}({\bf k}_3)\Phi_{-e}^{(-\frac{i}{2})}({\bf k}_4)\rangle_{\text{c}}\nonumber\\
=-2{e^2}\Bigg[&\frac{({\boldsymbol\epsilon}_1\cdot{\boldsymbol\epsilon}_3)}{k_{1234}}+\frac{({\bf k}_1\cdot{\boldsymbol\epsilon}_1)({\bf k}_1\cdot{\boldsymbol\epsilon}_3)}{k_1^2}\left(-\frac{1}{k_{1234}}+\frac{1}{k_{234}}\right)+\frac{({\bf k}_3\cdot{\boldsymbol\epsilon}_1)({\bf k}_3\cdot{\boldsymbol\epsilon}_3)}{k_3^2}\left(-\frac{1}{k_{1234}}+\frac{1}{k_{124}}\right)\nonumber\\
&\hspace{-0.8cm}+\frac{({\bf k}_1\cdot {\bf k}_3)({\bf k}_1\cdot{\boldsymbol\epsilon}_1)({\bf k}_3\cdot{\boldsymbol\epsilon}_3)}{k_1^2k_3^2}\left(\frac{1}{k_{1234}}-\frac{1}{k_{124}}-\frac{1}{k_{234}}+\frac{1}{k_{24}}\right)\Bigg](2\pi)^3\delta^{(3)}( {\bf{k}}_1+{\bf{k}}_2+{\bf{k}}_3+{\bf{k}}_4).
\end{align}
Unlike the three-point interaction, for the four-point interaction, the contact diagram alone is not sufficient to obtain the full correlator; we also need to evaluate the $\mathrm{s}$- and $\mathrm{t}$-channel exchange diagrams.\footnote{In our case,  the scalar QED interaction does not allow the $\mathrm{u}$-channel exchange for the correlator.} We will address this computation in the following section.
\subsubsection{Four-point exchange}

As discussed in the previous section, the contact diagram alone is insufficient to capture the full four-point function. We therefore need to include the corresponding exchange contributions. Here, we derive the result for the $\mathrm{s}$-channel exchange diagram; the $\mathrm{t}$-channel contribution can be obtained straightforwardly by the permutation of momentum indices $ 2\leftrightarrow 4$ for the scalars.  For the $\mathrm{s}$-channel exchanged Compton scattering process, with the two oppositely charged $\phi_1(z,{\bf k}_2)$ and $\phi_1(\bar{z},{\bf k}_4)$ fields interacting to two charge neutral photons through the three-point scalar QED interaction given in Eq.\eqref{two scalar two photon vertex} allows the bulk scalar field $\phi_2$ to propagate between the two EAdS$_{d+1}$ bulk points $(z,{\bf x})$ and $(\bar{z},\bar{\bf {x}})$ with spatial momentum ${\bf p}_\text{s}$ as illustrated in the diagram below. The resulting contribution is therefore obtained by joining the two scalar-photon interaction vertices through the bulk-to-bulk propagator of the exchanged scalar field.
 \begin{equation*}
 \begin{tikzpicture}  
 \filldraw[color=blue!30, fill=red!5, very thick] (0,0) circle (2);
 \begin{scope}[decoration={
    markings,
    mark=at position 0.5 with {\arrow{>}}}
    ] 
    \draw[MidnightBlue, thick,postaction={decorate}] (0.5,0) -- (-0.5,0);
    \draw[WildStrawberry, thick, postaction={decorate}] (1.4,1.4) -- (0.5,0);
    \draw[WildStrawberry, thick, postaction={decorate}] (-0.5,0) -- (-1.4,-1.4);
\end{scope}
  \draw[thick, snake=snake] (0.5,0) -- (1.4,-1.4);
  \draw[thick, snake=snake] (-0.5,0) -- (-1.4,1.4);
  \node at (2.2, -1.5) {$J({\bf k}_3)$};
  \node at (0.0, -0.5) {$\phi_2(z,{\bf p}_\mathrm{s})$};
  \node at (2.2, 1.5) {$\Phi_{-e}({\bf k}_4)$};
  \node at (-2.2, -1.5) {$\Phi_{+e}({\bf k}_2)$};
  \node at (-2.2, 1.5) {$J({\bf k}_1)$};
  \node at (0.5, 0) {$\bullet$};
  \node at (-0.5, 0) {$\bullet$};
  \node at (-1.2, 0) {$(z,{\bf x})$};
  \node at (1.2, 0) {$(\bar{z},\bar{\bf {x}})$};
  \node at (1.4, 1.4) {$\bullet$};
  \node at (1.4, -1.4) {$\bullet$};
  \node at (-1.4, 1.4) {$\bullet$};
  \node at (-1.4, -1.4) {$\bullet$};
	\end{tikzpicture}
 \end{equation*}
 The s-channel Compton correletaor  with a general massive scalar exchange is the following:
\begin{align}\label{4 point exchange gluon amplitude}
\hspace{-0.3cm}\langle J^{(\nu_1)}({\bf k}_1)\Phi_{+e}^{(\nu_2)}({\bf k}_2)J^{(\nu_3)}({\bf k}_3)\Phi_{-e}^{(\nu_4)}({\bf k}_4)\rangle
_\text{s}&=(2\pi)^d\delta^{(d)}\left(\sum_{a=1}^4{\bf{k}}_a\right)\mathcal{A}_{A\phi_1A\phi_1}({\bf k}_1,{\bf k}_2,{\bf k}_3,{\bf k}_4;{\bf p}_\text{s}|{\boldsymbol \epsilon}_1,{\boldsymbol \epsilon}_3).
\end{align}
The scalar exchanged four-point Compton amplitude is as follows:
\begin{align}
\mathcal{A}_{A\phi_1A\phi_1}({\bf k}_1,{\bf k}_2,&{\bf k}_3,{\bf k}_4;{\bf p}_\text{s}|{\boldsymbol \epsilon}_1,{\boldsymbol \epsilon}_3)\nonumber\\
=&{e}^2 \;\mathcal{V}_{3;\text{QED}}^{i}({\bf k}_1,{\bf k}_2,{\bf p}_\text{s})\mathcal{V}_{3;\text{QED}}^{j}({\bf k}_3,{\bf k}_4,-{\bf p}_\text{s})\;\epsilon_{1}^{i'}\epsilon_{3}^{j'}\;\mathcal{I}^{\text{Exch}}_{ij,i'j'}( {\bf{k}}_1,{\bf{k}}_2,{\bf{k}}_3,{\bf{k}}_4;{\bf p}_\text{s}),
\end{align}
where the exchanged s-channel $d$-dimensional momentum is ${\bf p}_\text{s}:=-{\bf k}_1-{\bf k}_2={\bf k}_3+{\bf k}_4$, and by momentum conservation the vertex factors by Eq.\eqref{scalar QED vertex factors} are following: 
\begin{align}
  \mathcal{V}_{3;\text{QED}}^{i}({\bf k}_1,{\bf k}_2,{\bf p}_\text{s})&=\left(k^i_{2}-p_\text{s}^i\right),\qquad\mathcal{V}_{3;\text{QED}}^{j}({\bf k}_3,{\bf k}_4,{\bf -p}_\text{s})=-\left(k^j_{4}+p_\text{s}^j\right).
\end{align}
In our convention, the external outgoing scalar field $\phi_1(z,{\bf k}_2)$ carries electromagnetic charge $+e$, while the other scalar field $\phi_1(z,{\bf k}_4)$ carries the opposite charge, $-e$, at the corresponding vertices. Consequently, the charge flow at the left and right vertices is opposite. The exchanged scalar field $\phi_2$, which carries charge $-e$, then ensures consistency of the charge flow between the two vertices. Now we will focus to compute the following $\mathrm{s}$-channel exchanged integral,
\begin{align}\label{s channel exchanged integral in QED}
   I_{ij,i'j'}^{\textrm{Exch}}&( {\bf{k}}_1,{\bf{k}}_2,{\bf{k}}_3,{\bf{k}}_4;{\bf p}_\text{s})\nonumber\\
   &=\int_{z_0}^\infty\frac{\mathrm{d}z}{z^{d-1}}\int_{z_0}^\infty\frac{\mathrm{d}\bar{z}}{\bar{z}^{d-1}}K_{ii',i\nu_1}(z;{\bf{k}}_1)K_{i\nu_2}(z;{\bf{k}}_2)G_{i\nu}(z,\bar{z};{\bf p}_\text{s})K_{jj',i\nu_3}(\bar{z};{\bf{k}}_3)K_{i\nu_4}(\bar{z};{\bf{k}}_4).
\end{align}
The photon bulk-to-boundary propagator in Eq.\eqref{EAdS bubo vector} consists of two parts: a transverse part, proportional to the modified Bessel function of the second kind, $K_{i\nu}(kz)$, and a longitudinal part that does not contain a Bessel function. When the transverse part of the photon propagator is involved at a given vertex, the corresponding bulk integral contains three Bessel-$K$ functions: one from the photon external leg and two from the scalar external and internal legs, as follows from Eqs.\eqref{EAdS bubo vector}, \eqref{EAdS bubo scalar} and \eqref{standard bubu sc eads} respectively. In addition, the scalar internal leg contributes a Bessel-$I$ function, as given in Eq.\eqref{standard bubu sc eads}. On the other hand, when the longitudinal part of the photon propagator is involved, the bulk integral contains only the two Bessel-$K$ functions associated with the scalar legs, together with the Bessel-$I$ function from the scalar internal leg as mentioned earlier. Thus, the full contribution receives several terms corresponding to the different combinations of the transverse and longitudinal components of the photon propagator. We evaluate these contributions in a compact form using the Mellin--Barnes representations of the Bessel functions given in Eq.\eqref{Bessels}, as described in Appendix \ref{scalar exchanged qed n point}. For conformally coupled scalars and the photon, we set the corresponding spectral parameters to $\nu=-\frac{i}{2}$. The Gamma-function duplication formula in Eq.\eqref{gamma duplication} can then be used to simplify the resulting Mellin integrals involving the Bessel functions. After integrating out all external and internal Mellin variables, and taking the spacetime dimension to $d\to3$ at the final step, we obtain the following result for the $s$-channel four-point integral,
\begin{align}
&I_{ij,i'j'}^{\textrm{Exch}}( {\bf{k}}_1,{\bf{k}}_2,{\bf{k}}_3,{\bf{k}}_4;{\bf p}_\text{s})\nonumber\\
=&\frac{\delta_{ii'}\delta_{jj'}}{k_{1234}k_{12\text{s}}k_{34\text{s}}}+{\delta_{jj'}\kappa_{1,ii'}}\left(\frac{1}{k_{234}k_{2\text{s}}k_{34\text{s}}}-\frac{1}{k_{1234}k_{12\text{s}}k_{34\text{s}}}\right)+{\delta_{ii'}\kappa_{3,jj'}}\left(\frac{1}{k_{124}k_{12\text{s}}k_{4\text{s}}}-\frac{1}{k_{1234}k_{12\text{s}}k_{34\text{s}}}\right)\nonumber\\
&+{\kappa_{1,ii'}\kappa_{3,jj'}}\left(\frac{1}{k_{24}k_{2\text{s}}k_{4\text{s}}}-\frac{1}{k_{124}k_{12\text{s}}k_{4\text{s}}}-\frac{1}{k_{234}k_{2\text{s}}k_{34\text{s}}}+\frac{1}{k_{1234}k_{12\text{s}}k_{34\text{s}}}\right).
\end{align}
As mentioned earlier, the $\textrm{t}$-channel answer with the exchanged momentum ${\bf p}_\text{t}:=-{\bf k}_1-{\bf k}_4={\bf k}_3+{\bf k}_2$ can be obtained straightforwardly by permuting the momenta and indices $2\leftrightarrow 4$ of the external scalars. There is no $\textrm{u}$-channel contribution in this Compton-type scalar QED process. In contrast, the $\textrm{u}$-channel contributes to the  process in scalar quantum chromodynnamics (QCD) through the three-point gluon vertex; however, we will not consider this process here.


\subsubsection{Four-point total answer and Ward-Takahashi identity}

The total four-point Compton correlator result in EAdS consists with the $\mathrm{s}$- and $\mathrm{t}$-channel exchanged process along with the contact Witten diagram,
\begin{align}\label{4 pt total compton scalar QED}
\langle J^{(\nu_1)}({\bf k}_1)\Phi_{+e}^{(\nu_2)}({\bf k}_2)J^{(\nu_3)}({\bf k}_3)\Phi_{-e}^{(\nu_4)}({\bf k}_4)\rangle=&\langle J^{(\nu_1)}({\bf k}_1)\Phi_{+e}^{(\nu_2)}({\bf k}_2)J^{(\nu_3)}({\bf k}_3)\Phi_{-e}^{(\nu_4)}({\bf k}_4)\rangle_{\text{s+t+c}}.
\end{align}
If we consider only the transverse mode of the photon with ${\bf k}_1\cdot {\boldsymbol{\epsilon}}_1={\bf k}_3\cdot {\boldsymbol{\epsilon}}_3=0$, in EAdS$_{3+1}$ we get:
\begin{align}
    \langle J^{(-\frac{i}{2})}({\bf k}_1)&\Phi_1^{(-\frac{i}{2})}({\bf k}_2)J^{(-\frac{i}{2})}({\bf k}_3)\Phi_1^{(-\frac{i}{2})}({\bf k}_4)\rangle_{\perp}\nonumber\\
    =-{4e^2}\Bigg[&\frac{({\bf k}_2\cdot{\boldsymbol \epsilon}_1)({\bf k}_4\cdot{\boldsymbol \epsilon}_3)}{k_{1234}k_{12\text{s}}k_{34\text{s}}}+\frac{({\bf k}_4\cdot{\boldsymbol \epsilon}_1)({\bf k}_2\cdot{\boldsymbol \epsilon}_3)}{k_{1234}k_{14\text{t}}k_{32\text{t}}}+\frac{({\boldsymbol \epsilon}_1\cdot{\boldsymbol \epsilon}_3)}{2k_{1234}}\Bigg](2\pi)^3\delta^{(3)}( {\bf{k}}_1+{\bf{k}}_2+{\bf{k}}_3+{\bf{k}}_4),
\end{align}
which agrees with the correlator expression obtained in \cite{Baumann:2020dch}. To check our four-point expression in Eq.\eqref{4 pt total compton scalar QED} is consistent with the Ward-Takahashi indenty for the Compton scattering process in scalar QED, let us replace the auxiliary vector with the spatial momentum of the first photon, ${\boldsymbol \epsilon}_1\to {\bf k}_1$ and in terms of the three-point answer derived in \eqref{photon and  two scalar amplitude} we have, 
\begin{align}
k_1^i\langle J_i^{(-\frac{i}{2})}&({\bf k}_1)\Phi_{+e}^{(-\frac{i}{2})}({\bf k}_2)J^{(-\frac{i}{2})}({\bf k}_3)\Phi_{-e}^{(-\frac{i}{2})}({\bf k}_4)\rangle\nonumber\\
    =&-{e^2}\Bigg[\left\{\frac{ (-{\bf p}_{\text{s}}- {\bf k}_4)\cdot{\boldsymbol \epsilon}_3}{k_{34\text{s}}}+{\frac{({\bf k}_3\cdot{\boldsymbol \epsilon}_3)( (-{\bf p}_{\text{s}}- {\bf k}_4)\cdot{\bf k}_3)}{k_3^2}}\left(-\frac{1}{k_{34\text{s}}}+\frac{1}{k_{4\text{s}}}\right)\right\}\nonumber\\
   &\hspace{0.8cm} +\left\{\frac{ (-{\bf p}_{\text{t}}- {\bf k}_2)\cdot{\boldsymbol \epsilon}_3}{k_{23\text{t}}}+{\frac{({\bf k}_3\cdot{\boldsymbol \epsilon}_3)( (-{\bf p}_{\text{t}}- {\bf k}_2)\cdot{\bf k}_3)}{k_3^2}}\left(-\frac{1}{k_{23\text{t}}}+\frac{1}{k_{2\text{t}}}\right)\right\}\Bigg]\nonumber\\
    =&e\;\Big[\langle \Phi_{+e}^{(-\frac{i}{2})}({\bf k}_1+{\bf k}_2)\Phi_{-e}^{(-\frac{i}{2})}({\bf k}_4)J^{(-\frac{i}{2})}({\bf k}_3)\rangle - \langle \Phi_{+e}^{(-\frac{i}{2})}({\bf k}_2)\Phi_{-e}^{(-\frac{i}{2})}({\bf k}_1+{\bf k}_4)J^{(-\frac{i}{2})}({\bf k}_3)\rangle\Big],
\end{align}
which agrees with the Ward-Takahashi identity.
\subsection{Four-gluon interaction }

We now compute the four-point gluon correlator $\langle J^{(\nu_1)}({\bf k}_1)J^{(\nu_2)}({\bf k}_2)J^{(\nu_3)}({\bf k}_3)J^{(\nu_4)}({\bf k}_4)\rangle^{[\mathrm{abcd}]}$ in pure Yang-Mills theory with the colour ordering $[\mathrm{abcd}]$. For this ordering, only the contact, s-, and t-channel diagrams contribute and the u-channel is absent. As in the previous analysis, we evaluate the Mellin integrals by setting the gluon spectral parameter to $\nu=-\frac{i}{2}$. We take the EAdS$_{d+1}$ boundary dimension to $d=3$ at the final stage, thereby avoiding the singularities that arise upon specialising to this dimension.
\subsubsection{Four-point contact}

First we compute the four-point contact diagram of gluons in EAdS$_{d+1}$ as the depicted below:
 \begin{equation*}
 \begin{tikzpicture}                             
 \filldraw[color=blue!30, fill=red!5, very thick] (0,0) circle (2);
 \draw[MidnightBlue, thick,
    decorate,
    decoration={
      coil,
      aspect=0.5,
      segment length=5pt,
      amplitude=5pt
    }
  ] (1.4,1.4) -- (0,0);
  \draw[YellowOrange, thick,
    decorate,
    decoration={
      coil,
      aspect=0.5,
      segment length=5pt,
      amplitude=5pt
    }
  ] (-1.4,-1.4) -- (0,0);
  \draw[OrangeRed, thick,
    decorate,
    decoration={
      coil,
      aspect=0.5,
      segment length=5pt,
      amplitude=5pt
    }
  ] (-1.4,1.4) -- (0,0);
  \draw[JungleGreen, thick,
    decorate,
    decoration={
      coil,
      aspect=0.5,
      segment length=5pt,
      amplitude=5pt
    }
  ] (1.4,-1.4) -- (0,0);
  \node at (2.2, -1.5) {$J^\mathrm{c}({\bf k}_3)$};
  \node at (2.2, 1.5) {$J^\mathrm{d}({\bf k}_4)$};
  \node at (-2.2, -1.5) {$J^\mathrm{b}({\bf k}_2)$};
  \node at (-2.2, 1.5) {$J^\mathrm{a}({\bf k}_1)$};
  \node at (0, 0) {$\bullet$};
  \node at (0.0, -0.9) {$(z,{\bf x})$};
  \node at (1.4, 1.4) {$\bullet$};
  \node at (1.4, -1.4) {$\bullet$};
  \node at (-1.4, 1.4) {$\bullet$};
  \node at (-1.4, -1.4) {$\bullet$};
	\end{tikzpicture}
 \end{equation*}
and the contact colour ordered correlator is following:
\begin{align}\label{4 point gluon amplitude}
    \langle J^{(\nu_1)}({\bf k}_1)J^{(\nu_2)}({\bf k}_2)J^{(\nu_3)}({\bf k}_3)J^{(\nu_4)}({\bf k}_4)\rangle_{\text{c}}^{[\mathrm{abcd}]} 
=&(2\pi)^d\delta^{(d)}\left( \sum_{a=1}^4{\bf{k}}_a\right)\mathcal{A}^{[\mathrm{abcd}]}_{AAAA}({\bf k}_1,{\bf k}_2,{\bf k}_3,{\bf{k}}_4|{\boldsymbol \epsilon}_1,{\boldsymbol \epsilon}_2,{\boldsymbol \epsilon}_3,{\boldsymbol \epsilon}_4).
\end{align}
The four-point pure YM contact amplitude is,
\begin{align}
    \mathcal{A}^{[\mathrm{abcd}]}_{AAAA}({\bf k}_1,{\bf k}_2,{\bf k}_3,{\bf{k}}_4|{\boldsymbol \epsilon}_1,{\boldsymbol \epsilon}_2,{\boldsymbol \epsilon}_3,{\boldsymbol \epsilon}_4)=4\mathrm{g}^2\;\mathcal{V}^{ijkl}_{4;\text{YM}}\;\epsilon^{i'}_{1}\epsilon^{j'}_{2}\epsilon^{k'}_{3}\epsilon^{l'}_{4}\;\mathcal{I}^{\text{Cont}}_{ijkl,i'j'k'l'}( {\bf{k}}_1,{\bf{k}}_2,{\bf{k}}_3,{\bf{k}}_4),
\end{align}
 here, the tensorial part of the four-point colour ordered vertex is from Eq.\eqref{pure YM vertex factors}, and ${\boldsymbol \epsilon}_a$ are the auxiliary vectors related to $a$-th external gluon. The four-point contact integral has the following definition:
\begin{align}\label{4 point gluonn contact integral}
\mathcal{I}^{\text{Cont}}_{ijkl,i'j'k'l'}( {\bf{k}}_1,{\bf{k}}_2,{\bf{k}}_3,{\bf{k}}_4)=&\int_{z_0}^{\infty}\frac{\mathrm{d}z}{z^{d-3}}K_{ii',i\nu_1}(z;{\bf{k}}_1)K_{jj',i\nu_2}(z;{\bf{k}}_2)K_{kk',i\nu_3}({z};{\bf{k}}_3)K_{ll',i\nu_4}({z};{\bf{k}}_4),
\end{align}
in terms of the gluon bulk-to-boundary correletor defined in Eq.\eqref{Dirichlet EAdS bubo vector}. There are lots of cross term contributions that are coming from the $\pi_a$ and $\kappa_a$ dependent part of the $a$-th gluon bulk-to-boundary leg.\footnote{Since the longitudinal bulk-to-boundary gluon propagator is independent of the EAdS radial coordinate $z$,  when all of these longitudinal parts are involved in Eq.\eqref{4 point gluonn contact integral}, the corresponding boundary integral, $\int^{\infty}_{z_0}\frac{\mathrm{d}z}{z^{d-3}}$, exhibits a divergence as $z_0\to 0$ for $d\geq 4$. This divergence is therefore present in any $n$-point contact gluon integral with $n\geq 3$. In particular, for $d=4$, it becomes logarithmic, $\sim\log z_0$, as $z_0\to 0$. Such logarithmic divergences are familiar from holographic renormalisation \cite{Bianchi:2001kw,Skenderis:2002wp} and are intimately related to conformal anomalies.}

If we use the $n$-point contact result derived in appendix \ref{n-point gluon contact diagram}, with the spectral parameter  $\nu_a=-\frac{i}{2}$ for the $a$-th gluon leg and the dimension $d=3$, we have the following integrated answer:
\begin{align}\label{contact 4 point gluon integrated}
    &\mathcal{I}^{\text{Cont}}_{ijkl,i'j'k'l'}( {\bf{k}}_1,{\bf{k}}_2,{\bf{k}}_3,{\bf{k}}_4)=\left[\left(\lim_{\substack{{z_0\to 0} \\ {d\to 3}}}\;\frac{z_0^{4-d}}{d-4}\;\prod_{a=1}^4\kappa_a\right)+\sum_{b=1}^{4}
\left(\sum_{I\in\binom{B}{b}}\left(\frac{1}{k_I}\right)\prod_{p\in I,q\in I^c}\pi_p\kappa_q\right)\right]_{ijkl,i'j'k'l'},
\end{align}
where $B=\{1,2,3,4\}$ is the set of all external particle indices. The set $I\in\binom{B}{b}$ consists of $b$ distinct (non-repeated) indices selected from the set $B$, without regard to their ordering. The set $I^c$ denotes the complement of $I$. To make the compact notation of the second term in Eq.\eqref{contact 4 point gluon integrated} more explicit, let us consider the case $b=3$, which yields the following contribution:
\begin{equation}
    b=3:\qquad\left(\frac{\pi_1\pi_2\pi_3\kappa_4}{k_{123}}+\frac{\pi_1\pi_2\pi_4\kappa_3}{k_{134}}+\frac{\pi_1\pi_3\pi_4\kappa_2}{k_{134}}+\frac{\pi_2\pi_3\pi_4\kappa_1}{k_{234}}\right),
\end{equation}
where the set $I=\{123, 124, 134, 234\}$, and $I^c=\{4, 3, 2, 1\}$. Similarly, the three-point gluon contact integral result given in Eq.~\eqref{3 point contact gluon integral result} can be expressed using the set of three particle indices, $B=\{1,2,3\}$. Note that the dimensional singularity associated with the first term, which is proportional to $\kappa_1\kappa_2\kappa_3\kappa_4$, is absent in $d=3$.
\subsubsection{Four-point exchange}\label{4 pt gluon exch}

The four-point gluon exchange computation in pure YM theory is more involving which we present in this section. Let us first compute the s-channel four point exchanged correlator between two EAdS$_{d+1}$ bulk points $(z,{\bf x})$ and $(\bar{z},\bar{\bf x})$ as depicted below. The t-channel is just followed by the s-channel expression by replacing the particle index $(2\leftrightarrow 4)$.
 \begin{equation*}
 \begin{tikzpicture} 
 \filldraw[color=blue!30, fill=red!5, very thick] (0,0) circle (2);
  \draw[MidnightBlue, thick,
    decorate,
    decoration={
      coil,
      aspect=0.5,
      segment length=5pt,
      amplitude=5pt
    }
  ] (1.4,1.4) -- (0.5,0);
  \draw[JungleGreen, thick,
    decorate,
    decoration={
      coil,
      aspect=0.5,
      segment length=5pt,
      amplitude=5pt
    }
  ] (1.4,-1.4) -- (0.5,0);
  \draw[OrangeRed, thick,
    decorate,
    decoration={
      coil,
      aspect=0.5,
      segment length=5pt,
      amplitude=5pt
    }
  ] (-1.4,1.4) -- (-0.5,0);
  \draw[YellowOrange, thick,
    decorate,
    decoration={
      coil,
      aspect=0.5,
      segment length=5pt,
      amplitude=5pt
    }
  ] (-1.4,-1.4) -- (-0.5,0);
  \draw[DarkOrchid, thick,
    decorate,
    decoration={
      coil,
      aspect=0.5,
      segment length=5pt,
      amplitude=5pt
    }
  ] (-0.5,0) -- (0.5,0);
  \node at (-2.2, -1.5) {$J^\mathrm{b}({\bf k}_2)$};
  \node at (-2.2, 1.5) {$J^\mathrm{a}({\bf k}_1)$};
  \node at (2.2, -1.5) {$J^\mathrm{c}({\bf k}_3)$};
  \node at (2.2, 1.5) {$J^\mathrm{d}({\bf k}_4)$};
  \node at (0.5, 0) {$\bullet$};
  \node at (-0.5, 0) {$\bullet$};
  \node at (-1.3, 0) {$(z,{\bf x})$};
  \node at (1.3, 0) {$(\bar{z},\bar{\bf x})$};
  \node at (1.4, 1.4) {$\bullet$};
  \node at (1.4, -1.4) {$\bullet$};
  \node at (-1.4, 1.4) {$\bullet$};
  \node at (-1.4, -1.4) {$\bullet$};
	\end{tikzpicture}
 \end{equation*}
The s-channel colour ordered four-point gluon correlator with the gluon bulk-to-bulk and bulk-to-boundary propagators defined in Eqs.\eqref{Dirichlet EAdS bubu vector}, and \eqref{Dirichlet EAdS bubo vector} respectively is as follows:
\begin{align}
  \langle J^{(\nu_1)}({\bf k}_1)J^{(\nu_2)}({\bf k}_2)&J^{(\nu_3)}({\bf k}_3)J^{(\nu_4)}({\bf k}_4)\rangle_{\text{s}}^{[\mathrm{abcd}]} \nonumber\\
=&(2\pi)^d\delta^{(d)}\left( \sum_{a=1}^4{\bf{k}}_a\right)\mathcal{A}^{[\mathrm{abcd}]}_{AAAA}({\bf k}_1,{\bf k}_2,{\bf k}_3,{\bf{k}}_4;{\bf p}_\text{s}|{\boldsymbol \epsilon}_1,{\boldsymbol \epsilon}_2,{\boldsymbol \epsilon}_3,{\boldsymbol \epsilon}_4),
\end{align}
where in terms of the s-channel momentum ${\bf p}_s=-{\bf k}_1-{\bf k}_2={\bf k}_3+{\bf k}_4$ the four-point gluon exchange amplitude is defined below:
\begin{align}\label{s channel gluon expression}
\mathcal{A}^{[\mathrm{abcd}]}_{AAAA}&({\bf k}_1,{\bf k}_2,{\bf k}_3,{\bf{k}}_4;{\bf p}_\text{s}|{\boldsymbol \epsilon}_1,{\boldsymbol \epsilon}_2,{\boldsymbol \epsilon}_3,{\boldsymbol \epsilon}_4)\nonumber\\
=&2\mathrm{g}^2 \;\mathcal{V}^{ijm}_{3;\text{YM}}({\bf k}_1,{\bf k}_2,{\bf p}_\text{s})\mathcal{V}^{kln}_{3;\text{YM}}({\bf k}_3,{\bf k}_4,{\bf -p}_s)\;\epsilon_{1}^{i'}\epsilon_{2}^{j'}\epsilon_{3}^{k'}\epsilon_{4}^{l'}\;\mathcal{I}^\text{Exch}_{ijkl,i'j'k'l';mn}({\bf k}_1,{\bf k}_2,{\bf k}_3,{\bf{k}}_4;{\bf p}_\text{s}).
\end{align}
The three point vertex factors are following from Eq.\eqref{pure YM vertex factors},  
\begin{align}\label{s channel pure YM vertex factors}
  \mathcal{V}^{ijm}_{3,\text{YM}}({\bf k}_1,{\bf k}_2,{\bf p}_\text{s})&=\left[(k_1-k_2)^m\delta^{ij}+(k_2-p_\text{s})^i\delta^{jm}+(p_\text{s}-k_1)^j\delta^{im}\right],\nonumber\\
  \mathcal{V}^{kln}_{3,\text{YM}}({\bf k}_3,{\bf k}_4,{\bf -p}_\text{s})&=\left[(k_3-k_4)^n\delta^{kl}+(k_4+p_\text{s})^k\delta^{ln}+(-p_\text{s}-k_3)^l\delta^{kn}\right].
\end{align}
Now we will focus to compute the following pure gluon four-point exchange integral:
\begin{align}
&\mathcal{I}^\text{Exch}_{ijkl,i'j'k'l';mn}({\bf k}_1,{\bf k}_2,{\bf k}_3,{\bf{k}}_4;{\bf p}_\text{s})\nonumber\\
   = &\int_{z_0}^\infty\frac{\mathrm{d}z}{z^{d-3}}\int_{z_0}^\infty\frac{\mathrm{d}\bar{z}}{\bar{z}^{d-3}}K_{ii',i\nu_1}(z;{\bf{k}}_1)K_{jj',i\nu_2}(z;{\bf{k}}_2)G_{mn,i\nu}(z,\bar{z};{\bf p}_s)K_{kk',i\nu_3}(\bar{z};{\bf{k}}_3)K_{ll',i\nu_4}(\bar{z};{\bf{k}}_4).
\end{align}
Similar to the four-point contact interaction, in the exchanged correlator also we have lots of contribution with different tensorial structures that are coming from either $\pi$ or $\kappa$ proportional part of the external as well as the internal gluon legs of the s-channel Witten diagram. If we take the spectral parameter  $\nu=-\frac{i}{2}$ for the massless spin-1 gluons and with the help of the general exchange result for pure YM theory, derived in appendix \ref{n-point gluon exchange} we have the following result in EAdS$_{3+1}$: 
\begin{align}\label{s channel gluon integral answer}
   &\mathcal{I}^\text{Exch}_{ijkl,i'j'k'l';mn}({\bf k}_1,{\bf k}_2,{\bf k}_3,{\bf{k}}_4;{\bf p}_\text{s})\nonumber\\
   =&\Bigg[\sum_{b=1}^2\left(\sum_{I\in\binom{B}{b}}\left(\frac{\delta_{mn}}{p_{\text{s}}k_{I}k_{I\text{s}}}\right)\prod_{p\in I,q\in  I^c}\pi_p\kappa_q\kappa_3\kappa_4\right)+\sum_{\bar{b}=1}^2\left(\sum_{J\in\binom{\bar{B}}{\bar{b}}}\left(\frac{\delta_{mn}}{p_{\text{s}}k_{J}k_{J\text{s}}}\right)\prod_{\bar{p}\in J,\bar{q}\in  J^c}\pi_{\bar{p}}\kappa_{\bar{q}}\kappa_1\kappa_2\right)\nonumber\\
&+\sum_{b,\bar{b}=1}^{2}
\Bigg(\sum_{\substack{{I\in\binom{B}{a}} \\ {{J}\in\binom{\bar{B}}{\bar{b}}}}}\left(\frac{1}{k_{IJ}k_{I\text{s}}k_{J\text{s}}}\right)\left(\delta_{mn}+\frac{p_{\text{s}}\;k_{IJ\text{s}}}{k_{I}k_{J}}\kappa_{\text{s};mn}\right)\prod_{\substack{{p\in I,q\in I^c} \\ {\bar{p}\in J,\bar{q}\in J^c}}}\pi_p\pi_{\bar{p}}\kappa_q\kappa_{\bar{q}}\Bigg)-\left(\frac{\delta_{mn}}{p_s^3}\prod_{a=1}^4\kappa_{a}\right)\Bigg]_{ijkl,i'j'k'l'},
\end{align}
where the two sets defined above are $B=\{1, 2\}$, and $\bar{B}=\{3, 4\}$, also for the exchanged gluon the projector is,
\begin{equation}
    \pi_{mn}({\bf p}_{\text{s}}):=\delta_{mn}-\kappa_{\text{s};mn}.
\end{equation}
Since the terms proportional to either $\kappa_1\kappa_2\kappa_{\text{s}}$ or $\kappa_3\kappa_4\kappa_{\text{s}}$ give vanishing contributions, analogous to the three-point gluon case discussed in Eq.\eqref{three kappa vanishing vertex} when $\mathcal{I}^\text{Exch}_{ijkl,i'j'k'l';mn}$ is contracted with the vertex factors in Eq.\eqref{s channel pure YM vertex factors}, we have omitted these terms from the expression in Eq.\eqref{s channel gluon integral answer}.

To obtain the full four-point s-channel correlator, we must subsequently contract the indices defined in Eq.\eqref{s channel gluon expression}. The corresponding colour ordered t-channel contribution is obtained from the s-channel result by exchanging the particle labels $(2\leftrightarrow 4)$, as in the four-point Compton process in scalar QED.
\subsubsection{Four-point total answer and Ward-Takahashi identity}

The contact interaction, s- and t-channel contribute to the four-point gluon correlator in EAdS$_{3+1}$ background with the $[\mathrm{abcd}]$ colour ordering. The colour factors for the four-point exchanges are:
\begin{align}
    c_\text{s}=f^\mathrm{abe}f^\mathrm{ecd},\quad  c_\text{t}=f^\mathrm{ade}f^\mathrm{ebc},\quad c_\text{u}=f^\mathrm{ace}f^\mathrm{edb},
\end{align}
which satisfy the following Jacobi identity:
\begin{align}
    c_\text{s}+c_\text{t}+c_\text{u}=0.
\end{align}
For the colour ordered amplitude with colour ordering $[\mathrm{abcd}]$, we have to replace the contact, s- and t-channel colour factors in terms of traces defined in Eq.\eqref{colour trace}. To get the t-channel expression from the s-channel one, we have to replace the colour indices $(\mathrm{b}\leftrightarrow \mathrm{d})$ also along with the external particle indices $(2\leftrightarrow 4)$, which relates the s-channel colour index to the t-channel index in the following way:
\begin{align}
    c_\text{s}|_{(\mathrm{b}\leftrightarrow \mathrm{d})}=-c_\text{t}.
\end{align}
Finally, the total four-point correlator is expressed by adding all the channel and contact answers derived in previous sections:\footnote{In \cite{Armstrong:2020woi}, the full four-point momentum-space correlator of non-abelian conserved currents in AdS$_4$ was computed using conformal symmetry and Ward identities.}
\begin{align}\label{4 point gluon total}
    \langle J^{(\nu_1)}({\bf k}_1)J^{(\nu_2)}({\bf k}_2)J^{(\nu_3)}({\bf k}_3)J^{(\nu_4)}({\bf k}_4)\rangle^{[\mathrm{abcd}]} 
=\langle J^{(\nu_1)}({\bf k}_1)J^{(\nu_2)}({\bf k}_2)J^{(\nu_3)}({\bf k}_3)J^{(\nu_4)}({\bf k}_4)\rangle_{\text{s+t+c}}^{[\mathrm{abcd}]}.
\end{align}
If we only consider the transverse modes for all the $a$-th gluon with ${\bf k}_a\cdot \boldsymbol{\epsilon}_a=0$,  the four-point gluon correlator in $d=3$ becomes:
\begin{align}\label{4 gluon transverse answer}
  \langle J^{(-\frac{i}{2})}&({\bf k}_1)J^{(-\frac{i}{2})}({\bf k}_2)J^{(-\frac{i}{2})}({\bf k}_3)J^{(-\frac{i}{2})}({\bf k}_4)\rangle_{\perp}^{[\mathrm{abcd}]}\nonumber\\
  =& 2\mathrm{g}^2 \; \epsilon^{i}_1\epsilon^{j}_2\epsilon^{k}_3\epsilon^{l}_4 \;\Bigg[V_{ijm}({\bf k}_1,{\bf k}_2,{\bf p}_\text{s})V_{kln}({\bf k}_3,{\bf k}_4,{\bf -p}_\text{s})\Bigg\{\frac{1}{k_{1234}k_{12\text{s}}k_{34\text{s}}}\left(\delta^{mn}+p_\text{s}^mp_\text{s}^n\frac{k_{1234\text{s}}}{p_\text{s}k_{12}k_{34}}\right)\Bigg\}\nonumber\\
  &\hspace{1.7cm}+V_{ilm}({\bf k}_1,{\bf k}_4,{\bf p}_\text{t})V_{kjn}({\bf k}_3,{\bf k}_2,{\bf -p}_\text{t})\Bigg\{\frac{1}{k_{1234}k_{14\text{t}}k_{32\text{t}}}\left(\delta^{mn}+p_\text{t}^mp_\text{t}^n\frac{k_{1234\text{t}}}{p_\text{t}k_{14}k_{32}}\right)\Bigg\}\nonumber\\
  &\hspace{1.7cm}+2V_{ijkl}({\bf k}_1,{\bf k}_2,{\bf k}_3,{\bf k}_4)\left(\frac{1}{k_{1234}}\right)\Bigg] (2\pi)^3\delta^{(3)}( {\bf{k}}_1+{\bf{k}}_2+{\bf{k}}_3+{\bf{k}}_4).
\end{align}
The expression above agrees with the four-point pure gluon correlator result derived in \cite{Albayrak:2018tam}. 

We verify that our four-gluon boundary correlator result in Eq.\eqref{4 point gluon total} with $[\mathrm{abcd}]$ colour ordering is consistent with the Ward–Takahashi identity in terms of the three-point correlator derived in Eq.\eqref{3 gluon amp Final}:
\begin{align}
    &k_1^i\;\langle J_i^{(-\frac{i}{2})}({\bf k}_1)J^{(-\frac{i}{2})}({\bf k}_2)J^{(-\frac{i}{2})}({\bf k}_3)J^{(-\frac{i}{2})}({\bf k}_4)\rangle\nonumber\\
    =&\mathrm{g}\;\left[\langle J^{(-\frac{i}{2})}({\bf k}_1+{\bf k}_2)J^{(-\frac{i}{2})}({\bf k}_3)J^{(-\frac{i}{2})}({\bf k}_4)\rangle-\langle J^{(-\frac{i}{2})}({\bf k}_2)J^{(-\frac{i}{2})}({\bf k}_3)J^{(-\frac{i}{2})}({\bf k}_1+{\bf k}_4)\rangle\right],
\end{align}
by replacing the auxiliary vector of the first gluon with its spatial momentum,  $\boldsymbol{\epsilon}_1\to {\bf k}_1$ \cite{Armstrong:2020woi}.
\section{Discussions}\label{Discussions}

In this work, we have reproduced the momentum-space bulk-to-bulk and bulk-to-boundary propagators for general massive scalar fields and massless gauge fields in an EAdS background. Employing these propagators, together with the momentum-space Feynman rules for scalar QED and pure  YM theory, we have computed the corresponding tree-level boundary correlation functions in EAdS$_{3+1}$ spacetime. However, our approach can be easily implemented to any arbitrary spacetime dimension. Our result contains the full tensorial structure of the 3-dimensional conformal correlator in momentum-space by keeping both the transverse and longitudinal parts of the spin-1 conserved currents. In scalar QED, we have evaluated the three-point correlator involving two conformally coupled scalars and a massless photon, as well as the four-point Compton scattering correlator, including both contact and exchange Witten diagrams. Similarly, in pure YM theory, we have computed the colour ordered three- and four-point gluon correlators by evaluating the corresponding exchange and contact Witten diagrams. As a consistency check of our results, we have explicitly verified the Ward–Takahashi identities for the full boundary CFT correlators. We have also provided the systematic approach to compute $n$-point general results with different tensorial structures for the contact and exchange Witten diagrams in scalar QED and pure YM theory as well in the appendices.

Because of the dilatation symmetry of the boundary CFT, the Mellin transform along the bulk direction $z$ of EAdS space diagonalises the dilatation operators with scaling dimensions as charges, similar to the Fourier transform to make translational symmetry explicit \cite{Sleight:2019mgd,Sleight:2019hfp,Sleight:2021plv}. Our computations make use of the Mellin–Barnes integral representation of the Bessel functions appearing in the momentum-space expressions for the bulk-to-bulk and bulk-to-boundary propagators. This representation allows us to express the boundary correlators as contour integrals over Mellin variables. Importantly, the resulting integrands admit general expressions valid in arbitrary spacetime dimensions. Furthermore, following the approach of \cite{Sleight:2021iix}, we can verify the Ward–Takahashi identities directly at the integrand level. In particular, this provides a systematic way to obtain the bulk four-point contact contributions from the corresponding four-point exchange diagrams through the inclusion of appropriate improvement terms in the cubic vertices.

Following the EAdS-to-dS analytic continuation prescription for gauge theories and gravity proposed in the recent work of \cite{Abhishek:2025oki}, our EAdS boundary correlators can be analytically continued to obtain the corresponding late-time in-in correlation functions in dS space. An interesting direction for future research would be to extend the present framework to theories involving gravity, although this would require considerably more effort. Such an extension could potentially reveal explicit double-copy-like structures at the level of correlation functions in both EAdS and dS spaces. Furthermore, the framework developed here may provide a systematic approach to investigating soft theorems in EAdS and dS spacetimes using the full correlation functions involving massless gauge bosons and gravitons.

\vspace{0.4cm}

\paragraph{Acknowledgements:} I am deeply grateful to Charlotte Sleight and Massimo Taronna for their continuous encouragement and for suggesting this problem. I am also thankful for the many enlightening discussions, as well as for their valuable suggestions and comments, which helped improve the final version of the draft. I would also like to thank Sébastien Malherbe, Paolo Pergola, Kajal Singh, and Francisco Vazão for useful discussions. This research was supported by the European Union (ERC grant ``HoloBoot'', project number 101125112),\footnote{Views and opinions expressed are however those of the author(s) only and do not necessarily reflect those of the European Union or the European Research Council. Neither the European Union nor the granting authority can be held responsible for them.} and by the INFN initiative STEFI.

\vspace{0.5cm}

\paragraph{Statement on AI use:} ChatGPT (OpenAI) was used to copy-edit the manuscript. The manuscript was written by the author, who takes full responsibility for its content, including any errors.
   
\begin{appendix}

\section{Detailed computations}\label{detail computations}
\subsection{The {\it n}-point gluon contact diagram}\label{n-point gluon contact diagram}

In the EAdS$_{d+1}$ background, the integral for colour ordered $n$-point contact diagram in pure YM theory with a common bulk point $(z,{\bf x})$ is as follows,
\begin{align}
    \mathcal{I}^{\text{Cont}}_{{i_1}\dots{i_n},{i'_1}\dots{i'_n}}({\bf k}_1,{\bf k}_2,\cdots,{\bf k}_n):=\int_{z_0}^{\infty}\frac{\mathrm{d}z}{z^{d-3}}K_{i_1{i'}_1,i\nu_1}(z;{\bf k}_1)K_{i_2{i'}_2,i\nu_2}(z;{\bf k}_2)\cdots K_{i_n {i'}_n,i\nu_n}(z;{\bf k}_n).
\end{align}
In our case, for three- and four-point contact diagrams, $n=3,4$.
 \begin{equation*}
 \begin{tikzpicture}   
 \filldraw[color=blue!30, fill=red!5, very thick] (0,0) circle (2);
 \draw[MidnightBlue, thick,
    decorate,
    decoration={
      coil,
      aspect=0.5,
      segment length=5pt,
      amplitude=5pt
    }
  ] (1.4,1.4) -- (0,0);
  \draw[YellowOrange, thick,
    decorate,
    decoration={
      coil,
      aspect=0.5,
      segment length=5pt,
      amplitude=5pt
    }
  ] (-1.4,-1.4) -- (0,0);
  \draw[OrangeRed, thick,
    decorate,
    decoration={
      coil,
      aspect=0.5,
      segment length=5pt,
      amplitude=5pt
    }
  ] (-1.4,1.4) -- (0,0);
  \draw[JungleGreen, thick,
    decorate,
    decoration={
      coil,
      aspect=0.5,
      segment length=5pt,
      amplitude=5pt
    }
  ] (1.4,-1.4) -- (0,0);
  \node at (-2.0, 1.7) {$J^{\mathrm{a}_2}({\bf k}_2)$};
  \node at (2.0, 1.7) {$J^{\mathrm{a}_1}({\bf k}_1)$};
  \node at (2.0, -1.7) {$J^{\mathrm{a}_n}({\bf k}_n)$};
  \node at (-2.0, -1.7) {$J^{\mathrm{a}_3}({\bf k}_3)$};
  \node at (0.0, -1.0) {$\bullet$};
  \node at (-0.5, -1.0) {$\bullet$};
  \node at (0.5, -1.0) {$\bullet$};
  \node at (0, 0) {$\bullet$};
  \node at (1.4, 1.4) {$\bullet$};
  \node at (1.4, -1.4) {$\bullet$};
   \node at (-1.4, 1.4) {$\bullet$};
   \node at (-1.4, -1.4) {$\bullet$};
   \node at (1.0, 0) {$(z,{\bf x})$};
	\end{tikzpicture}
 \end{equation*}
The bulk-to-boundary propagator for the $a$-th gluon with normalisable(Dirichlet) boundary condition given in Eq.\eqref{Dirichlet EAdS bubo vector} is,
\begin{align}
     K_{i_a {i'}_a,i\nu_a}(z,{\bf k}_a) &=\left[\frac{\pi
     _a}{2\Gamma(i\nu_a+1)}\int_{-i\infty}^{+i\infty}\frac{\mathrm{d}s_a}{2\pi i}{z^{-2s_a+\frac{d}{2}-1}}\left(\frac{k_a}{2}\right)^{-2s_a+i\nu_a}{\Gamma{\left(s_a\pm\frac{i\nu_a}{2}\right)}}+\frac{\kappa_a}{2i\nu_a}\right]_{i_a {i'}_a}.
\end{align}
The overall $z$-integral with $m$ number of transverse bulk-to-boundary propagators proportional to $\pi_a$ is following,\footnote{It is, in fact, the integral involving $m$ modified Bessel functions $K_{i\nu_a}(zk_a)$, expressed in the Mellin-integral form given in Eq.\eqref{Bessels}.}
\begin{align}
    \int_{z_0}^{\infty}\frac{\mathrm{d}z}{z^{d-3}}z^{-2(s_1+s_2+\cdots+s_m)+m(\frac{d}{2}-1)}=-\frac{z_0^{(m-2)\frac{d}{2}-2(s_1+s_2+\cdots+s_m)+(4-m)}}{(m-2)\frac{d}{2}-2(s_1+s_2+\cdots+s_m)+(4-m)};\quad m\leq n,
\end{align}
with the condition Re$[(m-2)\frac{d}{2}-2(s_1+s_2+\cdots+s_m)+(4-m)]<0$. In the limit $z_0\to 0$, the leading contribution of the above integral comes from $(m-2)\frac{d}{2}-2(s_1+s_2+\cdots+s_m)+(4-m)\sim 0$ which is captured by the following Dirac delta function:
\begin{align}
   \lim_{z_0\to 0} \int_{z_0}^{\infty}\frac{\mathrm{d}z}{z^{d-3}}z^{-2(s_1+s_2+\cdots+s_m)+m(\frac{d}{2}-1)}&=\lim_{z_0\to 0}\left[-\frac{z_0^{(m-2)\frac{d}{2}-2(s_1+s_2+\cdots+s_m)+(4-m)}}{(m-2)\frac{d}{2}-2(s_1+s_2+\cdots+s_m)+(4-m)}\right]\nonumber\\
   &=2\pi i\, \delta\left((m-2)\frac{d}{2}-2(s_1+s_2+\cdots+s_m)+(4-m)\right).
\end{align}
Finally the contact integral with $m$ numbers of $\pi_a$ and $(n-m)$ numbers of $\kappa_b$ proportional bulk-to-boundary propagator terms becomes,
\begin{align}
       I^\text{Cont}_{m}=&\Bigg[\prod_{a=1}^m\int_{-i\infty}^{+i\infty}\frac{\mathrm{d}s_a}{2\pi i}\ 2\pi i\, \delta\left((m-2)\frac{d}{2}-2(s_1+s_2+\cdots+s_m)+(4-m)\right)\nonumber\\
      &\times\frac{{\Gamma\left(s_a\pm\frac{i\nu_a}{2}\right)}}{2\Gamma(i\nu_a+1)}\left(\frac{k_a}{2}\right)^{-2s_a+i\nu_a}\Bigg]\left(\prod_{b=m+1}^n \frac{1}{2i\nu_b}\right).
\end{align}
We can use the delta function to integrate out one external Mellin variable. Let us integrate the $s_m$ variable, and we get
\begin{align}
       I^\text{Cont}_{m}=&\frac{\left(\frac{k_m}{2}\right)^{-(m-2)\frac{d}{2}+i\nu_m+m-4}}{{4\Gamma(i\nu_m+1)}}\Bigg(\prod_{a=1}^{m-1}\frac{\left(\frac{k_a}{2}\right)^{i\nu_a}}{{2\Gamma(i\nu_a+1)}}\int_{-i\infty}^{+i\infty}\frac{\mathrm{d}s_a}{2\pi i}{{\Gamma\left(s_a\pm\frac{i\nu_a}{2}\right)}} \left(\frac{k_a}{k_m}\right)^{-2s_a}\Bigg)\nonumber\\
      &\times {\Gamma\left((m-2)\frac{d}{4}-(s_1+s_2+\cdots+s_{m-1})+\frac{4-m}{2}\pm\frac{i\nu_m}{2}\right)}\left(\prod_{b=m+1}^n \frac{1}{2i\nu_b}\right).
\end{align}
If we take the spectral parameters to be $\nu_a=\nu_b=-\frac{i}{2};\;\forall a,b$; for the massless gluons with Dirichlet boundary condition and keeping $\nu_m$ to be general, the above integration simplifies with use of Legendre duplication formula of gamma functions:
\begin{align}
    \Gamma\left(s_a\pm\frac{1}{4}\right)=2^{\frac{3}{2}-2s_a}\sqrt{\pi}\Gamma\left(2s_a-\frac{1}{2}\right),
\end{align}
and becomes,
\begin{align}
       I^\text{Cont}_{m}=&\frac{\left(\frac{k_m}{2}\right)^{-(m-2)\frac{d}{2}+i\nu_m+m-4}\sqrt{k_1k_2\cdots k_{m-1}}}{{2^{(3-m)}\Gamma(i\nu_m+1)}}\Bigg(\prod_{a=1}^{m-1}\int_{-i\infty}^{+i\infty}\frac{\mathrm{d}s_a}{2\pi i}{{\Gamma\left(2s_a-\frac{1}{2}\right)}}\left(2\frac{k_a}{k_m}\right)^{-2s_a} \Bigg)\nonumber\\
      &\times {\Gamma\left((m-2)\frac{d}{4}-(s_1+s_2+\cdots+s_{m-1})+\frac{4-m}{2}\pm\frac{i\nu_m}{2}\right)}.
\end{align}
Let us define $s=s_1+s_2+\cdots+s_{m-1}$, and the  integral further simplifies to the following form,
\begin{align}\label{gluon contact step 1}
       I^\text{Cont}_{m}=&\frac{\left(\frac{k_m}{2}\right)^{-(m-2)\frac{d}{2}+i\nu_m+m-4}\sqrt{k_1k_2\cdots k_{m-1}}}{{2^{(3-m)}\Gamma(i\nu_m+1)}}\int_{-i\infty}^{+i\infty}\frac{\mathrm{d}s}{2\pi i}\Bigg(\prod_{a=1}^{m-2}\int_{-i\infty}^{+i\infty}\frac{\mathrm{d}s_a}{2\pi i}{{\Gamma\left(2s_a-\frac{1}{2}\right)}}\left(2\frac{k_a}{k_m}\right)^{-2s_a} \Bigg)\nonumber\\
      &\hspace{-0.8cm}\times{\Gamma\left(-s+(m-2)\frac{d}{4}+\frac{4-m}{2}\pm\frac{i\nu_m}{2}\right)}\Gamma\left(2s-2(s_1+\cdots+s_{m-2})-\frac{1}{2}\right)\left(2\frac{k_{m-1}}{k_m}\right)^{2(s_1+\cdots+s_{m-2})-2s}.
\end{align}
At this stage, if we use the following integration result (see appendix A.1 of \cite{Sleight:2019mgd}):
\begin{align}
    \int_{-i\infty}^{+i\infty}\frac{\mathrm{d}s_a}{2\pi i}\;{{\Gamma\left(2s_a-\frac{1}{2}\right)\Gamma\left(t-2s_a\right)}}\;y^{2s_a} =\frac{\sqrt{y+1}}{2}\;{\Gamma\left(t-\frac{1}{2}\right)\left(\frac{1}{y}+1\right)^{-t}},
\end{align}
where the variable $y$ is the function of external momenta ${ k}_a$ and $t$ is the function of external Mellin variables $s_a$. If we use the above integration result for all the integrals over the Mellin variables $s_a;\;\forall a\in{1,2,\cdots,m-2}$, we get the final answer:
\begin{align}\label{gluon contact step 2}
       I^\text{Cont}_{m}=&\frac{\left(\frac{k_m}{2}\right)^{-(m-2)\frac{d}{2}+i\nu_m+m-4}\left(k_1+k_2+\cdots+k_{m-1}\right)^{\frac{m-1}{2}}}{{2\Gamma(i\nu_m+1)}}\int_{-i\infty}^{+i\infty}\frac{\mathrm{d}s}{2\pi i}\left(2\frac{k_1+k_2+\cdots+k_{m-1}}{k_m}\right)^{-2s}\nonumber\\
      &\times{\Gamma\left(-s+(m-2)\frac{d}{4}+\frac{4-m}{2}\pm\frac{i\nu_m}{2}\right)}\Gamma\left(2s-\frac{m-1}{2}\right).
\end{align}
The remaining integral gives the Gauss Hypergeometric function with the following definition (see appendix B.1 of \cite{Sleight:2019mgd}):
\begin{align}\label{Hyper geometric integral}
    I(a,b,c;y)&=2^{1-2a}\sqrt{\pi}\int_{-i\infty}^{+i\infty}\frac{\mathrm{d}s}{2\pi i}\Gamma(b-s)\Gamma(c-s)\Gamma(2s+2a)(2y)^{-2s}\nonumber\\
    &=y^{2a}\;2^{-2(2a+b+c-1)}\frac{\pi\Gamma(2b+2a)\Gamma(2c+2a)}{\Gamma(2a+b+c+\frac{1}{2})}{_2}F_1(2b+2a,2c+2a,2a+b+c+\frac{1}{2};\frac{1-y}{2}).
\end{align}
In our case, we have,
\begin{align}
    &a=-\frac{m-1}{4},\quad b=(m-2)\frac{d}{4}+\frac{4-m}{2}+\frac{i\nu_m}{2},\quad c=(m-2)\frac{d}{4}+\frac{4-m}{2}-\frac{i\nu_m}{2},\nonumber\\ &y=\frac{k_1+k_2+\cdots+k_{m-1}}{k_m}.
\end{align}
If we further take the spectral parameter for the $m$-th gluon to be also $\nu_m=-\frac{i}{2}$, the final expression for the contact diagram with $m$ numbers of $\pi_a$ and $(n-m)$ numbers of $\kappa_b$ proportional bulk-to-boundary propagator becomes:
\begin{align}\label{n gluon contact final answer}
      I^\text{Cont}_m=&\frac{\Gamma\left(\frac{m}{2}(d-3)-d+4\right)}{(k_1+k_2+\cdots+k_{m-1}+k_m)^{\frac{m}{2}(d-3)-d+4}}.
\end{align}
The above expression contains poles due to the Gamma function. But for $d=3$ and $m\leq 4$, the expression is non-singular.
\subsection{The contact diagram with two conformally coupled scalars, and {\it n}-photons }\label{The n-point scalar QED contact diagram}

We now evaluate the integral associated with the contact Witten diagram involving a pair of conformally coupled scalars and $n$ external photons, as illustrated in the figure below:
 \begin{equation*}
 \begin{tikzpicture}   
 \filldraw[color=blue!30, fill=red!5, very thick](0,0) circle (2);
 \begin{scope}[decoration={
    markings,
    mark=at position 0.5 with {\arrow{>}}}
    ] 
    \draw[WildStrawberry, thick, postaction={decorate}] (0,0) -- (1.4,1.4);
    \draw[WildStrawberry, thick, postaction={decorate}] (1.4,-1.4) -- (0,0);
\end{scope}
  \draw[thick, snake=snake] (-2,0) -- (0,0);
  \draw[thick, snake=snake] (0,2) -- (0,0);
  \draw[thick, snake=snake] (-1.4,1.4) -- (0,0);
  \draw[thick, snake=snake] (0,-2) -- (0,0);
  \node at (-2.6, 0) {$J({\bf k}_3)$};
  \node at (0, -2.4) {$J({\bf k}_n)$};
  \node at (0, 2.4) {$J({\bf k}_1)$};
  \node at (-1.8, 1.8) {$J({\bf k}_2)$};
  \node at (2, 1.7) {$\Phi_{+e}(\bar{\bf k}_1)$};
  \node at (2, -1.7) {$\Phi_{-e}(\bar{\bf k}_2)$};
  \node at (-1.0, -0.5) {$\bullet$};
  \node at (-0.5, -1.0) {$\bullet$};
  \node at (-0.75, -0.75) {$\bullet$};
  \node at (1.0, 0) {$(z,{\bf x})$};
  \node at (0, 0) {$\bullet$};
  \node at (-2, 0) {$\bullet$};
  \node at (1.4, 1.4) {$\bullet$};
  \node at (1.4, -1.4) {$\bullet$};
   \node at (-1.4, 1.4) {$\bullet$};
   \node at (0, 2) {$\bullet$};
   \node at (0, -2) {$\bullet$};
	\end{tikzpicture}
 \end{equation*}
 Following the analysis of the $n$-point gluon contact diagram in Appendix \ref{n-point gluon contact diagram}, the $(n+2)$-point scalar QED contact diagram involves two modified Bessel functions $K_\alpha$, arising from the scalar bulk-to-boundary propagators, together with $m$ number of Bessel functions originating from the transverse components of the photon bulk-to-boundary propagators, as given in Eqs.\eqref{EAdS bubo scalar}, \eqref{Dirichlet EAdS bubo vector}, where $m\leq n$. Consequently, the overall radial $z$-integral takes the form:
\begin{align}
   &\lim_{z_0\to 0} \int_{z_0}^{\infty}\frac{\mathrm{d}z}{z}z^{{m\frac{d}{2}-2(\bar{s}_1+\bar{s}_2+(s_1+s_2+\cdots+s_m))+(2-m)}}\nonumber\\
   =&2\pi i \delta\left({m\frac{d}{2}-2(\bar{s}_1+\bar{s}_2+(s_1+s_2+\cdots+s_m))+(2-m)}\right),
\end{align}
with the condition Re$[m\frac{d}{2}-2(\bar{s}_1+\bar{s}_2+(s_1+s_2+\cdots+s_m))+(2-m)]<0$. Here, the barred variables $\{\bar{s},\bar{\nu},\bar{\bf k}\} $ are used to distinguish the parameters associated with the scalar propagators from the corresponding unbarred variables for the photon propagators.\footnote{Throughout this section, barred variables are reserved for the scalar bulk-to-boundary propagators, while unbarred variables refer to the photon bulk-to-boundary propagators.}

For the four-point contact diagram discussed in Section \ref{Compton Four-point contact}, the number of transverse photon legs can take the values  $m=0,1,2$. For conformally coupled scalars, the Bessel function order is $\alpha=i\bar{\nu}$, with $\bar{\nu}=-\frac{i}{2}$, while for massless photons it is $\alpha=i\nu$, with $\nu=-\frac{i}{2}$.
%
%
Thus, the Bessel function orders coincide for the scalar and photon bulk-to-boundary propagators with the normalisable boundary condition, mentioned in Eq.\eqref{BC for spin 0 1}. In particular, the case $m=0$ must also be included: in this sector, all external photon legs contribute through the longitudinal components of their bulk-to-boundary propagators. Now, the contact integral with respect to external Mellin variables becomes,
\begin{align}
      \bar{I}^\text{Cont}_m=&\Bigg(\prod_{a=1}^m\int_{-i\infty}^{+i\infty}\frac{\mathrm{d}s_a}{2\pi i}\frac{{\Gamma\left(s_a\pm\frac{i\nu_a}{2}\right)}}{2\Gamma(i\nu_a+1)}\left(\frac{k_a}{2}\right)^{-2s_a+i\nu_a}\Bigg) \Bigg(\prod_{b=1,2}\int_{-i\infty}^{+i\infty}\frac{\mathrm{d}\bar{s}_b}{2\pi i}\frac{{\Gamma\left(\bar{s}_b\pm\frac{i{\bar{\nu}}_b}{2}\right)}}{2\Gamma(i\bar{\nu}_b+1)}\left(\frac{\bar{k}_b}{2}\right)^{-2\bar{s}_b+i\bar{\nu}_b}\Bigg)  \nonumber\\
      &\times \left(\prod_{c=m+1}^n \frac{1}{2i\nu_c}\right)2\pi i \delta\left({m\frac{d}{2}-2(\bar{s}_1+\bar{s}_2+(s_1+s_2+\cdots+s_m))+(2-m)}\right),
      \end{align}
where $c$ index is for the number of photon propagators proportional to longitudinal part with $\kappa_c$. After integrating the Mellin variable $s_m$ by using the delta function we get,
\begin{align}
      \bar{I}^\text{Cont}_m=&\frac{\left(\frac{k_m}{2}\right)^{-m\frac{d}{2}+m-2+i\nu_m}}{{4\Gamma(i\nu_m+1)}}\Bigg(\prod_{a=1}^{m-1}\frac{\left(\frac{k_a}{2}\right)^{i\nu_a}}{{2\Gamma(i\nu_a+1)}}\int_{-i\infty}^{+i\infty}\frac{\mathrm{d}s_a}{2\pi i}{{\Gamma\left(s_a\pm\frac{i\nu_a}{2}\right)}}\left(\frac{k_a}{k_m}\right)^{-2s_a} \Bigg)\nonumber\\
      &\times \Bigg(\prod_{b=1,2}\frac{\left(\frac{\bar{k}_b}{2}\right)^{i\bar{\nu}_b}}{{2\Gamma(i\bar{\nu}_b+1)}}\int_{-i\infty}^{+i\infty}\frac{\mathrm{d}\bar{s}_b}{2\pi i}{{\Gamma\left(\bar{s}_b\pm\frac{i\bar{\nu}_b}{2}\right)}}\left(\frac{\bar{k}_b}{k_m}\right)^{-2\bar{s}_b}\Bigg)\left(\prod_{c=m+1}^n \frac{1}{2i\nu_c}\right)  \nonumber\\
      &\times {\Gamma\left(m\frac{d}{4}-(\bar{s}_1+\bar{s}_2+(s_1+s_2+\cdots+s_{m-1}))+\frac{2-m}{2}\pm\frac{i\nu_m}{2}\right)}.
\end{align}
Keeping the spectral parameter $\nu_m$ general and after using the Gamma function duplication formula, we have the following integral:
\begin{align}
      \bar{I}^\text{Cont}_m=&\frac{\left(\frac{k_m}{2}\right)^{-m\frac{d}{2}+m-2+i\nu_m}\sqrt{\bar{k}
      _1\bar{k}
      _2k_1\cdots k_{m-1}}}{{2^{1-m}\Gamma(i\nu_m+1)}}\Bigg(\prod_{a=1}^{m-1}\int_{-i\infty}^{+i\infty}\frac{\mathrm{d}s_a}{2\pi i}{{\Gamma\left(2s_a-\frac{1}{2}\right)}}\left(2\frac{k_a}{k_m}\right)^{-2s_a} \Bigg)\nonumber\\
      &\times \Bigg(\prod_{b=1,2}\int_{-i\infty}^{+i\infty}\frac{\mathrm{d}\bar{s}_b}{2\pi i}{{\Gamma\left(2\bar{s}_b-\frac{1}{2}\right)}}\left(2\frac{\bar{k}_b}{k_m}\right)^{-2\bar{s}_b} \Bigg)\nonumber\\ 
      &\times{\Gamma\left(m\frac{d}{4}-(\bar{s}_1+\bar{s}_2+(s_1+\cdots+s_{m-1}))+\frac{2-m}{2}\pm\frac{i\nu_m}{2}\right)}.
\end{align}
Following the similar steps from Eq.\eqref{gluon contact step 1}-\eqref{gluon contact step 2} of $m$-gluon contact integral with the replacement of variable $s=s_1+s_2+\cdots+s_{m-1}$, and then with $\bar{s}=s+\bar{s}_1+\bar{s}_2$, we have, 
\begin{align}
      \bar{I}^\text{Cont}_m=&\frac{2\left(\frac{k_m}{2}\right)^{-m\frac{d}{2}+m-2+i\nu_m}\sqrt{\bar{k}
      _1\bar{k}
      _2}\left(k_1+k_2+\cdots+k_{m-1}\right)^{\frac{m-1}{2}}}{{\Gamma(i\nu_m+1)}} \nonumber\\
      &\times\int_{-i\infty}^{+i\infty}\frac{\mathrm{d}\bar{s}}{2\pi i}\left(2\frac{k_1+\cdots+k_{m-1}}{k_m}\right)^{-2(\bar{s}-\bar{s}_1-\bar{s}_2)} \Bigg(\prod_{b=1,2}\int_{-i\infty}^{+i\infty}\frac{\mathrm{d}\bar{s}_b}{2\pi i}{{\Gamma\left(2\bar{s}_b-\frac{1}{2}\right)}}\left(2\frac{\bar{k}_b}{k_m}\right)^{-2\bar{s}_b} \Bigg)\nonumber\\
      &\times\Gamma\left(2(\bar{s}-\bar{s}_1-\bar{s}_2)-\frac{m-1}{2}\right){\Gamma\left(-\bar{s}+m\frac{d}{4}+\frac{2-m}{2}\pm\frac{i\nu_m}{2}\right)} .
\end{align}
We can again use the standard integration result in Eq.\eqref{Stadard Int 1} to integrate the Mellin variables $\bar{s}_1$ and $\bar{s}_2$ for the conformally coupled scalars and  after that the final $\bar{s}$ integral is like Eq.\eqref{Hyper geometric integral}, which gives the Gauss Hypergeometric function ${_2}F_1$. If we take the spectral parameter for the $m$-th massless photon to be also $\nu_m=-\frac{i}{2}$, the final expression for the contact diagram with a pair of conformally coupled scalar and $m$ numbers of transverse  photon bulk-to-boundary propagator becomes:
\begin{align}\label{2 scalar m photon contact}
      \bar{I}^\text{Cont}_m=&\frac{\Gamma\left(\frac{m}{2}(d-3)+1\right)}{(\bar{k}
      _1+\bar{k}
      _2+k_1+k_2+\cdots+k_{m-1}+k_m)^{\frac{m}{2}(d-3)+1}}.
\end{align}
In EAdS$_{3+1}$ background, the above expression is non-singular.
\subsection{The QED scattering with two conformally coupled scalars, and {\it n}-photons }\label{scalar exchanged qed n point}

Let us compute the case for the conformally coupled scalar exchanged amplitude between two EAdS bulk points $(z,{\bf x})$ and $(\bar{z},\bar{\bf x})$, where the left and right vertices have one scalar external bulk-to-boundary legs proportional to the Bessel $K_{\frac{1}{2}}(kz)$ function on each.\footnote{We consider the spectral parameter for the scalar and photon to be $\nu=-\frac{i}{2}$ with Dirichlet boundary condition.} The left and right vertices have $n_L$ and $n_R$ numbers of photon external bulk-to-boundary leg proportional to Bessel $K_{\frac{1}{2}}(kz)$ function respectively.
 \begin{equation*}
 \begin{tikzpicture}    
 \filldraw[color=blue!30, fill=red!5, very thick] (0,0) circle (2);
 \begin{scope}[decoration={
    markings,
    mark=at position 0.5 with {\arrow{>}}}
    ] 
    \draw[MidnightBlue, thick,postaction={decorate}] (0.5,0) -- (-0.5,0);
    \draw[WildStrawberry, thick, postaction={decorate}] (1.4,1.4) -- (0.5,0);
    \draw[WildStrawberry, thick, postaction={decorate}] (-0.5,0) -- (-1.4,-1.4);
\end{scope}
  \draw[thick, snake=snake] (0.5,0) -- (1.4,-1.4);
  \draw[thick, snake=snake] (-0.5,0) -- (-1.4,1.4);
  \draw[thick, snake=snake] (0.5,0) -- (2.0,0.4);
  \draw[thick, snake=snake] (-0.5,0) -- (-1.9,-0.4);
  \node at (0.0, -0.5) {$\phi_2(z,{\bf p})$};
   \node at (-2.5,0.4) {$\bullet$};
   \node at (-2.5,0.6) {$\bullet$};
   \node at (-2.5,0.8) {$\bullet$};
   \node at (2.5,-0.4) {$\bullet$};
   \node at (2.5,-0.6) {$\bullet$};
   \node at (2.5,-0.8) {$\bullet$};
  \node at (-2.2, -1.5) {$\Phi_{+e}({\bf k})$};
  \node at (-2.2, 1.5) {$J({\bf k}_{n_L})$};
  \node at (-2.5,- 0.4) {$J({\bf k}_{1})$};
  \node at (2.2, -1.5) {$J(\overline{\bf k}_{n_R})$};
  \node at (2.2, 1.5) {$\Phi_{-e}(\overline{\bf k})$};
  \node at (2.5,0.4) {$J(\overline{\bf k}_{1})$};
  \node at (-1.95,-0.4) {$\bullet$};
  \node at (1.95,0.4) {$\bullet$};
  \node at (0.5, 0) {$\bullet$};
  \node at (-0.5, 0) {$\bullet$};
  \node at (-1.3, 0.2) {$(z,{\bf x})$};
  \node at (1.3, -0.2) {$(\bar{z},\bar{\bf x})$};
  \node at (1.4, 1.4) {$\bullet$};
  \node at (1.4, -1.4) {$\bullet$};
  \node at (-1.4, 1.4) {$\bullet$};
  \node at (-1.4, -1.4) {$\bullet$};
	\end{tikzpicture}
 \end{equation*}
  The conformally coupled scalar bulk-to-bulk internal line with Dirichlet boundary condition and spatial momentum ${\bf p}$ contributes according to Eq.\eqref{standard bubu sc eads}:
\begin{equation}
   G_{\frac{d+1}{2}}(z,\bar{z};{\bf  p}) = z^{\frac{d}{2}}{\bar z}^{\frac{d}{2}}\left[\theta\left(z-{\bar z}\right)K_{\frac{1}{2}}\left(p z\right)I_{\frac{1}{2}}\left(p {\bar z}\right)+\theta\left({\bar z}-z\right)I_{\frac{1}{2}}\left(p z\right)K_{\frac{1}{2}}\left(p {\bar z}\right)\right].
\end{equation}
  First consider the case for $z>\bar{z}$ to evaluate the exchanged integral $\bar{I}^{\text{Exch}}_>$. If we use the Mellin-Barnes integral representations of the Bessel functions in Eq.\eqref{Bessels} for the internal and external legs of the above Witten diagram and use the Gamma function duplication formula in Eq.\eqref{gamma duplication}, we get:
\begin{align}
   \bar{I}^{\text{Exch}}_> = {2^2}&\int_{z_0}^\infty{\mathrm{d}z\mathrm{d}\bar{z}}\,\theta(z-\bar{z})z^{\alpha}\bar{z}^{\beta} \int_{-i\infty}^{
    +i\infty}\frac{\mathrm{d}s}{2\pi i}(2\sqrt{k}){\Gamma(2s-\frac{1}{2})}(k)^{-2s}\prod_{a=1}^{n_L}\frac{\mathrm{d}s_a}{2\pi i}(2\sqrt{k_a}){\Gamma(2s_a-\frac{1}{2})}(k_a)^{-2s_a}\nonumber\\
    \times&\int_{-i\infty}^{
    +i\infty}\frac{\mathrm{d}\overline{s}}{2\pi i}(2\sqrt{\overline{k}}){\Gamma(2\overline{s}-\frac{1}{2})}({\overline{k}})^{-2\overline{s}}\prod_{b=1}^{n_R}\frac{\mathrm{d}\overline{s}_b}{2\pi i}(2\sqrt{\bar{k}_b}){\Gamma(2\overline{s}_b-\frac{1}{2})}({\overline{k}_b})^{-2\overline{s}_b}\nonumber\\
    \times&\int_{-i\infty}^{
    +i\infty}\frac{\mathrm{d}u_1}{2\pi i}\frac{\mathrm{d}{u}_2}{2\pi i}e^{-i{\pi}({u}_2+\frac{1}{4})}{\sin(\pi({u}_2-\frac{1}{4}))}{p}^{-2(u_1+{u}_2)}\Gamma(2{u}_1-\frac{1}{2}){\Gamma(2{u}_2-\frac{1}{2})}.
\end{align}
The variables $\alpha$ and $\beta$ are the combinations of internal and external Mellin variables. Here the external Mellin variables are denoted by $(s,s_a)$ and $(\overline{s},\overline{s}_b)$ for the (scalar, photon) legs of the left and right vertex, respectively, while the internal ones are denoted by $u_1$ and ${u}_2$. The number of $s_a$ and $\overline{s}_b$ integrals will change depending on the transverse and longitudinal part of the respective photon bulk-to-boundary propagator contribution. With the step function, the integral over the EAdS radial coordinate becomes:\footnote{We have to consider the radial coordinate integral factor $\int_{z_0}^{\infty}\frac{\mathrm{d}z}{z^{d-1}}$ and $\int_{z_0}^{\infty}\frac{\mathrm{d}\bar{z}}{\bar{z}^{d-1}}$, that are coming from the scalar QED vertices.}
\begin{align}
&\int_{z_0}^\infty{\mathrm{d}z}\int_{z_0}^\infty{\mathrm{d}\bar{z}}\,\theta(z-\bar{z})z^{\alpha}\bar{z}^{\beta}=\frac{z_0^{\alpha+\beta+2}}{(\alpha+1)(\alpha+\beta+2)};\qquad \text{ Re}[\alpha+1]<0.
\end{align}
The boundary limit $z_0\to 0$ is encoded in the pole at $\alpha+\beta+2\sim 0$, which is captured by the following Dirac delta distribution:
\begin{align}
&\lim_{z_0\to 0}\int_{z_0}^\infty{\mathrm{d}z}\int_{z_0}^\infty{\mathrm{d}\bar{z}}\,\theta(z-\bar{z})z^{\alpha}\bar{z}^{\beta}={-}2\pi i\;\frac{\delta(\alpha+\beta+2)}{(\alpha+1)}.
\end{align}
We can integrate out one internal Mellin variable using the delta function and define the following new set of variables:
\begin{align}
&u_1:=w+u,\quad u_2=\overline{w}-u,
\end{align}
where, $2u:=-\alpha-1=\beta+1$. The variables $w$ and $\overline{w}$ are the functions of the Mellin variables as follows:
\begin{align}
\alpha:=1+n_L(\frac{d}{2}-1)-2(s+s_1+\cdots+s_{n_L})-2u_1;\quad w:=1+\frac{n_L}{2}(\frac{d}{2}-1)-(s+s_1+\cdots+s_{n_L}),\nonumber\\
\beta:=1+n_R(\frac{d}{2}-1)-2(\overline{s}+\overline{s}_1+\cdots+\overline{s}_{n_R})-
2u_2;\quad \overline{w}:=1+\frac{n_R}{2}(\frac{d}{2}-1)-(\overline{s}+\overline{s}_1+\cdots+\overline{s}_{n_R}).
\end{align}
The condition $\text{ Re}[\alpha+1]<0$ translates to the condition $\text{Re}[u]>0$ which we represent by $u+\epsilon$ prescription in the complex $u$-plane. The condition $\alpha+\beta+2= 0$ implies $w+\overline{w}=u_1+u_2$, and in terms of the new variables, the exchanged integral becomes:
\begin{align}\label{n point qed 1st step}
   \bar{I}^{\text{Exch}}_> =&{(2)^{n_L+n_R+2}\sqrt{k\overline{k}(k_1\cdots k_{n_L})(\overline{k}_1\cdots \overline{k}_{n_R})}}\prod_{a=1}^{n_L}\prod_{b=1}^{n_R}\int_{-i\infty}^{
    +i\infty}\frac{\mathrm{d}s}{2\pi i}\frac{\mathrm{d}\overline{s}}{2\pi i}\frac{\mathrm{d}s_a}{2\pi i}\frac{\mathrm{d}\overline{s}_b}{2\pi i}\frac{\mathrm{d}u}{2\pi i}\nonumber\\
   &\hspace{-1.5cm}\times \frac{e^{-i{\pi}(\overline{w}-u+\frac{1}{4})}{\sin(\pi(\overline{w}-u-\frac{1}{4}))}}{u+\epsilon} I_{p,k,k_1,\cdots,k_{n_L}}(w+u,s,s_1,\cdots,s_{n_L})I_{p,\overline{k},\overline{k}_1,\cdots,\overline{k}_{n_R}}(\overline{w}-u,\overline{s},\overline{s}_1,\cdots,\overline{s}_{n_R}),
\end{align}
where, in our notations the integrand has the following definition:
\begin{align}
    &I_{k_1,\cdots,k_n}(s_1,\cdots,s_n):=\prod_{a=1}^{n}\Gamma(2s_a-\frac{1}{2}){k_a}^{-2s_a}.
\end{align}
If we use the following trigonometric identity:
\begin{align}
    {e^{-i{\pi}(\overline{w}-u+\frac{1}{4})}}\sin{(\pi(\overline{w}-u-\frac{1}{4}))}=\frac{e^{-{2\pi i}(\frac{1}{4})}-e^{-{2\pi i}(\overline{w}-u)}}{2i},
\end{align}
we get,
\begin{align}
   \bar{I}^{\text{Exch}}_> =&\frac{{(2)^{n_L+n_R+2}}}{2i}{\sqrt{k\overline{k}(k_1\cdots k_{n_L})(\overline{k}_1\cdots \overline{k}_{n_R})}}\int_{-i\infty}^{
    +i\infty}\frac{\mathrm{d}s}{2\pi i}\frac{\mathrm{d}\overline{s}}{2\pi i}\frac{\mathrm{d}s_a}{2\pi i}\frac{\mathrm{d}\overline{s}_b}{2\pi i}\nonumber\\
    &\times\int_{-i\infty}^{
    +i\infty}\frac{\mathrm{d}u}{2\pi i}\frac{I_{p,k,k_1,\cdots,k_{n_L}}(w+u,s,s_1,\cdots,s_{n_L})}{u+\epsilon}\Bigg[{e^{-2\pi i(\frac{1}{4})}}I_{p,\overline{k},\overline{k}_1,\cdots,\overline{k}_{n_R}}(\overline{w}-u,\overline{s},\overline{s}_1,\cdots,\overline{s}_{n_R})\nonumber\\
   &\hspace{2cm}-{e^{-2\pi i(1+\frac{n_R}{2}(\frac{d}{2}-1)-u)}}I_{p,\overline{k}e^{-\pi i},\overline{k}_1e^{-\pi i},\cdots,\overline{k}_{n_R}e^{-\pi i}}(\overline{w}-u,\overline{s},\overline{s}_1,\cdots,\overline{s}_{n_R})\Bigg].
\end{align}
Now if we integrate all the external Mellin variables of the left amplitude by using the standard integral given in Eq.\eqref{Stadard Int 1}, we get:
\begin{align}
   &\prod_{a=1}^{n_L}\int_{-i\infty}^{
    +i\infty}\frac{\mathrm{d}s}{2\pi i}\frac{\mathrm{d}s_a}{2\pi i}I_{p,k,k_1,\cdots,k_{n_L}}(w+u,s,s_1,\cdots,s_{n_L})\nonumber\\
    =&\prod_{a=1}^{n_L}\int_{-i\infty}^{
    +i\infty}\frac{\mathrm{d}s}{2\pi i}\frac{\mathrm{d}s_a}{2\pi i}\Gamma(2s-\frac{1}{2})\Gamma(2s_a-\frac{1}{2})\left({\frac{p}{k}}\right)^{2s}\left({\frac{p}{k_a}}\right)^{2s_a}\nonumber\\
    &\times\Gamma(2+{n_L}(\frac{d}{2}-1)-2(s+s_1+\cdots+s_{n_L})
    +2u-\frac{1}{2}){p}^{-2-{n_L}(\frac{d}{2}-1)-2u}\nonumber\\
    =&\frac{{(p+k+k_1+\cdots+k_{n_L})}^{-1-{n_L}(\frac{d-3}{2})-2u}\Gamma(1+{n_L}(\frac{d-3}{2})
    +2u)}{(2)^{n_L+1}\sqrt{pkk_1\cdots k_{n_L}}}.
\end{align}
Similarly, for the right hand amplitude we get:
\begin{align}
   &\prod_{b=1}^{n_R}\int_{-i\infty}^{
    +i\infty}\frac{\mathrm{d}\overline{s}}{2\pi i}\frac{\mathrm{d}\overline{s}_a}{2\pi i}I_{p,\overline{k},\overline{k}_1,\cdots,\overline{k}_{n_R}}(\overline{w}-u,\overline{s},\overline{s}_1,\cdots,\overline{s}_{n_R})\nonumber\\
    =&\frac{{(p+\overline{k}+\overline{k}_1+\cdots+\overline{k}_{n_R})}^{-1-{n_R}(\frac{d-3}{2})+2u}\Gamma(1+{n_R}(\frac{d-3}{2})
    -2u)}{(2)^{n_R+1}\sqrt{p\overline{k}\overline{k}_1\cdots\overline{k}_{n_R}}}.
\end{align}
In total we have the following exchanged integral over the Mellin variable $u$ for $z>\bar{z}$:
\begin{align}
   \bar{I}^{\text{Exch}}_> =&\frac{{(p+k+k_1+\cdots+k_{n_L})}^{-1-{n_L}(\frac{d-3}{2})}(p+\overline{k}+\overline{k}_1+\cdots+\overline{k}_{n_R})^{-1-{n_R}(\frac{d-3}{2})}}{2i p}e^{-2\pi i(\frac{1}{4})}\nonumber\\
    &\times\int_{-i\infty}^{
    +i\infty}\frac{\mathrm{d}u}{2\pi i}\frac{\Gamma(1+{n_L}(\frac{d-3}{2})
    +2u)\Gamma(1+{n_R}(\frac{d-3}{2})
    -2u)}{u+\epsilon}\left(\frac{p+\overline{k}+\overline{k}_1+\cdots+\overline{k}_{n_R}}{p+k+k_1+\cdots+k_{n_L}}\right)^{2u}\nonumber\\
    &-\frac{{(p+k+k_1+\cdots+k_{n_L})}^{-1-{n_L}(\frac{d-3}{2})}(p-\overline{k}-\overline{k}_1-\cdots-\overline{k}_{n_R})^{-1-{n_R}(\frac{d-3}{2})}}{2i p}e^{-2\pi i(\frac{3}{4}+\frac{n_R}{2}(\frac{d-3}{2}))}\nonumber\\
   &\hspace{-1.2cm}\times \int_{-i\infty}^{
    +i\infty}\frac{\mathrm{d}u}{2\pi i}\frac{e^{2\pi iu}\Gamma(1+{n_L}(\frac{d-3}{2})
    +2u)\Gamma(1+{n_R}(\frac{d-3}{2})
    -2u)}{u+\epsilon}\left(\frac{p-\overline{k}-\overline{k}_1-\cdots-\overline{k}_{n_R}}{p+k+k_1+\cdots+k_{n_L}}\right)^{2u}.
\end{align}
There are two following series of poles coming from the Gamma functions for the $u$-integral:
\begin{align}
    u&=\frac{1}{2}+\frac{n_R}{4}({d-3})+\frac{n}{2};\quad \forall n\in \mathbb{N}_0,\nonumber\\
    u&=-\frac{1}{2}-\frac{n_L}{4}({d-3})-\frac{m}{2};\quad \forall m\in \mathbb{N}_0.
\end{align}
We will close the contour to the right to avoid the pole at $u=-\epsilon$, and we have (extra $-ve$ sign is absorbed by the clockwise contour),
\begin{align}\label{n point qed last step}
   \bar{I}^{\text{Exch}}_> =&\frac{{(p+k+k_1+\cdots+k_{n_L})}^{-2-({n_L+n_R})(\frac{d-3}{2})}\Gamma(2+({n_L+n_R})(\frac{d-3}{2})
    )}{2i p(1+{n_R}(\frac{d-3}{2}))}e^{-2\pi i(\frac{1}{4})}\nonumber\\
    &\hspace{-0.8cm}\times\Bigg[{_2}F_1\left(2+({n_L+n_R})(\frac{d-3}{2}),1+{n_R}(\frac{d-3}{2}),2+{n_R}(\frac{d-3}{2});-\frac{p+\overline{k}+\overline{k}_1+\cdots+\overline{k}_{n_R}}{p+k+k_1+\cdots+k_{n_L}}\right)\nonumber\\
    &\hspace{-0.8cm}-{_2}F_1\left(2+({n_L+n_R})(\frac{d-3}{2}),1+{n_R}(\frac{d-3}{2}),2+{n_R}(\frac{d-3}{2});\frac{p-\overline{k}-\overline{k}_1-\cdots-\overline{k}_{n_R}}{p+k+k_1+\cdots+k_{n_L}}\right)\Bigg].
\end{align}
For the radial integral with $z<\bar{z}$ condition we have:
\begin{align}
&\lim_{z_0\to 0}\int_{z_0}^\infty{\mathrm{d}z}\int_{z_0}^\infty{\mathrm{d}\bar{z}}\,\theta(\bar{z}-z)z^{\alpha}\bar{z}^{\beta}={-}2\pi i\;\frac{\delta(\alpha+\beta+2)}{(\beta+1)};
\qquad \text{Re}[\beta+1]<0,
\end{align}
and if we do the exchanged integral in a similar way we get for $z<\bar{z}$,
\begin{align}
   \bar{I}^{\text{Exch}}_< =&\frac{{(p+\overline{k}+\overline{k}_1+\cdots+\overline{k}_{n_R})}^{-2-({n_L+n_R})(\frac{d-3}{2})}\Gamma(2+({n_L+n_R})(\frac{d-3}{2})
    )}{2i p(1+{n_L}(\frac{d-3}{2}))}e^{-2\pi i(\frac{1}{4})}\nonumber\\
    &\hspace{-0.8cm}\times\Bigg[{_2}F_1\left(2+({n_L+n_R})(\frac{d-3}{2}),1+{n_L}(\frac{d-3}{2}),2+{n_L}(\frac{d-3}{2});-\frac{p+k+k_1+\cdots+k_{n_L}}{p+\overline{k}+\overline{k}_1+\cdots+\overline{k}_{n_R}}\right)\nonumber\\
    &\hspace{-0.8cm}-{_2}F_1\left(2+({n_L+n_R})(\frac{d-3}{2}),1+{n_L}(\frac{d-3}{2}),2+{n_L}(\frac{d-3}{2});\frac{p-k-k_1-\cdots-k_{n_L}}{p+\overline{k}+\overline{k}_1+\cdots+\overline{k}_{n_R}}\right)\Bigg].
\end{align}
In section \ref{Compton 4 pt}, we use the following general formula:
\begin{equation}
\bar{I}^{\text{Exch}}:=\bar{I}^{\text{Exch}}_>+\bar{I}^{\text{Exch}}_<,
\end{equation}
for the $(n+2)$-point Witten diagram in the scalar QED process with $n_L$ and $n_R$ numbers of transverse photon external bulk-to-boundary legs in the left and right vertices, respectively, to evaluate the four-point scalar exchange Compton scattering process.
\subsection{The {\it n}-point pure gluon exchanged diagram}\label{n-point gluon exchange}

In this section, we compute the case for the $n$-point pure gluon correlator with a massless gluon exchange between two EAdS bulk points $(z,{\bf x})$ and $(\bar{z},\bar{\bf x})$.\footnote{We use unbarred variables $({\bf k}_a, \nu_a, s_a)$ and barred ones $(\bar{\bf k}_a, \bar{\nu}_a, \bar{s}_a)$ for the left and right vertices, respectively.} The left and right vertices are associated with the  $n_L$ and $n_R$ numbers of the transverse part of the gluon external bulk-to-boundary leg that are proportional to the Bessel $K_{\frac{1}{2}}(kz)$ function.\footnote{We consider the spectral parameter for the gluons to be $\nu=-\frac{i}{2}$.} The transverse part of the gluon bulk-to-bulk internal line with momentum ${\bf p}$ contributes according to Eq.\eqref{transverse EAdS bubu vector}. The exchanged Witten diagram for $n$-gluons\footnote{Here in our case $n=(n_L+n_R)\leq 4.$} is following: 
 \begin{equation*}
 \begin{tikzpicture}        
 \filldraw[color=blue!30, fill=red!5, very thick] (0,0) circle (2);
  \draw[MidnightBlue, thick,
    decorate,
    decoration={
      coil,
      aspect=0.5,
      segment length=5pt,
      amplitude=5pt
    }
  ] (0.5,0) -- (0.5,1.9);
  \draw[PineGreen, thick,
    decorate,
    decoration={
      coil,
      aspect=0.5,
      segment length=5pt,
      amplitude=5pt
    }
  ] (0.5,0) -- (0.5,-1.9);
  \draw[Cyan, thick,
    decorate,
    decoration={
      coil,
      aspect=0.5,
      segment length=5pt,
      amplitude=5pt
    }
  ] (2.0,0.4) -- (0.5,0);
  \draw[WildStrawberry, thick,
    decorate,
    decoration={
      coil,
      aspect=0.5,
      segment length=5pt,
      amplitude=5pt
    }
  ] (-0.5,1.9) -- (-0.5,0);
  \draw[Bittersweet, thick,
    decorate,
    decoration={
      coil,
      aspect=0.5,
      segment length=5pt,
      amplitude=5pt
    }
  ] (-1.9,-0.4) -- (-0.5,0);
  \draw[YellowOrange, thick,
    decorate,
    decoration={
      coil,
      aspect=0.5,
      segment length=5pt,
      amplitude=5pt
    }
  ] (-0.5,-1.9) -- (-0.5,0);
  \draw[Purple, thick,
    decorate,
    decoration={
      coil,
      aspect=0.5,
      segment length=5pt,
      amplitude=5pt
    }
  ] (0.5,0) -- (-0.5,0);
   \node at (-2.5,0.4) {$\bullet$};
   \node at (-2.5,0.6) {$\bullet$};
   \node at (-2.5,0.8) {$\bullet$};
   \node at (2.5,-0.4) {$\bullet$};
   \node at (2.5,-0.6) {$\bullet$};
   \node at (2.5,-0.8) {$\bullet$};
  \node at (-0.5, -2.4) {${\bf k}_{1}$};
  \node at (-0.5, 2.4) {${\bf k}_{n_L}$};
  \node at (-2.5,- 0.4) {${\bf k}_{2}$};
  \node at (0.5, -2.4) {$\overline{\bf k}_{n_R}$};
  \node at (0.5, 2.4) {$\overline{\bf k}_1$};
  \node at (2.5,0.4) {$\overline{\bf k}_{2}$};
  \node at (-1.95,-0.4) {$\bullet$};
  \node at (1.95,0.4) {$\bullet$};
  \node at (0.5, 0) {$\bullet$};
  \node at (-0.5, 0) {$\bullet$};
  \node at (-1.3, 0.3) {$(z,{\bf x})$};
  \node at (1.3, -0.3) {$(\bar{z},\bar{\bf x})$};
  \node at (0.5, 1.9) {$\bullet$};
  \node at (0.5, -1.9) {$\bullet$};
  \node at (-0.5, 1.9) {$\bullet$};
  \node at (-0.5, -1.9) {$\bullet$};
	\end{tikzpicture}
 \end{equation*}
 First consider the transverse part of the exchanged gluon line.  For $z>\bar{z}$, we have to evaluate the following exchanged integral $I^{\text{Exch}}_{\perp,>}$ first:
\begin{align}
   I^{\text{Exch}}_{\perp,>} = &\int_{z_0}^\infty\frac{\mathrm{d}z}{z^{d-3}}\frac{\mathrm{d}\bar{z}}{\bar{z}^{d-3}}z^{(n_{L}+1)(\frac{d}{2}-1)}\bar{z}^{(n_{R}+1)(\frac{d}{2}-1)}\theta(z-\bar{z})\nonumber\\
   &\left(\prod_{a=1}^{n_L}\mathcal{N}_a(k_a,\nu_a)K_{i\nu_a}(k_az)\right)\left(\prod_{b=1}^{n_R}\mathcal{N}_b(\bar{k}_b,\bar{\nu}_b)K_{i\bar{\nu}_b}(\bar{k}_b\bar{z})\right)K_{i\nu}(pz)I_{i\nu}(p\bar{z}),
\end{align}
where the normalisation $\mathcal{N}(k,\nu):=\frac{\left(\frac{k}{2}\right)^{i\nu}}{\Gamma(i\nu+1)}$ is for the bulk-to-boundary gluon legs. If we use the Mellin-Barnes integral representations for the Bessel functions in Eq.\eqref{Bessels} that appear in the internal and external legs of the above Witten diagram, and use the Gamma function duplication formula in Eq.\eqref{gamma duplication} for $\nu_a=\bar{\nu}_b=\nu=-\frac{i}{2}$, we get:
\begin{align}
   I^{\text{Exch}}_{\perp,>} = {2^2}&\int_{z_0}^\infty{\mathrm{d}z\mathrm{d}\bar{z}}\,\theta(z-\bar{z})z^{\alpha}\bar{z}^{\beta} \prod_{a=1}^{n_L}\frac{\mathrm{d}s_a}{2\pi i}(2\sqrt{k_a}){\Gamma(2s_a-\frac{1}{2})}(k_a)^{-2s_a}\prod_{b=1}^{n_R}\frac{\mathrm{d}\overline{s}_b}{2\pi i}(2\sqrt{\bar{k}_b}){\Gamma(2\overline{s}_b-\frac{1}{2})}({\overline{k}_b})^{-2\overline{s}_b}\nonumber\\
    \times&\int_{-i\infty}^{
    +i\infty}\frac{\mathrm{d}u_1}{2\pi i}\frac{\mathrm{d}{u}_2}{2\pi i}e^{-i{\pi}({u}_2+\frac{1}{4})}{\sin(\pi({u}_2-\frac{1}{4}))}{p}^{-2(u_1+{u}_2)}\Gamma(2{u}_1-\frac{1}{2}){\Gamma(2{u}_2-\frac{1}{2})}.
\end{align}
The variables $\alpha$ and $\beta$ are the combinations of internal and external Mellin variables. Here the external Mellin variables are denoted by $s_a$ and $\overline{s}_b$ for the gluon legs of the left and right vertex, respectively, while the internal ones are denoted by $u_1$ and ${u}_2$. The number of $s_a$ and $\overline{s}_b$ integrals will change depending on the transverse and longitudinal parts of the respective gluon bulk-to-boundary propagator contribution.\footnote{If the longitudinal part of all the gluon bulk-to-boundary legs are contributing to either the left or right vertex of the Witten diagram then $n_L=n_R=0$.} In the boundary limit $z_0\to 0$, the integral over the radial coordinate becomes:
\begin{align}
\lim_{z_0\to 0}\int_{z_0}^\infty{\mathrm{d}z}\int_{z_0}^\infty{\mathrm{d}\bar{z}}\,\theta(z-\bar{z})z^{\alpha}\bar{z}^{\beta}=&{-}2\pi i\;\frac{\delta(\alpha+\beta+2)}{(\alpha+1)};\qquad \text{ Re}[\alpha+1]<0.
\end{align}
Similar to the scalar QED case, we can integrate out one internal Mellin variable using the delta function and we have  the following definition of new set of variables: 
\begin{align}
&u_1:=w+u,\quad u_2=\overline{w}-u,
\end{align}
where, $2u:=-\alpha-1=\beta+1$, and the constraint $\text{ Re}[\alpha+1]<0$ becomes $\text{Re}[u]>0$. The variables $w$ and $\overline{w}$ with the condition $w+\overline{w}=u_1+u_2$ are following:
\begin{align}
&\alpha:=(3-d)+(n_L+1)(\frac{d}{2}-1)-2\sum_{a=1}^{n_L}s_a-2u_1;\quad w:=\frac{4-d}{2}+\frac{n_L+1}{2}(\frac{d}{2}-1)-\sum_{a=1}^{n_L}s_a,\nonumber\\
&\beta:=(3-d)+(n_R+1)(\frac{d}{2}-1)-2\sum_{b=1}^{n_R}\bar{s}_b-
2u_2;\quad \overline{w}:=\frac{4-d}{2}+\frac{n_R+1}{2}(\frac{d}{2}-1)-\sum_{b=1}^{n_R}\bar{s}_b.
\end{align}
Now we can follow the steps from Eq.\eqref{n point qed 1st step} to \eqref{n point qed last step} of the previous section \ref{scalar exchanged qed n point} to have the following final answer,
\begin{align}
   I^{\text{Exch}}_{\perp,>} =&\frac{{(p+k_1+\cdots+k_{n_L})}^{-2-({n_L+n_R-2})(\frac{d-3}{2})}\Gamma(2+({n_L+n_R-2})(\frac{d-3}{2})
    )}{2i p(1+{(n_R-1)}(\frac{d-3}{2}))}e^{-2\pi i(\frac{1}{4})}\nonumber\\
    &\hspace{-1.2cm}\times\Bigg[{_2}F_1\left(2+({n_L+n_R-2})(\frac{d-3}{2}),1+{(n_R-1)}(\frac{d-3}{2}),2+{(n_R-1)}(\frac{d-3}{2});-\frac{p+\overline{k}_1+\cdots+\overline{k}_{n_R}}{p+k_1+\cdots+k_{n_L}}\right)\nonumber\\
    &\hspace{-1.0cm}-{_2}F_1\left(2+({n_L+n_R-2})(\frac{d-3}{2}),1+{(n_R-1)}(\frac{d-3}{2}),2+{(n_R-1)}(\frac{d-3}{2});\frac{p-\overline{k}_1-\cdots-\overline{k}_{n_R}}{p+k_1+\cdots+k_{n_L}}\right)\Bigg].
\end{align}
Also for the $z<\bar{z}$ case we have:
\begin{align}
   I^{\text{Exch}}_{\perp,<} =&\frac{{(p+\overline{k}_1+\cdots+\overline{k}_{n_R})}^{-2-({n_L+n_R-2})(\frac{d-3}{2})}\Gamma(2+({n_L+n_R-2})(\frac{d-3}{2})
    )}{2i p(1+{(n_L-1)}(\frac{d-3}{2}))}e^{-2\pi i(\frac{1}{4})}\nonumber\\
    &\hspace{-1.2cm}\times\Bigg[{_2}F_1\left(2+({n_L+n_R-2})(\frac{d-3}{2}),1+{(n_L-1)}(\frac{d-3}{2}),2+{(n_L-1)}(\frac{d-3}{2});-\frac{p+k_1+\cdots+k_{n_L}}{p+\overline{k}_1+\cdots+\overline{k}_{n_R}}\right)\nonumber\\
    &\hspace{-1.0cm}-{_2}F_1\left(2+({n_L+n_R-2})(\frac{d-3}{2}),1+{(n_L-1)}(\frac{d-3}{2}),2+{(n_L-1)}(\frac{d-3}{2});\frac{p-k_1-\cdots-k_{n_L}}{p+\overline{k}_1+\cdots+\overline{k}_{n_R}}\right)\Bigg],
\end{align}
with the following radial integral,
\begin{align}
&\lim_{z_0\to 0}\int_{z_0}^\infty{\mathrm{d}z}\int_{z_0}^\infty{\mathrm{d}\bar{z}}\,\theta(\bar{z}-z)z^{\alpha}\bar{z}^{\beta}={-}2\pi i\;\frac{\delta(\alpha+\beta+2)}{(\beta+1)};
\qquad \text{Re}[\beta+1]<0.
\end{align}
So totally we have the following transverse part of the exchanged result:
\begin{align}
I^{\text{Exch}}_{\perp}=I^{\text{Exch}}_{\perp,>}+I^{\text{Exch}}_{\perp,<} ,
\end{align}
with $n=(n_L+n_R)$ numbers of gluon bulk-to-boundary legs proportional to the transverse projector.

Now let us compute the longitudinal part of the exchanged integral:
\begin{align}
    I^{Exch}_{\parallel}:=-\frac{\pi}{2}&\left(\prod_{a=1}^{n_L}\frac{\mathcal{N}(k_a,\nu_a)}{2}\int_{-i\infty}^{
    +i\infty}\frac{\mathrm{d}s_a}{2\pi i}\left(\frac{k_a}{2}\right)^{-2s_a}{\Gamma(s_a\pm\frac{i\nu_a}{2})} \right)\nonumber\\
    \times&\left(\prod_{b=1}^{n_R}\frac{\mathcal{N}(\bar{k}_b,\bar{\nu}_b)}{2}\int_{-i\infty}^{
    +i\infty}\frac{\mathrm{d}\bar{s}_b}{2\pi i}\left(\frac{\bar{k}_b}{2}\right)^{-2\bar{s}_b}{\Gamma(\bar{s}_b\pm\frac{i\bar{\nu}_b}{2})} \right)\nonumber\\
    \times &\int_{-i\infty}^{
    +i\infty}\frac{\mathrm{d}u_1}{2\pi i} \frac{\mathrm{d}{u}_2}{2\pi i} \csc(\pi({u}_1+{u}_2+1))\frac{\Gamma({u}_1+\frac{i\nu}{2})}{\Gamma(1-{u}_1+\frac{i\nu}{2})}\frac{\Gamma({u}_2+\frac{i\nu}{2})}{\Gamma(1-{u}_2+\frac{i\nu}{2})}\left(\frac{p}{2}\right)^{-2({u}_1+{u}_2)} \nonumber\\     
    &\hspace{-2.3cm}\times \int_{z_0}^\infty{\mathrm{d}z}\,z^{(3-d)+(n_L+1)(\frac{d}{2}-1)-2u_1-2\left(\sum_{a=1}^{n_L}s_a\right)}\int_{z_0}^\infty{\mathrm{d}\bar{z}}\,\bar{z}^{(3-d)+(n_R+1)(\frac{d}{2}-1)-2u_2-2\left(\sum_{b=1}^{n_R}\bar{s}_b\right)}\Bigg{|}_{u_1=-{u}_2}.
\end{align}
We used the expression in Eq.\eqref{longitudinal EAdS bubu vector} here for the longitudinal part of gluon bulk-to-bulk propagator. If we take the spectral parameters to be $\nu_a=\bar{\nu}_b=\nu=-\frac{i}{2}$ we get:
\begin{align}
    I^{Exch}_{\parallel}:=-\frac{1}{2}&\int_{-i\infty}^{
    +i\infty}\frac{\mathrm{d}u_1}{2\pi i} \frac{1}{4u_1^2-\frac{1}{4}}\prod_{a=1}^{n_L}\frac{\mathrm{d}s_a}{2\pi i}(2\sqrt{k_a}){\Gamma(2s_a-\frac{1}{2})}(k_a)^{-2s_a}\prod_{b=1}^{n_R}\frac{\mathrm{d}\overline{s}_b}{2\pi i}(2\sqrt{\bar{k}_b}){\Gamma(2\overline{s}_b-\frac{1}{2})}({\overline{k}_b})^{-2\overline{s}_b}\nonumber\\
    \times &2\pi i\;\delta\left({(4-d)+(n_L+1)(\frac{d}{2}-1)-2\sum_{a=1}^{n_L}s_a-2u_1}\right)\nonumber\\
    \times &2\pi i\;\delta\left({(4-d)+(n_R+1)(\frac{d}{2}-1)-2\sum_{b=1}^{n_R}\bar{s}_b+2{u}_1}\right).
\end{align}
Now we can integrate out all the external Mellin variables $s_a$ and $\bar{s}_b$ using the delta functions and the standard integral given in Eq.\eqref{Stadard Int 1}, and we get:
\begin{align}
    I^{Exch}_{\parallel}:=-{2}&\int_{-i\infty}^{
    +i\infty}\frac{\mathrm{d}u_1}{2\pi i} \frac{\Gamma\left(\frac{n_R}{2}(d-3)+3-\frac{d}{2}+2u_1\right)\Gamma\left(\frac{n_L}{2}(d-3)+3-\frac{d}{2}-2u_1\right)}{\left(2u_1+\frac{1}{2}\right)\left(2u_1-\frac{1}{2}\right)}\nonumber\\
    &\times\left(\sum_{a=1}^{n_L}k_a\right)^{-\frac{n_L}{2}(d-3)-3+\frac{d}{2}+2u_1}\left(\sum_{b=1}^{n_R}\bar{k}_b\right)^{-\frac{n_R}{2}(d-3)-3+\frac{d}{2}-2u_1}.
\end{align}
In the above integral the poles of $u_1$ are at,
\begin{align}
    u_1&=-\frac{1}{4},\nonumber\\
    u_1&=+\frac{1}{4},\nonumber\\
    u_1&=-\frac{n_R}{4}(d-3)-\frac{6-d}{4}-\frac{m}{2},\nonumber\\
    u_1&=+\frac{n_L}{4}(d-3)+\frac{6-d}{4}+\frac{n}{2};\quad\forall m,n\in \mathbb{N}_0.
\end{align}
If we close the contour to the right, we have to consider the poles at $u_1=\frac{1}{4},$ and $u_1=+\frac{n_L}{4}(d-3)+\frac{6-d}{4}+\frac{n}{2};\quad\forall n\in \mathbb{N}_0$, and we have in total:
\begin{align}\label{Gluon exch para}
    I^{Exch}_{\parallel}:=&\Bigg[{\Gamma\left(\frac{n_R}{2}(d-3)+3-\frac{d}{2}+\frac{1}{2}\right)\Gamma\left(\frac{n_L}{2}(d-3)+3-\frac{d}{2}-\frac{1}{2}\right)}\nonumber\\
    &\hspace{0.5cm}\times\left(\sum_{a=1}^{n_L}k_a\right)^{-\frac{n_L}{2}(d-3)-3+\frac{d}{2}+\frac{1}{2}}\left(\sum_{b=1}^{n_R}\bar{k}_b\right)^{-\frac{n_R}{2}(d-3)-3+\frac{d}{2}-\frac{1}{2}}\nonumber\\
    &+ \frac{4\Gamma\left(\frac{n}{2}(d-3)+6-d\right)}{1-\left({n_L}(d-3)+6-d\right)^2}\left(\sum_{b=1}^{n_R}\bar{k}_b\right)^{-\frac{n}{2}(d-3)+d-6}\nonumber\\
    &\hspace{0.5cm}\times{_2}F_1\left(\frac{n_L}{2}(d-3)+\frac{5-d}{2},\frac{n}{2}(d-3)+6-d,\frac{n_L}{2}(d-3)+\frac{9-d}{2};-\frac{\sum_{a=1}^{n_L}k_a}{\sum_{b=1}^{n_R}\bar{k}_b}\right)\Bigg].
\end{align}
So, in total we have the following expression for the $n$-point gluon-exchange integral in the pure YM theory with $n_L$ and $n_R$ numbers of transverse parts of the gluon external bulk-to-boundary legs in the left and right vertices of the Witten diagram, respectively:
\begin{align}
I^{\text{Exch}}=I^{\text{Exch}}_{\perp,>}+I^{\text{Exch}}_{\perp,<}+I^{\text{Exch}}_{\parallel}.
\end{align}
We use this general result in section \ref{4 pt gluon exch} to compute the four-point gluon exchange process in the EAdS$_{3+1}$ background.

\end{appendix}

\bibliographystyle{JHEP}
\bibliography{Mellin}
\end{document}